\documentclass[acmtog,nonacm]{acmart}
\usepackage{bm}
\usepackage{mathtools}
\usepackage{dsfont}
\usepackage{wrapfig}
\usepackage{placeins}
\usepackage{tabularx}
\usepackage{multirow}
\usepackage{algorithm}
\usepackage[noend]{algpseudocode}
\algrenewcommand\algorithmicrequire{\textbf{Input:}}
\algrenewcommand\algorithmicensure{\textbf{Output:}}

\newcommand{\figinclude}[2][width=\linewidth]{\includegraphics[#1]{figures/#2}}

\newcommand{\vect}[1]{\bm{#1}}
\newcommand{\mat}[1]{\bm{#1}}
\newcommand{\T}{^{\top}}
\newcommand{\dd}{\mathrm{d}}
\newcommand{\Id}{\mat I}
\DeclareMathOperator{\Exp}{Exp}
\DeclareMathOperator{\tr}{tr}
\DeclareMathOperator{\polar}{polar}

\newcommand{\G}{\mathcal G}
\newcommand{\Vset}{\mathcal V}
\newcommand{\Eset}{\mathcal E}
\newcommand{\ehat}{\hat{\vect e}}

\newcommand{\vu}{\vect u}
\newcommand{\vui}{\vect u^{\mathrm i}}
\newcommand{\vpsi}{\vect\psi}
\newcommand{\mK}{\mat K}
\newcommand{\mKo}{\mat K_0}

\newcommand{\Kred}{\mat K^{\mathrm{red}}}
\newcommand{\Rmean}{\mat R^{\mathrm{mean}}}
\newcommand{\Mball}{\mat M^{\mathrm{ball}}}
\newcommand{\uball}{\vect u^{\mathrm{ball}}}
\newcommand{\veps}{\vect\varepsilon}

\newcommand{\vp}{\vect p}
\newcommand{\vy}{\vect y}
\newcommand{\vo}{\vect o}
\newcommand{\mB}{\mat B}
\newcommand{\mJo}{\mat J_{o}}
\newcommand{\mD}{\mat D}
\newcommand{\mJ}{\mat J}
\newcommand{\mGam}{\mat\Gamma}
\newcommand{\mH}{\mat H}
\newcommand{\Sset}{\mathcal S}
\newcommand{\Oset}{\mathcal O}

\newcommand{\risk}{\mathrm{risk}}
\newcommand{\ftyp}{f_{\mathrm{typ}}}
\newcommand{\cP}{\vect c_{P}}

\makeatletter
\let\ftype@table\ftype@figure
\def\@ACM@checkaffil{}
\makeatother

\AtBeginDocument{\hypersetup{
  pdftitle={Computational Design of Visuotactile Lattices},
  pdfauthor={Zhiyong He, Chun Yuan, Zixuan Lu, Yanjia Huang, Dewen Guo, Chenfanfu Jiang, Yin Yang}}}

\begin{document}

\title{Computational Design of Visuotactile Lattices}

\author{Zhiyong He}
\affiliation{\institution{University of Utah}
  \city{Salt Lake City}
  \country{USA}}
\email{zhiyong.he@utah.edu}
\author{Chun Yuan}
\affiliation{\institution{University of Utah}
  \city{Salt Lake City}
  \country{USA}}
\email{yuanchunisme@gmail.com}
\author{Zixuan Lu}
\affiliation{\institution{University of Utah}
  \city{Salt Lake City}
  \country{USA}}
\email{birdpeople1984@gmail.com}
\author{Yanjia Huang}
\affiliation{\institution{Envora, Inc.}
  \city{Los Angeles}
  \country{USA}}
\email{sam.yjhuang@gmail.com}
\author{Dewen Guo}
\affiliation{\institution{University of Utah}
  \city{Salt Lake City}
  \country{USA}}
\email{guodw.sh@gmail.com}
\author{Chenfanfu Jiang}
\affiliation{\institution{UCLA}
  \city{Los Angeles}
  \country{USA}}
\email{cffjiang@ucla.edu}
\author{Yin Yang}
\affiliation{\institution{University of Utah}
  \city{Salt Lake City}
  \country{USA}}
\email{yin.yang@utah.edu}
\renewcommand{\shortauthors}{He et al.}

\begin{abstract}
Tactile sensing is essential for contact-rich robotic tasks, yet high performance and low-cost fabrication remain
difficult to reconcile. Electrical and magnetic sensors can be cheaper, but they often provide limited force sensing or
suffer from interference. Vision-based sensors recover rich contact forces from a deforming gel or skin, but the small
deformation demands precise, costly fabrication of the soft layer and optics. We present a system for the computational
design of visuotactile lattices, 3D printed in one piece for accurate force sensing without embedded electronics,
magnets or specialized fabrication. Our key observation is that a lattice converts small strut strains into motions
large enough for an ordinary camera to track. Each junction ball's motion comes from many deforming struts, so local
printing errors matter less and a low-cost printer suffices. A contact force reaches the cameras only through the
deformation of the whole lattice, so the lattice geometry decides how accurately the force can be recovered. To
simulate such lattices efficiently, we model the struts as nonlinear Timoshenko beams supporting large rotations and
condense each solid junction into a superelement that keeps the motion of its ball. Built on this simulator, our
inverse solver uses Sparse Gauss--Newton to recover per-ball contact forces from the observed ball motions, and our
optimizer tailors the lattice geometry by topology optimization to minimize the error of the recovered forces or to
achieve a prescribed motion. The optimizer also selects ball colors that the cameras can track reliably in the given
scene. Experiments show that our simulator matches a mesh-converged solid finite element model, our inverse solver
reliably recovers forces on simulated and printed lattices, and our optimized designs are more robust to measurement
noise or realize prescribed motions.
\end{abstract}


\begin{teaserfigure}
  \centering
  \includegraphics[width=\textwidth]{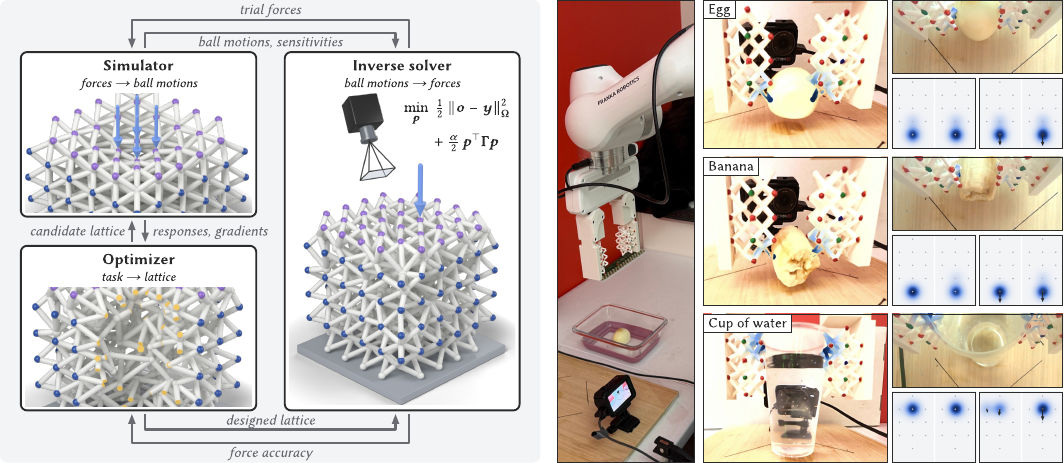}
  \caption{\textbf{Visuotactile lattices.}~~Our system designs 3D-printed lattices whose junction balls move under
  contact, and cameras track this motion. From this motion, our inverse solver recovers the contact forces. It
  adjusts the forces in our simulator until the predicted motion matches the tracked one. Before printing, our
  optimizer adapts the lattice to a given task, for instance to make the recovered forces more accurate. On the right,
  two printed lattices on a robot gripper sense the contact forces while it holds an egg, a banana and a cup of water.
  Each row shows one object from the side and from the wrist of the robot. Blue on the lattices marks the recovered
  normal force. The heat maps show the normal force (left pair) and the tangential force (right pair, with arrows for
  its direction) on both lattices.}
  \label{fig:teaser}
\end{teaserfigure}

\maketitle

\section{Introduction}\label{sec:introduction}

Tactile feedback helps a robot in many contact-rich tasks, such as grasping fragile objects, detecting slip and 
reorienting objects in the hand. Yet building tactile sensors that combine accurate force sensing with low-cost 
fabrication remains difficult, and existing sensing modalities trade off one against the other. Non-optical sensors can 
be cheaper and more compact, but their performance is often limited. For instance, arrays of force-sensitive resistors 
sense mainly the normal pressure~\cite{sundaram2019stag,huang2026flexitac}, while ferromagnetic objects disturb the 
readings of magnetic sensors~\cite{bhirangi2025anyskin,pattabiraman2025eflesh}.

Visuotactile sensors avoid embedded electronics and magnets by filming a soft body that deforms under contact and 
computing the contact forces from this deformation. Because they give high-resolution feedback and fit easily into robot 
hands, they are widely used in manipulation~\cite{yuan2017gelsight,donlon2018gelslim,lambeta2020digit}. GelSight~\cite
{johnson2009retrographic,yuan2017gelsight}, for example, films the surface of a gel, and the TacTip family~\cite
{wardcherrier2018tactip} tracks the tips of pins behind a soft skin. From these images, dense contact forces have been 
recovered by inverting a finite element model of the soft body~\cite{ma2019ifem,duong2021taclink,zhao2025ifem} or with a 
learned mapping~\cite{sferrazza2019fullres,sun2022insight}. However, most of these sensors read the deformation of a thin 
gel layer or an elastomer skin where it is touched. This deformation is so small that even minor defects in the layer or 
the optics can distort the readings, so both require precise, costly fabrication.

Our key observation is that a lattice turns small strains of its material into motions that are large enough for an
ordinary camera to track. A contact force spreads through the struts, and because the struts are slender, their small
strains add up along their length. The motion of each junction comes from the deformation of many struts, so local
printing errors matter less. A lattice thus tolerates less precise fabrication than a thin gel layer does. Even a
consumer printer can meet the precision requirements and print it in one piece from an ordinary material, which makes it
cheap. In addition, a lattice has a large design space, since the designer chooses which struts exist, how thick they
are and where they meet. These choices set its stiffness and decide how a contact force reaches the tracked junctions,
and thus how accurately the force can be recovered. A lattice can therefore be designed for a given task.

Despite this potential, existing lattice sensors fall short in both their design and their force recovery. In
computational fabrication, microstructures are already optimized to give printed objects a prescribed elastic
behavior~\cite{schumacher2015microstructures,panetta2015textures,zhu2017twoscale}. However, the lattices and other
architected structures used as sensing bodies are still designed by
hand~\cite{xu2019lace,gong2021metasense,liu2024polyhedral,zhang2025lattice}. eFlesh generates its printed
microstructure automatically, but the designer still chooses its stiffness and the positions of its
magnets~\cite{pattabiraman2025eflesh}. Computational sensor design has not solved
this problem because it usually focuses on placing or shaping the sensing elements on a fixed body instead of
designing the body itself~\cite{bacher2016defsense,tapia2020makesense,gjoka2025capacitive}. As for force recovery,
lattice sensors report only a few force values, such as a single contact force or a net wrench, while the gel and skin
sensors above recover force distributions.

\begin{figure}
  \centering
  \figinclude[width=\linewidth]{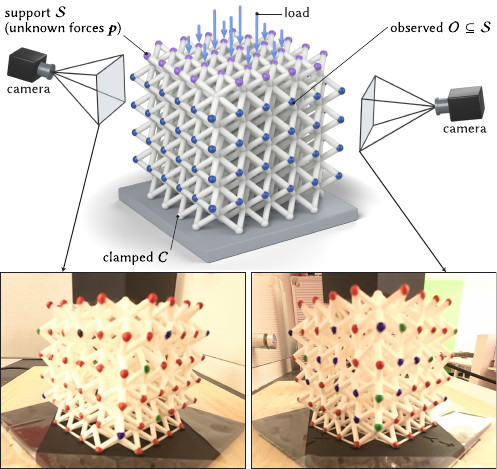}
  \caption{\textbf{Lattice and camera setup.}~~A lattice of $5\times5\times5$ body-centered cubic (BCC) cells with a
  ball at every junction stands on a rigid plate that clamps its bottom balls ($\mathcal C$). The unknown forces $\vp$
  are applied to the other balls on the lattice surface, which form the support set $\Sset$ (purple and dark blue).
  The light-blue arrows show one example load. Two cameras at opposite vertical edges track the painted balls of the
  side faces, which form the observed set $\Oset$ (dark blue). The black arrows lead from the image plane of each
  camera (gray) to its view of a printed lattice under a box. Our optimizer chose both the geometry and the paint
  colors of this lattice.}
  \label{fig:setting}
\end{figure}

In this paper, we present a complete system that combines a simulator, an inverse solver and an optimizer for the
computational design of visuotactile lattices. Fig.~\ref{fig:teaser} shows how these three parts work together. Our
lattices have a ball at every junction where struts meet, as Fig.~\ref{fig:setting} shows. The balls on the sides of a
lattice thus become natural markers for the cameras beside it. Our system serves both the design and the use of such a
lattice. Before printing, the optimizer adapts the lattice geometry and the ball colors to the expected loads, the
camera views and the scene of a given task. After printing and a calibration of the material parameters, the inverse
solver recovers the contact forces from the tracked ball motions.

A fast yet accurate simulator of the lattice is the basis of the inverse solver and the optimizer. A finite element model of
the whole solid lattice gives converged results only on a fine mesh, so a single solve already takes a long time and a
lot of memory. Even on a machine with enough memory, the many solves that the inverse solver needs would take far too long. The
optimizer fares worse still, since every change of the geometry requires a new mesh. Meshing is slow and not
differentiable, so such a model cannot enter the design loop at all. We therefore replace the solid model with a
structural model that treats the struts as beams and the junctions as superelements. Between two junctions, a strut is
a plain cylinder, so we model it as a nonlinear Timoshenko beam that stays valid under large rotations. A junction is
harder to model because several struts merge into the ball and form a 3D solid. We build each superelement by
condensing a solid finite element model of the junction onto the faces where the beams
attach~\cite{guyan1965reduction,deweer2022superelement}.
Because the condensation keeps a load on the ball, the superelement also predicts the ball motion that the cameras
track. However, the condensation still needs a new mesh for every junction that the optimizer changes. In the design
loop, we therefore use an equivariant neural surrogate, which is trained on exact condensations and predicts each
superelement directly from the junction geometry. This avoids meshing and keeps the whole simulation differentiable.

The inverse solver uses this simulator to estimate a 3D force on every ball that an object can touch, assuming quasi-static
loading. Such a force field needs no assumption about the number or shape of the contacts. However, the many unknown
forces make the inverse problem expensive to solve. We keep it fast with Sparse Gauss--Newton~\cite{zehnder2022sgn},
which never forms the full matrix of derivatives. Users often also need the total force and its center of pressure.
The inverse solver reports both with error bars, at the cost of only a few more linear solves.

A contact reaches the cameras only through the deformation of the whole lattice, so the lattice geometry decides how
well the inverse solver can recover the forces. For instance, stiff struts can lead a contact force straight into the
base, so that the observed balls hardly move. The optimizer therefore adapts this geometry by topology
optimization~\cite{dorn1964automatic}. Starting from a reference lattice, it chooses which struts exist, how thick they
are and where the interior junctions lie. By default, it minimizes the predicted error of the total force and its center
of pressure over the expected loads of the task. This prediction accounts for where the cameras are and which balls they
observe. The accuracy also depends on how well the cameras track the balls. Once the geometry is fixed, the optimizer
therefore chooses the paint colors of the observed balls from a small palette. Since the best colors depend on the
background and the lighting, it chooses them for the scenes in which the lattice will work. Beyond sensing, the same
topology optimization can pursue other goals, such as making the lattice deform in a prescribed mode when pressed.

In our experiments, the simulator is as accurate as a finite element model of the whole solid lattice on a converged
mesh. Built on this simulator, the inverse solver recovers the contact forces accurately in simulation. When the
optimizer aims at the accuracy of the recovered forces, the designed lattices give smaller errors and tolerate more
measurement noise. When it aims at a prescribed deformation mode, the designed lattices behave as intended. Printed
lattices also give accurate forces once their material parameters are calibrated. On these lattices, the optimized
geometry lowers the median error of the total force from 2.4\% to 0.9\% and also its frame-to-frame noise. Paint
colors chosen for the scene lower the noise further. Our system thus yields visuotactile lattices that are printed in
one piece and tailored to their task.

\section{Related Work}\label{sec:related}

Early visuotactile sensors track markers in an elastic body to measure the traction on its
surface~\cite{kamiyama2005vision}. In the retrographic sensor, an object pressed into a clear elastomer deforms a
reflective skin that a camera records from behind~\cite{johnson2009retrographic}.
GelSight~\cite{yuan2017gelsight} grew from this idea into sensors that estimate geometry, force and slip from a
deforming gel with markers. TacTip~\cite{wardcherrier2018tactip} instead tracks the tips of pins that a compliant skin
moves. From such camera data, dense force fields have been recovered with learned maps from images to force
distributions~\cite{sferrazza2019fullres,sun2022insight} or with finite element models. An inverse model of the gel
turns marker displacements into nodal forces~\cite{ma2019ifem}, and later models handle a large soft skin with
stereo-tracked markers~\cite{duong2021taclink} or several layers with ridge regularization~\cite{zhao2025ifem}. All
these sensors read a continuum gel or skin, whose geometry is typically designed by hand. Recent work has begun to
optimize these sensors systematically, tuning either the optics through simulation~\cite{agarwal2025pbr} or the
elastic body for distributed force reconstruction, guided by a sensitivity index~\cite{zhang2023elasticbody}. In
contrast, we design a printed lattice and directly minimize the predicted error of the total force and the center of
pressure. This error accounts for both the bias of the prior and the measurement noise.

Other tactile sensors work without a camera. Arrays of force-sensitive resistors read the pressure on a thin
piezoresistive film at a grid of electrodes~\cite{sundaram2019stag,huang2026flexitac}. These arrays are cheap and
scalable, but they sense mainly the normal pressure. The film also responds nonlinearly and with
hysteresis~\cite{dzedzickis2020velostat}. Magnetic skins hold magnets or magnetic particles in a soft elastomer, and
magnetometers measure how their field changes under
contact~\cite{tomo2016design,bhirangi2022reskin,bhirangi2025anyskin}. They are cheap and easy to
replace~\cite{bhirangi2022reskin}. However, ferromagnetic objects disturb their readings, both in the
surroundings~\cite{bhirangi2025anyskin} and in the grasp of the robot~\cite{man2022recent}.

Architected structures have
served as sensing bodies too, such as elastomer lattices laced with optical fibers~\cite{xu2019lace}, capacitive
metamaterial cells~\cite{gong2021metasense}, a soft polyhedral network that a camera watches through a single
fiducial~\cite{liu2024polyhedral} and lattices innervated by sealed air channels~\cite{zhang2025lattice}. These bodies
are designed by hand. eFlesh~\cite{pattabiraman2025eflesh} is a magnetic sensor with such a body. It fills a given
convex shape with a printed microstructure that holds a few magnets, and a board of magnetometers measures their field.
Its microstructure is generated automatically from a stiffness that the designer sets layer by layer. A learned or
low-dimensional map reads all these architected bodies out, often as one wrench or as one contact with its location and
force. In contrast, our system recovers how the force is distributed over the balls. It needs no magnets or
electronics in the body, and its markers are the junction balls of a load-bearing 3D lattice. A contact therefore
reaches the camera through the mechanics of the whole structure, so the structure decides which force fields can be
recovered.

Reading forces through a lattice requires a model of its mechanics. Corotational beam elements follow slender members
through finite rotations and buckling~\cite{battini2002corot}, and discrete elastic rods~\cite{bergou2008der} play the
same role in graphics. However, these models treat a junction as a point. A point misses the compliance of the thick
region where struts merge into a ball, and it leaves no place for a marker. Lattice models therefore correct their
joints at beam cost, either by stiffening the members near a node according to its geometry~\cite{weeger2019soft} or by
rigid end offsets tuned against a solid cell~\cite{alaimo2023beam}. In both cases, a correction parameter stands in for
the junction.

Condensing a solid model of the junction needs no such parameter. Static condensation~\cite{guyan1965reduction} and
component-mode synthesis~\cite{craig1968coupling} reduce a substructure onto its interface. In graphics, substructuring
and domain decomposition accelerate deformable
simulation~\cite{barbic2011substructuring,yang2013boundary,teng2015condensation}. In offshore engineering, joint
elements derived from local solid models enter beam models~\cite{damanpack2025joint}. Closest to our model,
\citet{deweer2022superelement} condense solid lattice joints and approximate the reduced stiffness over the joint
parameters, so these superelements sit beside beam elements in a differentiable lattice simulation. However, their
superelements carry only a stiffness. They have no operator for the displacement of an interior point or for a load
applied to it, the two quantities that a marker ball needs. In our model, the geometry alone decides where each
junction is cut, so no joint parameter is fitted. The condensation also keeps a load on the ball. Besides the face
stiffness, it therefore provides the displacement and rotation of the ball, as well as the local dip of a loaded
ball. A Guyan reduction loses this load dip, whose classical relative is the residual flexibility of component-mode
synthesis~\cite{rubin1975residual}. Each condensed junction is evaluated in a frame that follows its finite rotation.

Learning has entered this area as well, through equivariant
predictors of the effective stiffness of lattice cells~\cite{grega2024equivariant} and neural-operator elements inside a
variational finite element assembly~\cite{ouyang2026noem}. Recent elements of this kind have energies that are convex in
their boundary freedoms by construction~\cite{jiang2026convex}. In
our design loop, an equivariant neural surrogate predicts all condensed operators of a junction. Unlike the learned
models above, its outputs satisfy the structural identities of a condensed junction for any network weights.

With such a model, the forces follow from the observed ball motions through an inverse problem. For soft robots, external
forces have been computed in this way from tracked feature points and a finite element model~\cite{zhang2018softforce}.
The adjoint method entered graphics through fluid control, where it computes gradients at a cost that does not grow with the number of
control variables~\cite{mcnamara2004adjoint}. Sensitivity analysis now serves both material identification from observed
motion and the optimization of trajectories or controls~\cite{hahn2019real2sim,geilinger2020add}. Sparse Gauss--Newton
(SGN)~\cite{zehnder2022sgn} keeps the linearized equilibrium as a constraint, so a Gauss--Newton step never forms the
dense sensitivity matrix. Our inverse solver builds on SGN, whose saddle-point system we solve iteratively. These methods
estimate their unknowns but do not ask which structure makes the estimate accurate. Optimal experimental design asks
this question about observations and scores them by the expected information gain or by a posterior
variance~\cite{chaloner1995bayesian}. For inverse problems governed by partial differential equations, the posterior is
approximated by a Gaussian at the maximum a posteriori estimate~\cite{buithanh2013framework}. The criteria are then
optimized with adjoint-based gradients~\cite{alexanderian2016aoptimal}. Goal-oriented variants score only the quantities
read from the estimate~\cite{attia2018goal}, and related criteria cover ill-posed problems as
well~\cite{haber2008oed,haber2010nonlinear}. Yet in all these methods, the design variables are weights on the candidate
experiments of a fixed system.

Topology optimization changes the structure itself. It distributes material in a fixed domain by
gradients~\cite{bendsoe1988homogenization}. Graphics work has scaled it to high-resolution solids~\cite{wu2016highres}
and to two-scale designs over precomputed microstructures~\cite{zhu2017twoscale}. For trusses, the ground-structure
approach~\cite{dorn1964automatic} selects members from a dense graph. Later work also moves the
joints~\cite{achtziger2007geometry}. Global stability constraints have been added as well~\cite{weldeyesus2020truss}.
Graphics research also designs structures for a target behavior. Examples include materials with a prescribed elastic
response~\cite{bickel2010materials,schumacher2015microstructures}, compliant mechanisms~\cite{megaro2017compliant} and
microstructures with the least worst-case stress under unknown loads~\cite{panetta2017worstcase}. These objectives score
the forward behavior of the designed body, never how accurately the loads can be recovered from its response.

Computational sensor design instead optimizes how well a target can be recovered from the readings.
DefSense~\cite{bacher2016defsense} jointly optimizes the routing of piezoresistive sensors through a deformable object and
a map from their readings to the desired outputs. MakeSense~\cite{tapia2020makesense} selects stretch sensors on a soft
robot by differentiating a reconstruction error through the nested sensing problem. Sensor placements have also been
learned together with the task~\cite{spielberg2021colearning}. Dense capacitive arrays recover the deformation of a
stretchable sheet through a learned prior, but the design of their layout was left to future
work~\cite{glauser2019deformation}. The capacitor layout of such a sensor has since been optimized so that its readings
tell target poses apart~\cite{gjoka2025capacitive}. In all these works, the body that carries the load
is fixed, and only the sensors on it are designed. Their objectives measure how well the readings reconstruct a target
or tell targets apart, not the error of recovered forces.

Closer to our formulation, another line of work designs the measured structure itself, so that the inverse problem on
its measurements gives an accurate estimate. For instance, topology optimization has shaped the elastic bodies of load cells that measure one or several force
components~\cite{takezawa2010loadcell}. In material testing, a
specimen is shaped so that its measured deformation field identifies the material parameters with little
uncertainty~\cite{bertin2016cruciform,etling2018shape}. Such specimens have also been designed by topology
optimization~\cite{chamoin2020specimen,ghouli2025specimen}. \citet{wihardja2026specimen} use the design method most
similar to ours. They maximize the expected information gain of the linearized inverse problem in a density-based topology
optimization, with gradients from the adjoint method. Our setting differs from this line of work in four ways. First,
we estimate a force field with one force on every ball that an object can touch, not a few force components or material constants. Second,
we minimize the expected error of the total force and the center of pressure instead of the information gain. Third,
our topology optimization designs a lattice rather than a density field. Fourth, all designs are scored on the same
inverse problem, which fixes the cameras and the family of expected loads. The exact junction library and nonlinear
inverse solves of unseen loads then confirm the improvement.

\section{Hybrid Beam--Superelement Model}\label{sec:simulator}

\begin{figure}
  \centering
  \figinclude[width=\linewidth]{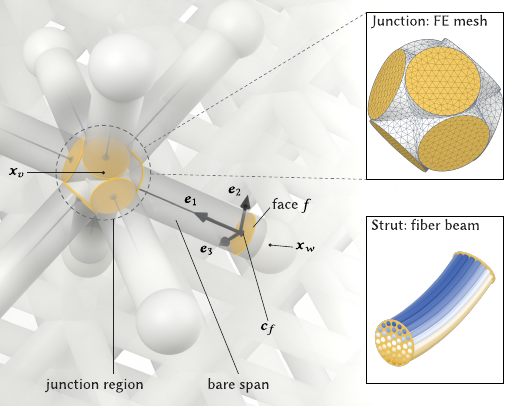}
  \caption{\textbf{Lattice decomposition.}~~The figure shows an interior junction $v$ of a large BCC lattice, which is
  faded out around $v$. Yellow faces cut the struts of $v$ just outside the region where they overlap the ball and each
  other. The solid inside these faces is the junction region, which consists of the ball at $\vect x_v$ and the stubs of
  the eight struts. The upper inset shows its finite element mesh. We condense this mesh into a superelement. The bare
  span of each strut between its two faces is modeled as a beam. One strut is drawn whole, up to its second face $f$
  with the center $\vect c_f$ next to the ball at $\vect x_w$. The lower inset shows such a beam as a bundle of
  fibers, colored by their axial strain under bending (blue compressed, yellow stretched). The arrows on face $f$ show
  the beam axis $\vect e_1$ and the cross-section axes $\vect e_2,\vect e_3$.}
  \label{fig:decomposition}
\end{figure}

The simulator computes how a lattice deforms under quasi-static loads on its balls. We represent a lattice as a graph
$\G=(\Vset,\Eset)$ of junctions and struts. Each junction $v\in\Vset$ is a ball with center $\vect x_v$ and radius
$r_v$. Each strut $e\in\Eset$ joins two junctions along a straight axis and has the radius $r_e$.

At each junction, the ball and the ends of its struts form a thick junction region, while the rest of each strut is a
thin bare span. We separate the two by cutting every strut near both ends, and we call the disc at each cut a face
(Fig.~\ref{fig:decomposition}). The short piece of a strut between the ball and a face is a stub. Each cut lies a small margin outside the region where the strut overlaps the ball or
the other struts of its junction. We model each bare span as a nonlinear Timoshenko beam
(Sec.~\ref{sec:sim-struts}) and each junction region as a superelement condensed from a solid finite element model
(Sec.~\ref{sec:sim-junctions}). Sec.~\ref{sec:sim-solve} assembles both into the whole lattice and solves for its
equilibrium.

\subsection{Strut Model}\label{sec:sim-struts}

As the main load-bearing parts of a lattice, the struts produce much of its deformation by stretching and bending. We
model the bare span of each strut as a beam that moves with the translations $\vect u_f$ and rotations $\vpsi_f$ of its
two faces. In a deforming lattice, the two faces of a strut can undergo large rotations even when the strut itself
deforms only slightly. We therefore measure the deformation of the beam in a corotational frame that follows its rigid
motion~\cite{crisfield1997nonlinear,battini2002corot}. In the corotational frame, the twelve motion components of the
two faces reduce to six natural deformations $\vect v$, which are the stretch along the axis $\vect e_1$, the twist
about $\vect e_1$ and four end rotations about the cross-section axes $\vect e_2,\vect e_3$
(Fig.~\ref{fig:decomposition}). Because these deformations can also be large in a soft strut, we extend Timoshenko beam
theory with a nonlinear Neo-Hookean material~\cite{bonet2008nonlinear}. For small deformations, our beam reduces to the
classical linear Timoshenko beam.

We apply this material through fiber beam elements~\cite{spacone1996mixed}. These elements model the strut as a bundle
of fibers along $\vect e_1$ that are stressed only along their length. Under this uniaxial stress, the Neo-Hookean law
reduces to an energy density $W_{\mathrm{fib}}(\varepsilon)$ that depends on the axial strain $\varepsilon$ alone. A
fiber at the signed distance $y$ from the bending axis has the axial strain $\varepsilon=\varepsilon_0+|\vect\chi|\,y$.
Here $\varepsilon_0$ is the strain of the center fiber, while $\vect\chi=(\chi_2,\chi_3)$ holds the curvatures of the
beam axis about $\vect e_2$ and $\vect e_3$. Integrating the fiber energy over the circular cross-section $\mathcal D$
of radius $r$ gives the section energy, which is the energy per unit length of the beam,
\begin{equation}\label{eq:strut-section}
\begin{aligned}
  W_{\mathrm{sec}}(\varepsilon_0,\vect\chi)&=\int_{\mathcal D}W_{\mathrm{fib}}\big(\varepsilon_0+|\vect\chi|\,y\big)\,\dd A\\
  &\approx\pi r^2\,W_{\mathrm{fib}}(\varepsilon_0)+\frac{\pi r^4}{8}\,W_{\mathrm{fib}}''(\varepsilon_0)\,|\vect\chi|^2,
\end{aligned}
\end{equation}
where we expand the integrand in the curvature and keep terms up to the quadratic one. Through the term
$W_{\mathrm{fib}}''(\varepsilon_0)\,|\vect\chi|^2$, this energy couples stretch and bending. The fibers do not carry
twist or transverse shear, which stay linear elastic with the torsion and shear constants of the circular
cross-section~\cite{cowper1966shear}.

We evaluate the section energy along the beam with a force-based
formulation~\cite{spacone1996mixed,neuenhofer1997evaluation}, which satisfies the equilibrium along the beam exactly.
Since the beam is loaded only at its two ends, the axial force and the torque are constant along it, while the bending moments vary linearly. We collect the axial force, the
torque and the four end moments in the generalized forces $\vect q$ of the natural deformations $\vect v$. At the
position $\xi\in[0,1]$ along the beam, the axial force and the two bending moments are then $\mat B(\xi)\,\vect q$.
These forces follow everywhere from $\vect q$, so we write the energy of the beam in terms of $\vect q$. This
complementary energy is
\begin{equation}\label{eq:strut-compl}
  W^*(\vect q)=\ell_0\int_0^1 W^*_{\mathrm{sec}}\big(\mat B(\xi)\,\vect q\big)\,\dd\xi+\tfrac12\,\vect q\T\mat F_{\mathrm{ts}}\,\vect q,
\end{equation}
where $\ell_0$ is the rest length of the beam and $W^*_{\mathrm{sec}}$ the Legendre transform of $W_{\mathrm{sec}}$. The
constant matrix $\mat F_{\mathrm{ts}}$ adds the linear flexibilities of twist and shear. A Legendre transform of $W^*$
then gives the energy of the beam as a function of its natural deformations,
\begin{equation}\label{eq:strut-energy}
  W(\vect v)=\max_{\vect q}\big[\vect q\cdot\vect v-W^*(\vect q)\big].
\end{equation}
For a given deformation $\vect v$, the maximum is reached at the forces $\vect q(\vect v)$ that solve $\nabla W^*(\vect
q)=\vect v$. By Legendre duality, they also give the first two derivatives of $W$,
\begin{equation}\label{eq:strut-duality}
  \nabla W(\vect v)=\vect q(\vect v),\qquad \nabla^2W(\vect v)=\big(\nabla^2W^*(\vect q(\vect v))\big)^{-1}.
\end{equation}
The deformations $\vect v$ follow from the motions $\vu_e=(\vect u_f,\vpsi_f,\vect u_{f'},\vpsi_{f'})$ of the two faces
$f$ and $f'$ through the corotational kinematics. With the Jacobian $\mat J_e=\partial\vect v/\partial\vu_e$, the chain
rule gives the face forces and the stiffness of the beam,
\begin{equation}\label{eq:strut-tangent}
\begin{gathered}
  \frac{\partial W}{\partial\vu_e}=\mat J_e\T\vect q(\vect v),\\
  \frac{\partial^2 W}{\partial\vu_e^2}=\mat J_e\T\big(\nabla^2W^*(\vect q(\vect v))\big)^{-1}\mat J_e
  +\sum_{i=1}^{6}q_i(\vect v)\,\frac{\partial^2v_i}{\partial\vu_e^2}.
\end{gathered}
\end{equation}
The last term is a geometric stiffness, which arises since the corotational frame turns with the beam.

The geometric stiffness in Eq.~\eqref{eq:strut-tangent} accounts only for the rotation of a beam as a whole, not for its
bowing between the two ends. A single beam therefore misses the buckling of a compressed strut. To capture it, we add a
few interior nodes along the axis of each beam. Each part between two nodes uses the formulation above with its own
corotational frame, so the parts can rotate against each other. The force-based formulation keeps the number of nodes
small, since equilibrium already fixes the forces within each part exactly. We use one interior node by default. The
interior nodes belong to their strut alone, so we eliminate them strut by strut inside each iteration of the Newton
solver. The energy of each strut thus depends only on the motions of its two faces.

\subsection{Junction Superelements}\label{sec:sim-junctions}

Where the struts merge into a ball, the junction region is a thick 3D solid. Under load, the junctions mainly
translate and rotate, while the struts take up most of the deformation. We therefore model each junction region as a
linear elastic solid, whose elasticity tensor is the tangent of the Neo-Hookean law at the rest shape. We mesh this solid with second-order tetrahedra and condense all its
unknowns onto the faces~\cite{guyan1965reduction,deweer2022superelement}. In the beam model, a face is a rigid
cross-section that moves with the translation $\vect u_f$ and the rotation $\vpsi_f$. The condensed junction keeps
exactly these six unknowns per face, which it shares with the beams.

\begin{figure}
  \centering
  \figinclude[width=\linewidth]{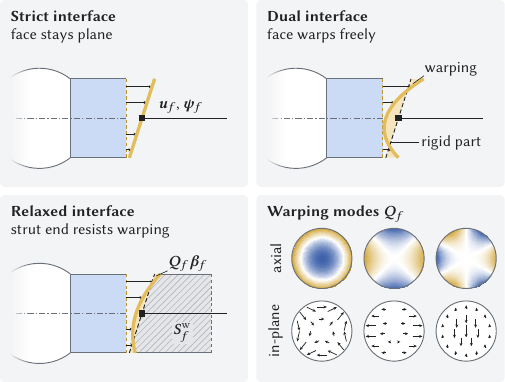}
  \caption{\textbf{Interfaces of a cut face.}~~The first three panels show a stub (pale blue) at its cut face (yellow)
  under each interface. The strict interface keeps the face plane, so only its translation $\vect u_f$ and rotation
  $\vpsi_f$ remain, and the dual interface lets it warp freely. In the relaxed interface, the face warps in smooth
  modes $\mat Q_f$ with the amplitudes $\vect\beta_f$, while the strut end beyond the cut (hatched) resists this
  warping with the stiffness $\mat S^{\mathrm w}_f$. The last panel shows a few of these modes on the face, seen along
  the strut axis. Color shows the motion along the axis (axial), and arrows show the motion within the face
  (in-plane). The stiffness of the relaxed interface lies between those of the other two.}
  \label{fig:interfaces}
\end{figure}

However, in the meshed solid, a face is a surface whose displacement field holds far more than six unknowns. The rigid
part of this field matches the motion of the beam, but the warping of the face does not. The condensation has to decide how a face may warp, which is its only
approximation. Two standard interfaces bracket this choice (Fig.~\ref{fig:interfaces}). A strict
interface holds every face rigid, so it suppresses warping and overestimates the stiffness. A dual interface prescribes
only the rigid part, so it leaves warping free and underestimates the stiffness.

In the lattice, the strut beyond the cut resists the warping of a face with a finite stiffness, so the face is neither
rigid nor free. We therefore adopt a relaxed interface, which lets each face $f$ warp in a set of smooth modes
$\mat Q_f$, built from low-order Zernike polynomials on the disc (Fig.~\ref{fig:interfaces}, bottom right). The
amplitudes $\vect\beta_f$ of these modes become extra unknowns of the
face. The strut end resists the modes with a warping stiffness $\mat S^{\mathrm w}_f$, computed once per strut
radius by condensing a bare solid cylinder onto one end face and restricting the result to the modes. Stacking the
amplitudes of all faces into $\vect\beta$, we obtain the reduced stiffness $\Kred_{\mathrm{relax}}$ from
\begin{equation}\label{eq:junc-relax}
  \tfrac12\,\vu_v\T\Kred_{\mathrm{relax}}\vu_v=\min_{\vect\beta}\Big[W_{\mathrm{sol}}(\vu_v,\vect\beta)
  +\sum_f\tfrac12\,\vect\beta_f\T\mat S^{\mathrm w}_f\vect\beta_f\Big],
\end{equation}
where $W_{\mathrm{sol}}$ is the energy of the meshed junction condensed onto its faces. Setting $\vect\beta=\vect 0$
keeps every face rigid as in the strict interface, while dropping the warping stiffness and freeing all warping gives
the dual one. The relaxed stiffness thus lies between the two
bounds, $\Kred_{\mathrm{dual}}\preceq\Kred_{\mathrm{relax}}\preceq\Kred_{\mathrm{strict}}$.

So far, a junction acts on the lattice only through its faces. In our lattices, the ball of each junction also bears
the contact load and serves as a marker that the cameras track. Standard static condensation assumes no load inside the
condensed region. It can thus neither load the ball nor capture the local dip of a loaded ball relative to its faces. We keep a load $\vect p_v$ on the ball during the condensation, spread evenly over the mesh nodes of the ball. The energy
$W_v$ of the junction is then its strain energy minus the work of this load, condensed onto the faces. In terms of the face
motions $\vu_v$ and the ball load $\vect p_v$, it reads
\begin{equation}\label{eq:junc-energy}
  W_v(\vu_v;\vect p_v)=\tfrac12\,\vu_v\T\Kred_v\vu_v-\vect p_v\T\Rmean_v\vu_v-\tfrac12\,\vect p_v\T\Mball_v\vect p_v .
\end{equation}
Here $\Kred_v$ is the reduced stiffness of the relaxed interface from Eq.~\eqref{eq:junc-relax}. The recovery operator
$\Rmean_v$ maps the face motions to the displacement $\uball_v=\Rmean_v\vu_v$ of the ball that they carry, so the middle
term is the work of the ball load through the face motions. The ball compliance $\Mball_v$ in the last term gives the
local dip of the ball under its load. We obtain it from the same condensation, as the
mean displacement of the ball under a unit load with the rigid motions of all faces held. The ball thus moves by
$\Rmean_v\vu_v+\Mball_v\vect p_v$, the displacement that the faces carry plus the dip. The dip matters at every loaded
ball that a camera observes. The condensation also gives the rotation of the ball from the face motions.

The condensed model fully describes a junction within linear elasticity. However, the junctions of a deforming lattice
can undergo large rotations, which a linear model mistakes for deformation. As for the beams, we evaluate the model in a frame that follows the junction. The frame
moves with the mean translation of the faces and turns with $\mat R_v=\polar\big(\sum_f\mat R_f\big)$, the rotation
closest to the sum of the face rotations $\mat R_f=\Exp(\vpsi_f)$. Relative to this frame, the face motions become small
local motions $\veps_v$, which replace $\vu_v$ in the first term of Eq.~\eqref{eq:junc-energy}. A junction can thus rotate by any amount
without storing energy. The ball displacement follows in the same frame. The ball moves with the frame and, relative to
it, by $\Rmean_v\veps_v$, which together give $\uball_v(\vu)$. The dip turns with the junction and becomes
$\mat R_v\Mball_v\mat R_v\T\vect p_v$.

In this frame, the operators of a junction stay fixed during a simulation. This lets us compute them offline and store
them in a library. Many junctions of a lattice have the same shape and differ only in orientation or in the numbering of
their struts. Such junctions share one entry, which we find by a key that ignores orientation and numbering. Our forward simulator and the inverse solver use this exact library.

\begin{figure}
  \centering
  \figinclude[width=\linewidth]{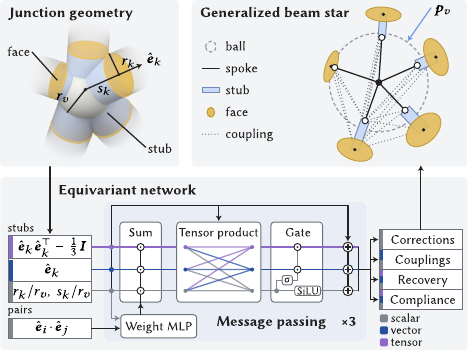}
  \caption{\textbf{Learned junction surrogate.}~~The input is the geometry of a junction, here a general junction of
  degree five. Each stub $k$ enters with its direction $\ehat_k$, radius $r_k$ and cut station $s_k$, with lengths
  scaled by the ball radius $r_v$. Three layers of equivariant message passing update the features of the stubs. Four
  read-out heads then define the generalized beam star, drawn in the same view as the input. Only the couplings of one
  stub are drawn, and the ball load $\vect p_v$ is shown in light blue.}
  \label{fig:surrogate}
\end{figure}

The optimizer, in contrast, changes the junction geometry continuously and needs the derivatives of the operators with
respect to this geometry. The exact condensation cannot provide these derivatives. Each new geometry requires a new mesh, so the
condensed operators jump between nearby geometries. A beam star offers a smooth alternative. It joins the ball center to
every face through two beams, a spoke inside the ball and a stub outside it. Yet this beam model misses how the
solid ball deforms and how neighboring struts merge near it. The beam star behaves neither consistently stiffer nor
consistently softer than the solid junction, so an optimizer driven by it would pursue a different objective.

We therefore keep the beam star only as a skeleton and let a smooth equivariant neural surrogate correct it
(Fig.~\ref{fig:surrogate}). The network takes the direction, radius and cut station of each stub as input. It treats
each stub as a node with scalar, vector and tensor features. Three layers of message passing exchange these features
between every pair of stubs. In each layer, every stub first sums the features of the other stubs, with a weight for
each pair that depends on the angle between the two stubs and on their scalar features. A tensor product then combines
this sum with the stub's own features. This is the only step where the three feature types mix. Finally, a gate
applies a nonlinearity to the scalars, which then scale the vectors and tensors. These steps keep the network exactly
equivariant under rotations, reflections and relabeling of the stubs.

After the last layer, four read-out heads output corrections to the beam star, couplings between every pair of stubs,
the recovery operator and the ball compliance. We call the corrected model a generalized beam star. Whatever the network
predicts, the stiffness is symmetric positive semidefinite and vanishes only on rigid motions, the recovery operator
reproduces rigid motions, and the ball compliance is positive definite. The operators thus stay physically valid even
where the network is inaccurate, so the design loop stays stable. We train
the network on sampled solid junctions, labeled by the exact condensation, and use it only inside its training domain.

\subsection{Assembly and Forward Solve}\label{sec:sim-solve}

With the struts and the junctions modeled, we now assemble the whole lattice. Their energies depend only on the motions
of the faces, which we stack into the vector $\vu$ of all unknowns. The total energy of the lattice is then
\begin{equation}\label{eq:sim-total}
  \Pi(\vu)=\sum_{e\in\Eset}W_e(\vu_e)+\sum_{v\in\Vset}\tfrac12\,\veps_v\T\Kred_v\veps_v
  -\sum_{v\in\Vset}\vect p_v\T\Rmean_v\vu_v .
\end{equation}
Here $W_e$ is the energy of strut $e$ with its interior nodes eliminated. The middle sum holds the strain energies of the
junctions in their frames. The last sum is the work of the ball loads through the face motions. The recovery operators $\Rmean_v$
in this sum stay fixed at the rest shape, so the loads are conservative and the tangent stiffness stays
symmetric. We drop the last term of Eq.~\eqref{eq:junc-energy}, since it does not depend on $\vu$.

Before solving, we impose the boundary conditions as constraints. A clamp fixes the
position and orientation of a ball. The ball itself is not an unknown. Fixing the faces of its junction instead would
also hold the stubs and make the junction too stiff, so we constrain the rigid motion of the ball, which is
computed from the faces. Newton's method then solves for the equilibrium under the clamps over a few load steps, with a line search on the
residual. It enforces the constraints by an augmented Lagrangian and updates the multipliers within the same
iterations. Each iteration solves a sparse linear system with the tangent stiffness $\mK$ by conjugate gradients (CG). The
preconditioner $\widehat{\mK}$ inverts the junction blocks of $\mK$ exactly. On large lattices, we also group the
junctions into patches and add a smoothed-aggregation coarse space~\cite{vanek1996sa}, which corrects slowly varying
errors through the rigid motions of these patches. The number of iterations then barely grows with the lattice size.
Algorithm~\ref{alg:sim-solve} summarizes the forward solve.

\begin{algorithm}[t]
  \caption{Forward simulation.}
  \label{alg:sim-solve}
  \begin{algorithmic}[1]
    \Require lattice $\G$, ball loads $\vect p_v$, clamped balls $\mathcal C$, load steps $N$
    \Ensure face motions $\vu$ and ball displacements
    \State get $\Kred_v,\Rmean_v,\Mball_v$ from the library or the surrogate
    \State $\vu\gets\vect 0$,\quad interior nodes $\vui\gets\vect 0$,\quad multipliers $\gets\vect 0$
    \For{$k=1,\dots,N$} \Comment{load steps}
      \Repeat \Comment{Newton iterations}
        \State update the multipliers if a clamp is violated
        \ForAll{struts $e\in\Eset$ in parallel}
          \State condense its interior nodes onto its faces
        \EndFor
        \ForAll{junctions $v\in\Vset$ in parallel}
          \State compute its force and tangent from $\veps_v$
          \State add the clamp term if $v\in\mathcal C$
        \EndFor
        \State assemble $\vect g$, $\mK$ of Eq.~\eqref{eq:sim-total} at load factor $k/N$
        \If{first iteration of the load step}
          \State invert the junction blocks of $\mK$ into $\widehat{\mK}$
          \State add a coarse space on aggregated patches
        \EndIf
        \State solve $\mK\vect d=-\vect g$ by conjugate gradients with $\widehat{\mK}$
        \State recover the interior step $\vect d^{\mathrm i}$ from $\vect d$
        \State $\tau\gets$ line search on $\|\vect g\|$ along $(\vect d,\vect d^{\mathrm i})$
        \State $\vu\gets\vu+\tau\vect d$,\quad $\vui\gets\vui+\tau\vect d^{\mathrm i}$
      \Until{$\|\vect g\|$ and the clamp violation are small}
    \EndFor
    \State \Return $\vu$ and the ball displacements $\uball_v(\vu)+\mat R_v\Mball_v\mat R_v\T\vect p_v$
  \end{algorithmic}
\end{algorithm}

\section{Inverse Problem for Contact Forces}\label{sec:inversion}

The inverse solver runs the simulator backward. It estimates the contact forces on the lattice from the ball motions that
the cameras track. We place one unknown 3D force on every ball that an object can touch, except the clamped ones. A force on a clamped
ball goes straight into the clamp and hardly moves any ball, so no measurement could identify it. The other touchable
balls form the support set $\Sset$ of Fig.~\ref{fig:setting}. Their forces are the ball loads $\vect p_v$ of
Eq.~\eqref{eq:sim-total}, and we stack them into the vector $\vp$. We assume quasi-static loading but nothing about the
number, shape or location of the contacts.

The data come from the cameras, which track the balls of the observed set $\Oset$. These balls may belong to $\Sset$,
as in Fig.~\ref{fig:setting}, or not, for instance when an object touches only the top face and the cameras see only the
sides. Each camera that sees a ball $v$ measures its displacement only within its image plane, with a precision that
differs from ball to ball. We collect these measurements in $\vy_v$. The simulator predicts the full 3D displacement
of the same ball as in Sec.~\ref{sec:sim-junctions}, evaluated in the frame of its junction. Beyond the displacement $\uball_v$ that the
faces carry, a loaded ball also dips under its own force, so the prediction depends on $\vp$ directly,
\begin{equation}\label{eq:inv-obs}
  \vo_v(\vu,\vp)=\uball_v(\vu)+\mD_v\vect p_v,\qquad \mD_v=\mat R_v\Mball_v\mat R_v\T .
\end{equation}
We compare the prediction $\vo_v$ with the measurement $\vy_v$ through the information matrix $\mat\Omega_v$. It weights
the measured directions by the inverse noise variance of the ball. If a single camera sees the ball, the matrix vanishes
along the viewing direction. If several cameras see it, their contributions add up.

Fitting the measurements alone may leave the forces undetermined. In some setups, an object can touch the lattice
over a large part of its surface, while the cameras observe only one side. The unknowns then far outnumber the
measurements. Even when the data determine every force, noise in the data can produce large spurious forces. We
therefore add a prior that prefers smooth force fields. It penalizes the differences between the forces of neighboring touchable balls, together with a
small penalty on the size of each force. Two touchable balls count as neighbors when they are
no farther apart than the longest edge of their minimum spanning tree, which keeps the neighbor graph connected without
a threshold set by hand. The estimate
minimizes
\begin{equation}\label{eq:inv-phi}
  \Phi(\vp)=\tfrac12\sum_{v\in\Oset}(\vo_v-\vy_v)\T\mat\Omega_v(\vo_v-\vy_v)+\tfrac{\alpha}{2}\,\vp\T\mGam\vp ,
\end{equation}
where $\mGam$ holds the prior and $\alpha$ sets its weight. The predictions are evaluated at the equilibrium $\vu=\vu^*(\vp)$ under the forces $\vp$. Minimizing $\Phi$ finds the force field that is most probable under Gaussian measurement noise and the prior,
known as the maximum a posteriori estimate~\cite{kaipio2005statistical}.

We minimize $\Phi$ with Gauss--Newton steps. Each step solves
\begin{equation}\label{eq:inv-step}
  (\mJ\T\mat\Omega\mJ+\alpha\mGam+\lambda_{\mathrm{LM}}\Id)\,\delta\vp=-\nabla\Phi ,
\end{equation}
where $\lambda_{\mathrm{LM}}$ is a Levenberg--Marquardt damping, $\mat\Omega$ collects the information matrices and
$\mJ$ is the sensitivity of all predictions to all forces. By the chain rule,
$\mJ=\mJo\mK^{-1}\mB+\mD$, where $\mB$ maps the forces to face loads, $\mJo$ maps face motions to predictions and
$\mD$ holds the dip. Because of $\mK^{-1}$, the matrix $\mJ$ is dense, and each of its columns costs a full
tangent solve. With thousands of unknown forces, forming $\mJ$ would thus take thousands of tangent solves. The gradient of $\Phi$, in
contrast, needs only one adjoint solve for $\vect w$,
\begin{equation}\label{eq:inv-grad}
  \mK\vect w=\mJo\T\mat\Omega(\vo-\vy),\qquad
  \nabla\Phi=\alpha\mGam\vp+\mB\T\vect w+\mD\T\mat\Omega(\vo-\vy).
\end{equation}
The last term comes from the dip and needs no solve with $\mK$.

Sparse Gauss--Newton (SGN)~\cite{zehnder2022sgn} extends the advantage of the adjoint method from the gradient to the
step. It computes the step of Eq.~\eqref{eq:inv-step} without forming $\mJ$, keeping the linearized equilibrium as a
constraint with the multiplier $\delta\vect\ell$ instead of eliminating it. The step then follows from the sparse saddle-point system
\begin{equation}\label{eq:inv-kkt}
  \begin{bmatrix}\mat A&\mat E&\mK\\ \mat E\T&\mat C&-\mB\T\\ \mK&-\mB&\mat 0\end{bmatrix}
  \begin{bmatrix}\delta\vu\\ \delta\vp\\ \delta\vect\ell\end{bmatrix}
  =\begin{bmatrix}\vect 0\\ -\nabla\Phi\\ \vect 0\end{bmatrix},
\end{equation}
with $\mat A=\mJo\T\mat\Omega\mJo$, $\mat E=\mJo\T\mat\Omega\mD$,
$\mat C=\alpha\mGam+\lambda_{\mathrm{LM}}\Id+\mD\T\mat\Omega\mD$ and the adjoint gradient on the
right-hand side. Eliminating $\delta\vu$ and $\delta\vect\ell$ from this system recovers exactly
Eq.~\eqref{eq:inv-step}. Unlike the classic Gauss--Newton system, every block of the SGN system is sparse, and none
involves $\mK^{-1}$.

We solve this saddle-point system with GMRES~\cite{saad1986gmres} and the constraint
preconditioner~\cite{keller2000constraint}
\begin{equation}\label{eq:inv-pre}
  \mat P=\begin{bmatrix}\mat 0&\mat 0&\widehat{\mK}\\ \mat 0&\widehat{\mat C}&-\mB\T\\ \widehat{\mK}&-\mB&\mat 0\end{bmatrix}.
\end{equation}
Here $\widehat{\mat C}$
is the diagonal of $\alpha\mGam+\lambda_{\mathrm{LM}}\Id$, and $\widehat{\mK}$ is the simulator's preconditioner.

\begin{algorithm}[t]
  \caption{Inverse solver for contact forces.}
  \label{alg:inv-loop}
  \begin{algorithmic}[1]
    \Require sets $\Sset$ and $\Oset$, data $\vy$ with $\mat\Omega$, prior weight $\alpha$
    \Ensure forces $\vp$ on the support set, $\vect F$ and $\cP$ with error bars
    \State build $\mGam$ on the neighbor graph of $\Sset$
    \State $\vp\gets\vect 0$,\quad $\vu\gets\vu^*(\vp)$,\quad $\lambda_{\mathrm{LM}}\gets\lambda_0$
    \State compute $\nabla\Phi$ at $\vu$ by Eq.~\eqref{eq:inv-grad}
    \While{$\|\nabla\Phi\|>\epsilon$} \Comment{SGN steps}
      \Repeat \Comment{Levenberg--Marquardt}
        \State solve Eq.~\eqref{eq:inv-kkt} for $\delta\vp$ by preconditioned GMRES
        \State $\vu'\gets\vu^*(\vp+\delta\vp)$, warm-started from $\vu$
        \If{$\Phi(\vp+\delta\vp)<\Phi(\vp)$}
          \State $\vp\gets\vp+\delta\vp$,\quad $\vu\gets\vu'$,\quad $\lambda_{\mathrm{LM}}\gets\lambda_{\mathrm{LM}}/10$
        \Else
          \State $\lambda_{\mathrm{LM}}\gets10\,\lambda_{\mathrm{LM}}$
        \EndIf
      \Until{the step is accepted}
      \State compute $\nabla\Phi$ at $\vu$ by Eq.~\eqref{eq:inv-grad}
    \EndWhile
    \State compute $\vect F$, $\cP$ and their error bars by Eqs.~\eqref{eq:inv-readout} and~\eqref{eq:inv-cov}
    \State \Return $\vp$, $\vect F$, $\cP$ and the error bars
  \end{algorithmic}
\end{algorithm}

Algorithm~\ref{alg:inv-loop} summarizes the inverse solver. It starts from $\vp=\vect 0$ at the rest shape. Up to the small initial damping, the first step
thus gives the estimate of the linearized model, and later steps correct it for the large deformation. After each step, a forward solve
at $\vp+\delta\vp$ starts from the accepted state, so every iterate is an equilibrium. We accept the step if it lowers
$\Phi$, and then reduce $\lambda_{\mathrm{LM}}$. Otherwise we keep the accepted state, raise $\lambda_{\mathrm{LM}}$ and
solve the saddle-point system again. The damping thus acts as a trust region~\cite{nocedal2006numerical}. The iteration
stops when the gradient of $\Phi$ becomes small.

The inverse solver yields the force field. In practice, users often also need the total force $\vect F$ and its
center of pressure $\cP$,
\begin{equation}\label{eq:inv-readout}
  \vect F=\sum_{v\in\Sset}\vect p_v,\qquad
  \cP=\frac{\sum_{v\in\Sset}(\hat{\vect n}\cdot\vect p_v)\,\vect x_v}{\sum_{v\in\Sset}\hat{\vect n}\cdot\vect p_v},
\end{equation}
where $\hat{\vect n}$ is the direction of $\vect F$. The inverse solver further reports how reliable these two quantities
are. At the converged estimate, we linearize the inverse problem and drop the damping, which only serves the iteration. Under Gaussian measurement noise, the estimate $\hat\vp$ then
scatters with the covariance
\begin{equation}\label{eq:inv-cov}
  \operatorname{Cov}[\hat\vp]=\mH^{-1}\mJ\T\mat\Omega\mJ\mH^{-1},\qquad \mH=\mJ\T\mat\Omega\mJ+\alpha\mGam .
\end{equation}
We collect the derivatives of $\vect F$ and $\cP$ with respect to $\vp$ in the six columns of a matrix $\mat G$. The
covariance $\mat G\T\operatorname{Cov}[\hat\vp]\,\mat G$ of $\vect F$ and $\cP$ then needs only the six columns of
$\mH^{-1}\mat G$, not the full matrix $\mH^{-1}$. With $\lambda_{\mathrm{LM}}=0$ and a column of $\mat G$ in place of
$-\nabla\Phi$, the saddle-point system of Eq.~\eqref{eq:inv-kkt} returns the matching column of $\mH^{-1}\mat G$. After
six such solves, one tangent solve with six right-hand sides applies $\mJ$ to $\mH^{-1}\mat G$ and gives the error
bars, again without forming $\mJ$.
They describe the scatter caused by the noise, but not the bias of the prior or the error of the model.

\section{Task-Driven Lattice Optimization}\label{sec:optimizer}

The optimizer adapts a lattice to a given task. It first designs the lattice geometry (Sec.~\ref{sec:opt-topology}).
For a visuotactile lattice, it then chooses the paint colors of the observed balls (Sec.~\ref{sec:opt-colors}).

\subsection{Topology Optimization}\label{sec:opt-topology}

\begin{figure*}
  \centering
  \figinclude[width=\linewidth]{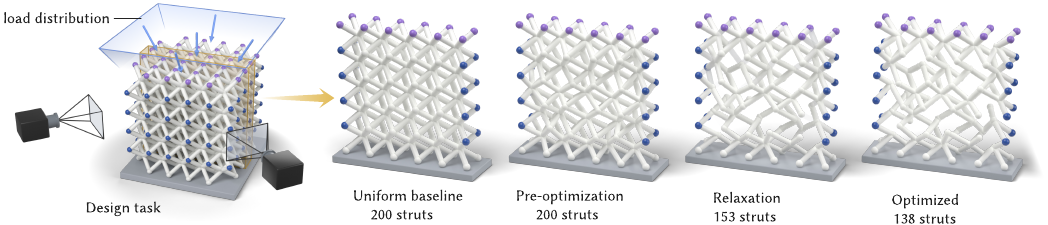}
  \caption{\textbf{Task-driven topology optimization.}~~The left image shows the design task. The light-blue frustum
  represents the distribution of the expected loads over the top face, whose balls carry the unknown forces (purple).
  Two cameras observe the balls on the left, front and right sides (dark blue). The yellow box marks one layer of
  cells. The row on the right follows this layer through Algorithm~\ref{alg:opt-loop} and gives its number of struts.
  The optimizer deletes struts mostly below the top layer of cells and thickens the struts near the loaded top.}
  \label{fig:opt-result}
\end{figure*}

A reference lattice with its boundary conditions, a load distribution and an objective $f$ together make up a complete
task. To minimize $f$ under constraints, the optimizer changes the reference lattice through four kinds
of variables, which we collect in the vector $\bm\mu$. Three of them are the strut radii, the interior ball radii and the interior ball positions. The balls on
the surface keep their positions and radii, since the task is defined on them. As in the ground-structure
approach~\cite{dorn1964automatic}, the optimizer may also delete struts but never add new ones. Every strut $e$
therefore carries an existence $z_e\in[0,1]$ as the fourth kind of variable.
The existence sets a stiffness factor $\eta_e=\eta_{\min}+(1-\eta_{\min})z_e$ for its strut, where $\eta_{\min}=0.01$
keeps the tangent stiffness invertible. In the strut model, this factor scales
the stiffness of the beam. In the junction surrogate, it scales the stub of the strut and the couplings of this stub.
As $\eta_e$ approaches zero, the junction model therefore approaches the junction without the strut.

The optimizer needs the gradient of $f$ with respect to $\bm\mu$. We compute it efficiently for any objective
that is a differentiable function of the sensitivity $\mJ$. As in Sec.~\ref{sec:inversion}, $\mJ=\mJo\mK^{-1}\mB+\mD$
maps the forces on the support set $\Sset$ to the predicted motions of the observed balls. We evaluate $\mJ$ at the
equilibrium state $\vu$ under a representative load of the task. Each variable $\mu$ changes both the operators and this
state, so the derivative of $f$ has two parts. For the first part, let $\partial_\mu$ be the
derivative at fixed $\vu$, $\mat Y=\partial f/\partial\mJ$ and $\mat X=\mK^{-1}\mB$. The chain rule and
$\partial_\mu(\mK^{-1})=-\mK^{-1}(\partial_\mu\mK)\mK^{-1}$ give
\begin{equation}\label{eq:opt-grad}
\begin{aligned}
  \partial_\mu f&=\tr\!\big(\mat Y\T\partial_\mu\mJ\big)
  =\tr\!\big(\mat Z\T(\partial_\mu\mB-\partial_\mu\mK\,\mat X)\big)\\
  &\quad+\tr\!\big(\mat Y\T(\partial_\mu\mJo\,\mat X+\partial_\mu\mD)\big)
\end{aligned}
\end{equation}
with $\mat Z=\mK^{-1}\mJo\T\mat Y$. The matrices $\mat X$ and $\mat Z$ are the same for all design variables, so
the whole gradient needs them only once. Of the two, $\mat X$ is already computed to evaluate $\mJ$, with one tangent
solve per force component on $\Sset$. Only $\mat Z$ needs new solves. Unlike the inverse
solver, the optimizer thus forms $\mJ$ explicitly. This stays affordable, because the lattices that we design are of
moderate size and we batch the solves on the GPU. During the optimization, the surrogate gives the operators of every junction and their derivatives. The
derivatives of $\mK$, $\mB$, $\mJo$ and $\mD$ with respect to one variable are local to a strut or a junction, so we
contract them with $\mat X$ and $\mat Z$ element by element. For the second part, the state changes by $\dd\vu/\dd\mu=-\mK^{-1}\partial_\mu\vect r$, where
$\vect r$ is the residual of the equilibrium. One adjoint solve gives the full derivative for all variables at once,
\begin{equation}\label{eq:opt-total}
  \frac{\dd f}{\dd\mu}=\partial_\mu f-\vect w\T\partial_\mu\vect r,\qquad \mK\vect w=\nabla_{\vu}f .
\end{equation}

With this gradient, the optimizer lowers $f$ under constraints. One constraint concerns the existences. Keeping
or deleting a strut is a discrete choice, which the existence $z_e\in[0,1]$ makes continuous so that the gradient can
act on it. To make every existence end up at $0$ or $1$, we introduce their grayness
\mbox{$g_{\mathrm{gray}}=\tfrac{1}{|\Eset|}\sum_{e\in\Eset}z_e(1-z_e)$} and keep it below $\delta$. Each term of
$g_{\mathrm{gray}}$ vanishes at \mbox{$z_e=0$} and \mbox{$z_e=1$} and is largest at \mbox{$z_e=1/2$}, so a smaller
$\delta$ pushes each existence closer to $0$ or $1$. Altogether, the optimizer solves
\begin{equation}\label{eq:opt-problem}
  \min_{\bm\mu}\;f\quad\text{s.t.}\quad g_i\le0\ \ \text{for all }i,\quad g_{\mathrm{gray}}\le\delta ,
\end{equation}
where the $g_i$ can be any differentiable constraints. We list the ones that we use at the end of this section. The gradient of each $g_i$ follows from
Eq.~\eqref{eq:opt-total} with $g_i$ in place of $f$. If $g_i$ concerns a single strut $e$, we write it as
\mbox{$g_i=z_e\,\bar g_i$}, where $\bar g_i$ is the constraint on the strut alone. A constraint on two struts carries
both existences as factors. A strut whose existence approaches zero thus stops restricting the design.
The optimization starts from the uniform baseline. It gives all struts of the reference lattice the same radius, chosen
as the smallest radius at which all constraints hold.

\begin{algorithm}[t]
  \caption{Topology optimization.}
  \label{alg:opt-loop}
  \begin{algorithmic}[1]
    \Require reference lattice $\G_0$, boundary conditions, load distribution, objective $f$
    \Ensure optimized lattice $\G$
    \State set up $f$ and the constraints of Eq.~\eqref{eq:opt-problem} on $\G_0$
    \State $\G\gets$ uniform baseline of $\G_0$
    \State optimize $r_e,r_v,\vect x_v$ by MMA \Comment{pre-optimization}
    \State $z_e\gets1$ for all $e\in\Eset$
    \For{$\delta=\infty,\,0.1,\,0.05,\,0.02,\,0.005,\,0.001$} \Comment{relaxation}
      \State delete the struts with $z_e\le0.02$ and repair $\G$
      \State optimize $r_e,r_v,\vect x_v,z_e$ by MMA with $g_{\mathrm{gray}}\le\delta$
      \Statex \Comment{$\vect x_v$ only from $\delta=0.02$ on}
    \EndFor
    \State delete the struts with $z_e<0.5$ and repair $\G$ \Comment{extraction}
    \State optimize $r_e,r_v,\vect x_v$ by MMA \Comment{refinement}
    \State \Return $\G$
  \end{algorithmic}
\end{algorithm}

Algorithm~\ref{alg:opt-loop} summarizes the optimization. Each of its optimization stages solves
Eq.~\eqref{eq:opt-problem} over the listed variables with the method of moving asymptotes (MMA)~\cite{svanberg1987mma}. In each iteration, MMA approximates $f$ and the constraints by convex functions built from
their values and the gradients of Eq.~\eqref{eq:opt-total}, and it moves the design to the minimizer of this
approximation within move limits. A pre-optimization first adjusts
the radii and positions of the uniform baseline without deleting any strut. The relaxation then
optimizes the existences together with the radii and positions, while a continuation lowers $\delta$ from no bound to $0.001$ in six segments. Each
segment first deletes the struts whose existence has dropped to $0.02$ or below. The junction positions stay fixed during the first three segments and are released afterwards, so the existences have
largely settled before the junctions start to move. In the last
segment, a sharper map from $z_e$ to $\eta_e$ gives a strut with $z_e=0.5$ almost no stiffness. After the relaxation, the extraction can therefore delete every strut with $z_e<0.5$ with
little effect on the lattice, and it keeps the others. If a deletion leaves a junction without support from below or lets its struts degenerate into a plane or a
line, a repair restores the deleted strut of this junction with the largest $z_e$. A final refinement
adjusts the radii and positions of the binary lattice. The exact library then checks the result. It meshes every
junction, and the lattice passes if it meets the constraints with the library and reaches a lower objective than the
uniform baseline. The row on the right of Fig.~\ref{fig:opt-result} follows one layer of cells through these stages.

The objective $f$ depends on the application. By default, the optimizer designs a visuotactile lattice, and the
objective measures how accurately the inverse solver recovers the loads. This objective takes the load distribution, which acts on a specified region of the lattice
surface, and the cameras around the lattice as inputs (Fig.~\ref{fig:opt-result}, left). From these inputs, we set up
the inverse problem once and freeze it for the whole optimization. Its support set $\Sset$ holds the balls in the
load region, and its observed set $\Oset$ holds the balls that the cameras see.
The information matrices $\mat\Omega$ and the prior $\mGam$ are defined on these surface balls, which do not take part
in the optimization, so both can be fixed. All designs are thus scored on the same inverse problem.

The load distribution may contain loads of any form on the load region, with a typical magnitude
$\ftyp$. To score a design, we predict the errors of the total force and the center of
pressure of Eq.~\eqref{eq:inv-readout} for each load of this distribution, without running the inverse solver. For this prediction, we
linearize the inverse problem at the equilibrium under the representative load, which presses the whole load
region evenly with a total force of $\ftyp$. The forward model is nearly linear at this magnitude, so this one
linearization serves all loads of the distribution. The predictions are then linear in the forces with the sensitivity $\mJ$, and
the minimizer of Eq.~\eqref{eq:inv-phi} has a closed form. Under Gaussian noise, the estimate $\hat\vp$ of the true
forces $\vp$ scatters around the mean
\begin{equation}\label{eq:opt-lin}
  \mathbb E[\hat\vp]=\vp-\alpha\mH^{-1}\mGam\vp
\end{equation}
with the covariance of Eq.~\eqref{eq:inv-cov}. The mean deviates from the truth by a systematic error,
since the prior decides the forces that the measurements cannot determine. The covariance describes the scatter
caused by the noise.

For one load of the distribution, let $b_F$ be the systematic error of the total force relative to its true magnitude $\|\vect F\|$, and let $s_F$ be
its relative standard deviation. For the center of pressure, let $b_C$ be the systematic error and $s_C$ the standard
deviation, both measured as lengths. The expected squared error of the load is then
\mbox{$\risk=b_F^2+s_F^2+(b_C^2+s_C^2)/\ell_C^2$}, where the length $\ell_C$ weighs the center of pressure against the total force. The objective
\begin{equation}\label{eq:opt-sense}
  f_{\mathrm{sense}}=\frac1N\sum_{t=1}^N\frac{\risk_t}{\risk_{0,t}}
\end{equation}
averages over the $N$ loads $t$ of the distribution, where $\risk_{0,t}$ is the error of the same load on the uniform
baseline. Each load thus counts by its own improvement. Since $\mJ\T\mat\Omega\mJ=\mH-\alpha\mGam$, the objective
$f_{\mathrm{sense}}$ depends on $\mJ$ only through $\mH$, and its derivative $\mat Y$ has a closed form.

The same optimization can also design how a lattice deforms under load, so that the lattice works as a compliant
mechanism with a specific function. The function is given by a few loads $\vp_k$ and the desired response to each,
such as the lift, tilt or twist of a group of balls. We predict each response linearly as $\phi_k=\vect c_k\T\mJ\vp_k$, where the vector $\vect c_k$
reads the response from the predicted motions of these balls. The objective
\begin{equation}\label{eq:opt-motion}
  f_{\mathrm{motion}}=\frac{\sum_k w_k\,(\phi_k-\phi_k^*)^2}{\sum_k w_k\,(\phi_{0,k}-\phi_k^*)^2}
\end{equation}
compares the responses with their targets $\phi_k^*$ under the weights $w_k$, relative to the responses $\phi_{0,k}$ of
the baseline. Other objectives that depend on $\mJ$ can be added in the same way.

The constraints of a task depend on how the lattice is used and made. A few of them apply to every task, whatever its
application. The first keeps the lattice away from buckling. We measure the distance to buckling by the stability factor
$\theta$ and keep it above $0.5$ under each of a few load scenarios of the task,
\begin{equation}\label{eq:opt-stab}
  \theta=\min_{\delta\vu\neq\vect 0}\frac{\delta\vu\T\mK\,\delta\vu}{\delta\vu\T\mKo\,\delta\vu}\ \ge\ 0.5 ,
\end{equation}
where $\delta\vu$ is a variation of the state $\vu$, $\mK$ is the tangent stiffness under the load and $\mKo$ the
stiffness at rest. The fraction compares the stiffness along a variation $\delta\vu$ under the load with the stiffness
at rest. The factor $\theta$ is thus the stiffness left along the weakest direction,
relative to rest. This factor equals one at rest and drops to zero when the lattice buckles, so the bound keeps each
load below roughly half of the buckling load. The second constraint limits the material volume to that
of the uniform baseline, so that the optimizer redistributes material instead of adding it. The third keeps every strut
at least as thick as the thinnest strut that the printer reproduces reliably. The remaining constraints
keep the geometry suitable for the exact library and the printer. For the library, the struts of a junction enclose a
minimum angle, and every strut has a minimum length and keeps a clearance to the other members. For the printer, each
strut rises above the print bed at a minimum inclination, every junction above the bed rests on a strut below it, and
the exposed underside of each interior ball stays small. Each application can add further constraints as needed.

\subsection{Color Optimization}\label{sec:opt-colors}

The accuracy of a visuotactile lattice depends not only on its geometry but also on how well the cameras measure the
balls. The cameras find a ball by the paint on its cap. Our detector separates each painted cap from the white lattice
by its chromaticity and takes the centroid of the segment. The paint thus decides whether a ball is found and how
precisely. A paint that works in one scene can fail in another. Under warm light, a purple cap fades toward gray, and
on a wooden background, a yellow cap merges with the background. Once the geometry is fixed, the optimizer therefore
chooses the paints of the observed balls for a range of scenes. It picks at most $M$ paints from a given palette, such
as the chromatic patches of the ColorChecker chart~\cite{mccamy1976colorchecker}, and assigns one paint to each
observed ball.

We set up these scenes virtually, following the environment in which the lattice will work. They vary the background
and the color temperature, direction and intensity of the light, and each of these factors takes a few levels. An
orthogonal array~\cite{hedayat1999orthogonal} reduces the combinations of the levels to $Q$ conditions, in which every
pair of levels of any two factors appears equally often. A synthetic bench renders the camera views of the design
under each condition. It runs our detector on noisy renders and records whether each ball is detected and how much its
centroid scatters, for every camera, paint and condition. The scatter gives the noise level $\sigma_{v,c}(a_v,q)$ of
ball $v$ in camera $c$ under condition $q$, when the ball has the paint $a_v$. An undetected ball has an infinite noise
level. The information matrix of the ball is then
\begin{equation}\label{eq:opt-color-omega}
  \mat\Omega_v(a_v,q)=\sum_c\frac{\mat P_c\T\mat P_c}{\sigma_{v,c}^2(a_v,q)} ,
\end{equation}
where $c$ runs over the cameras that see the ball and $\mat P_c$ projects a displacement onto the image plane of camera
$c$. An undetected ball thus drops out of the measurements.

Since the geometry is fixed, $\mJ$ is computed once, and only these information matrices change with the paints. The objective
\begin{equation}\label{eq:opt-color}
  f_{\mathrm{color}}(\vect a)=\frac1{QN}\sum_{q=1}^{Q}\sum_{t=1}^{N}\risk_t(\vect a,q)
\end{equation}
averages the error $\risk$ over the $N$ loads of the distribution and the $Q$ conditions, where $\vect a$ holds the
paints of all observed balls. This objective needs no new tangent solves, so it is cheap to evaluate. We can therefore
enumerate every subset of up to $M$ paints. Within each subset, a coordinate descent
assigns the paints ball by ball.

\section{Experimental Results}\label{sec:results}

We implemented the simulator, the inverse solver and the topology optimization in C++, with all system solves in CUDA on
the GPU. We built the exact library on the CPU, meshing the solid junctions with Gmsh~\cite{geuzaine2009gmsh} and
condensing them with the PARDISO solver of Intel oneMKL. We trained the surrogate with PyTorch~\cite{paszke2019pytorch}
and used the same network for all design tasks. The detector, the synthetic bench and the color optimization are
written in Python with OpenCV~\cite{bradski2000opencv}. We measured all timings on a desktop computer with a 16-core AMD
Ryzen 9 9950X3D CPU and an NVIDIA GeForce RTX 5090 GPU. The supplementary video shows animations of the results.
We will release our code upon publication.

\subsection{Forward Simulation}\label{sec:res-sim}

We first compare the simulator with FEM on finite lattices of four cell types, the BCC, octet, Kelvin and diamond cells.
Each finite lattice is clamped at its bottom layer of junctions, and a uniform pressure on its top layer moves the top
balls by up to 2\,mm. The FEM meshes the union of struts and balls with second-order tetrahedra and uses a Neo-Hookean
material with Young's modulus 25\,MPa and Poisson's ratio 0.45, the same as our model. Since neighboring struts meet at
sharp notches, the FEM converges slowly as the mesh is refined. We refine the meshes of these lattices up to five
elements across a strut, which gives up to five million degrees of freedom and takes up to 66\,GB of memory. One more
refinement would need about twice as much, more than our 128\,GB machine can hold. We therefore extrapolate the
displacements from the two finest meshes to mesh convergence. The extrapolation assumes that the error falls as
$h^{2\lambda}$ with the element size $h$, where $\lambda$ is the notch exponent given by \citet{williams1952stress}.
At this resolution, the memory limits the FEM to lattices of $2^3$ cells of every type and of $3^3$ BCC cells. Even
on these lattices, one load case on the finest mesh takes the FEM between a few minutes and more than an hour, $10^3$ to
$10^4$ times longer than our simulator. We measure the error of a finite lattice
as the median displacement error of its junctions, relative to their median displacement in the FEM. For an infinite
lattice, we compute the effective Young's modulus from a single cell with periodic boundary conditions. This cell is
small enough for meshes with up to eight elements across a strut.

We compare five junction models with FEM, all combined with the same strut model. The first uses the relaxed interface.
Its exact library meshes each junction with second-order tetrahedra of size 0.2\,mm. Each face warps in 78 modes, built
from the Zernike polynomials up to order six. The learned surrogate replaces the library as in the design loop. Two
further models replace the relaxed interface by the two standard ways to join a solid to a beam, the strict and the dual
interface. The last replaces every junction by the beam star, the point junction of classical beam models.

\begin{table}[t]
  \caption{\textbf{Comparison with FEM.}~~The table lists errors in percent against the FEM solution extrapolated to
  mesh convergence. The FEM column gives the error of the finest FEM mesh, and the other columns compare five junction
  models. For a finite lattice, the entry is the median displacement error of its junctions under a uniform pressure
  on the top face at the working load. The infinite lattice ($\infty$) is a single cell with periodic boundary
  conditions, and its entry is the error of the effective Young's modulus.}
  \label{tab:sim-fem}
  \small
  \setlength{\tabcolsep}{4pt}
  \begin{tabular*}{\linewidth}{@{\extracolsep{\fill}}llrrrrrr@{}}
    \toprule
    Cell & Size & FEM & Relaxed & Surrogate & Strict & Dual & Beam star\\
    \midrule
    BCC     & $2^3$    & 1.59 & 0.35 & 0.22 & 2.84 & 3.48 & 12.85 \\
            & $3^3$    & 1.76 & 0.36 & 0.21 & 2.62 & 3.57 & 15.03 \\
            & $\infty$ & 1.43 & 1.34 & 0.69 & 1.51 & 4.30 & 20.48 \\
    \midrule
    Octet   & $2^3$    & 1.30 & 2.15 & 3.26 & 8.39 & 1.13 & 13.19 \\
            & $\infty$ & 1.01 & 1.30 & 3.44 & 10.80 & 1.90 & 18.84 \\
    \midrule
    Kelvin  & $2^3$    & 1.87 & 1.19 & 1.27 & 3.38 & 3.66 & 5.08 \\
            & $\infty$ & 0.77 & 1.82 & 2.03 & 5.62 & 2.99 & 4.62 \\
    \midrule
    Diamond & $2^3$    & 0.81 & 1.29 & 1.05 & 2.09 & 3.68 & 13.50 \\
            & $\infty$ & 0.40 & 1.73 & 1.93 & 4.89 & 1.82 & 22.44 \\
    \bottomrule
  \end{tabular*}
\end{table}

Table~\ref{tab:sim-fem} lists the errors. Under the uniform pressure, our simulator stays within 2.2\% of FEM on every
finite lattice, and its effective Young's moduli are within 1.9\%. These errors are about as large as the remaining
error of the finest FEM mesh. The effective Young's moduli show that the strict interface makes every lattice too stiff
and the dual interface too soft, with FEM between the two. In almost all cases, the relaxed interface is closer to FEM
than both. The surrogate stays close to the relaxed model and is thus accurate enough for the topology optimization. The
beam star has large errors that change in size and sign between cell types, so no general correction can remove them.

\begin{figure}[t]
  \centering
  \figinclude[width=\linewidth]{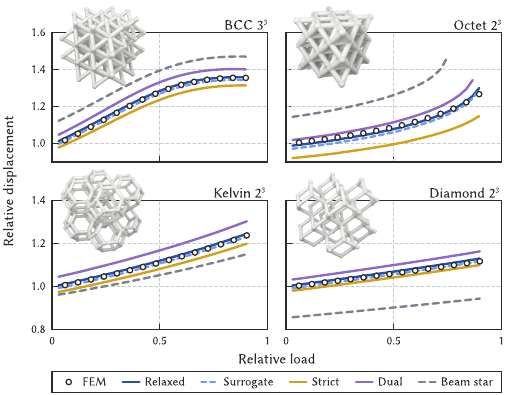}
  \caption{\textbf{Load--displacement curves.}~~The plots show the four lattices of the comparison with FEM under a
  growing uniform pressure. The load is relative to the buckling load of the FEM. The mean vertical displacement of
  the top face is relative to the linear response of the FEM at the same load. Circles mark the FEM solution on the
  finest mesh, and each line shows one junction model. The relaxed model and the surrogate stay within 3\% of FEM,
  while the beam star deviates by up to 25\%.}
  \label{fig:sim-curves}
\end{figure}

\begin{figure}[t]
  \centering
  \figinclude[width=\linewidth]{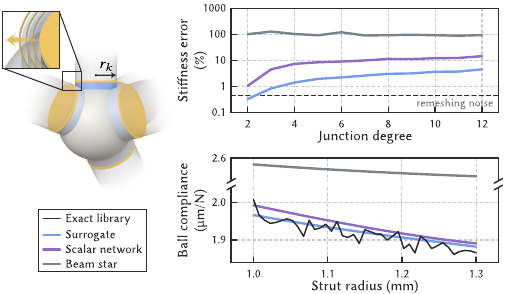}
  \caption{\textbf{Surrogate on single junctions.}~~The top plot shows the median stiffness error of the surrogate, the
  scalar network and the plain beam star on junctions held out from training, against the junction degree. The dashed
  line marks the remeshing noise of the exact library. The bottom plot shows the ball compliance of the junction at
  the left for the exact library and the same three models. The radius $r_k$ of the top strut grows from the yellow
  face to the outermost yellow ring of the close-up. The surrogate is more accurate than the scalar network and varies
  smoothly with the radius, while the library jumps with every new mesh.}
  \label{fig:sim-surrogate}
\end{figure}

Fig.~\ref{fig:sim-curves} extends the comparison beyond this working load, using the largest finite lattice of each cell
type. We raise the uniform pressure in 30 equal steps until the lattice nearly loses its stability, and record the mean
vertical displacement of the top junctions at every step. For these curves, the FEM uses its finest mesh. Both axes of
the figure are relative to FEM. For the relative load, we divide the load by the buckling load of FEM. For the relative
displacement, we divide the displacement by the linear response of FEM, which is what FEM would predict at the same load
if the lattice stayed linear. The FEM curves therefore start at one.

The curves show that the lattices soften as the load grows, and near the buckling load their displacement exceeds the
linear response by more than 10\%. The relaxed model and the surrogate follow this softening on every lattice and stay
within 3\% of FEM. As with the effective moduli, the strict and dual interfaces enclose FEM, and the strict interface
underestimates the displacement by up to 9\%. The beam star deviates from FEM by up to 25\%, and the sign of its error
changes with the cell type.

We further test the surrogate on single junctions, where we can compare it with the exact library directly.
Fig.~\ref{fig:sim-surrogate} checks whether the surrogate reproduces the library on junctions that it has not seen in
training, and whether it changes smoothly with the junction geometry, where the library jumps with every new mesh. To
see what the equivariant message passing contributes, we also train a scalar network that keeps the skeleton and the
training of the surrogate but drops this message passing. Its stub features are scalars only, so it builds the couplings of each pair of stubs in a frame spanned by
their two directions.

\begin{figure}[t]
  \centering
  \figinclude[width=\linewidth]{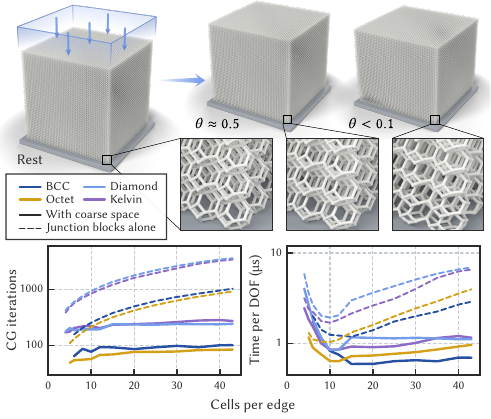}
  \caption{\textbf{Scalability to large lattices.}~~The top row shows a lattice of $50^3$ Kelvin cells compressed by a
  uniform pressure (light blue) until it nearly buckles, labeled by its stability factor $\theta$. The close-ups under
  it show the cells at a bottom corner in the same three states. The plots at the bottom show the number of CG
  iterations per Newton iteration and the time per load step divided by the number of degrees of freedom (DOF),
  against the number of cells per edge. Colors mark the four cell types. Solid lines add the coarse space, and dashed
  lines use the junction blocks alone. With the coarse space, the number of CG iterations stays nearly constant, and
  on large lattices so does the time per DOF.}
  \label{fig:sim-scale}
\end{figure}

The top plot compares the stiffness of the surrogate, the scalar network and the plain beam star with that of the
library on 445 junctions of degree two to twelve that we held out from training. As a reference, two exact condensations of the same junction
on different meshes differ in stiffness by 0.45\%, the remeshing noise of the library. The surrogate has a median
stiffness error of 2.2\% on these junctions, while the plain beam star is off by 94\%. The scalar network has
a median error of 9.2\%, about four times that of the surrogate, and is less accurate on every held-out junction. The form
of its couplings alone sets a lower limit on this error. Even fitted to each junction on its own, couplings of this form
leave a stiffness error of 7 to 10\% at degrees ten to twelve, whereas couplings of the surrogate's form stay below
0.5\%. Only at degree two, where a junction acts like a bent beam, does the error of the scalar network stay near
1\%. The equivariant message passing therefore matters at every junction where three or more struts meet.

The bottom plot shows why the optimizer needs the surrogate. It follows the ball compliance of the library, the two
networks and the beam star while one strut radius of a junction grows in small steps. As the strut thickens, the ball
compliance of the library falls, but it rises in 17 of the 40 steps and scatters by up to 1.5\% around its smooth
trend, because every radius gets a new mesh. The surrogate falls at every step and stays within 1.2\% of the library's
trend. The scalar network also falls smoothly but lies above this trend by up to 1.7\%, and the beam star lies about a
third above it. The surrogate thus gives the optimizer what the library cannot, smooth operators that stay close to the
exact ones.

\begin{table}[t]
  \caption{\textbf{Force recovery from FEM data.}~~The table lists the percentage errors in the total force, the
  pressure field and the center of pressure that the inverse solver recovers from FEM data under the uniform pressure
  at the working load. The reference is the FEM solution extrapolated to mesh convergence. The field error compares
  the pressure on the top balls, and the error of the center is relative to the edge length of the lattice. The FEM
  column gives the error of the finest FEM mesh itself in the total force. The infinite lattice ($\infty$) is the
  periodic cell of Table~\ref{tab:sim-fem}. Its entries give the error of the recovered pressure in place of the total
  force.}
  \label{tab:inv-fem}
  \small
  \setlength{\tabcolsep}{4pt}
  \begin{tabular*}{\linewidth}{@{\extracolsep{\fill}}llrrrrrrr@{}}
    \toprule
    & & & \multicolumn{3}{c}{Relaxed} & \multicolumn{3}{c}{Beam star}\\
    \cmidrule(lr){4-6}\cmidrule(l){7-9}
    Cell & Size & FEM & Force & Field & Center & Force & Field & Center\\
    \midrule
    BCC     & $2^3$    & 0.88 & 0.34 & 0.37 & 0.04 & 11.22 & 23.11 & 0.00 \\
            & $3^3$    & 1.73 & 0.34 & 1.18 & 0.03 & 13.19 & 20.70 & 0.00 \\
            & $\infty$ & 1.42 & 1.34 & -- & -- & 20.54 & -- & -- \\
    \midrule
    Octet   & $2^3$    & 1.32 & 1.95 & 2.15 & 0.07 & 14.19 & 14.90 & 0.00 \\
            & $\infty$ & 1.00 & 1.57 & -- & -- & 17.34 & -- & -- \\
    \midrule
    Kelvin  & $2^3$    & 2.02 & 0.93 & 1.98 & 0.00 & 6.03 & 6.05 & 0.00 \\
            & $\infty$ & 0.80 & 1.83 & -- & -- & 5.04 & -- & -- \\
    \midrule
    Diamond & $2^3$    & 0.84 & 0.50 & 1.48 & 0.03 & 16.63 & 17.01 & 0.00 \\
            & $\infty$ & 0.41 & 1.73 & -- & -- & 23.10 & -- & -- \\
    \bottomrule
  \end{tabular*}
\end{table}

\begin{figure*}[t]
  \centering
  \figinclude[width=\linewidth]{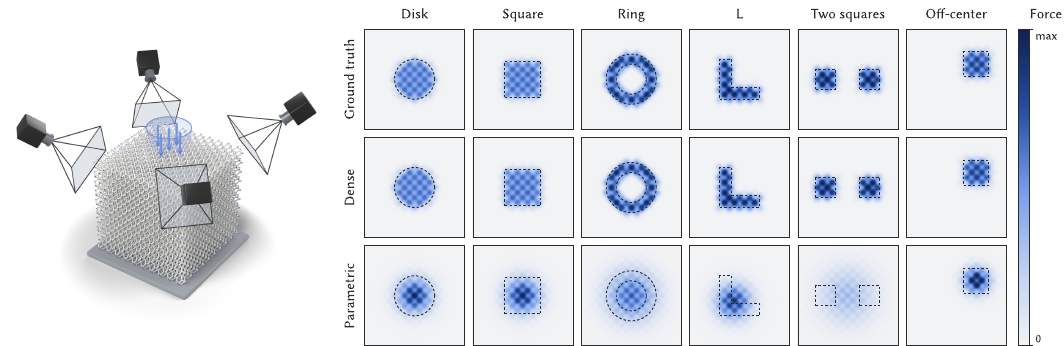}
  \caption{\textbf{Dense versus parametric force maps.}~~The image on the left shows the setup on a lattice of $10^3$
  diamond cells, with a disk load and the four cameras. The maps show the forces on the top balls under the six load
  shapes, whose outlines are dashed. Their rows give the ground truth, the dense estimate and the parametric estimate.
  Each column is scaled to its largest force. Only the dense estimate reproduces the shapes.}
  \label{fig:inv-shapes}
\end{figure*}

Fig.~\ref{fig:sim-scale} tests how the simulator scales to lattices far beyond the reach of FEM. Every Newton
iteration solves its linear system by conjugate gradients. With the junction blocks alone as the preconditioner, each
conjugate-gradient iteration carries information across only one strut, so their number grows with the lattice. The
coarse space of Sec.~\ref{sec:sim-solve} should keep this number nearly constant, so that the time per load step
grows only in proportion to the number of degrees of freedom. We test this on small to large cubes of all four cell
types, built and loaded like the lattices of the comparison with FEM. The largest has over 54 million degrees of freedom.
We solve every lattice twice, once with the junction blocks alone and once with the coarse space added. For each run,
we record the number of CG iterations per Newton iteration and the time per load step.

Both runs reach the same solution, so the coarse space changes only the cost. In the left plot, the number of CG
iterations with the junction blocks alone grows linearly with the number of cells per edge, while with the coarse
space it stays nearly constant. In the right plot, fixed costs dominate on small lattices. On larger ones, the time
per degree of freedom with the coarse space hardly changes, so the time per load step grows in proportion to the
number of degrees of freedom. With the junction blocks alone, this time keeps rising, and on the largest lattices a
load step takes 4.1 to 6.2 times longer.

\subsection{Inverse Problem}\label{sec:res-inv}

We first apply the inverse solver to the FEM solutions of Sec.~\ref{sec:res-sim}. These data come from a different and more accurate model
than our simulator, so they carry a model error, as real measurements do. Data made by our simulator would hide this
error, a mistake known as the inverse crime~\cite{kaipio2005statistical}. We
use all lattices of Table~\ref{tab:sim-fem} under the uniform pressure at the working load. We run the inverse solver twice,
once with the relaxed model and once with the beam star in place of every junction. To isolate the model error from noise
and missing data, we give the inverse solver the most data it can have, the 3D displacements of all balls that are not
clamped, without
noise. Its unknown forces sit on the balls of the top face, and it uses no prior. The FEM solution extrapolated to mesh
convergence again serves as the reference. On an infinite lattice, the inverse solver recovers the pressure on the periodic
cell from the cell's FEM deformation.

Table~\ref{tab:inv-fem} lists the errors. With the relaxed model, the error of the total force stays below 2\% on every
lattice, about as large as the error of the finest FEM mesh. The recovered pressure on the top balls differs from
the applied one by 0.4 to 2.2\%. The center of pressure is off by less than 0.1\% of the edge length. When the data
come from our simulator, the recovered forces have a relative error below $10^{-4}$ for either junction model, so the inverse solver itself adds no error. The remaining error comes from the forward model. With the beam star, whose forward errors are far larger, the total force is off by 5
to 23\% and the pressure on the top balls by 6 to 23\%. Since these lattices and the load are symmetric, the beam star recovers the center of pressure exactly. On an asymmetric lattice under the same test, the center error of the beam star is 0.4\% of the edge
length, more than four times that of the relaxed model.

\begin{table*}[t]
  \caption{\textbf{Loads of different shapes.}~~The table lists the percentage errors of the dense and the parametric
  estimate in the total force, the force field and the center of pressure on lattices of $10^3$ cells. Both estimates
  use camera data that our simulator generates without noise. The field error compares the forces on the top balls,
  and the error of the center is relative to the edge length of the lattice.}
  \label{tab:inv-shapes}
  \small
  \setlength{\tabcolsep}{2.5pt}
  \begin{tabular*}{\linewidth}{@{\extracolsep{\fill}}llrrrrrrrrrrrrrrrrrr@{}}
    \toprule
    & & \multicolumn{3}{c}{Disk} & \multicolumn{3}{c}{Square} & \multicolumn{3}{c}{Ring} & \multicolumn{3}{c}{L} & \multicolumn{3}{c}{Two squares} & \multicolumn{3}{c}{Off-center}\\
    \cmidrule(lr){3-5}\cmidrule(lr){6-8}\cmidrule(lr){9-11}\cmidrule(lr){12-14}\cmidrule(lr){15-17}\cmidrule(l){18-20}
    Cell & Estimate & Force & Field & Center & Force & Field & Center & Force & Field & Center & Force & Field & Center & Force & Field & Center & Force & Field & Center\\
    \midrule
    BCC     & Dense      & 6e$-$8 & 4e$-$8 & 7e$-$11 & 8e$-$8 & 1e$-$5 & 2e$-$9 & 1e$-$7 & 8e$-$5 & 4e$-$10 & 5e$-$9 & 6e$-$9 & 1e$-$9 & 2e$-$9 & 5e$-$9 & 3e$-$11 & 4e$-$9 & 7e$-$8 & 6e$-$10 \\
            & Parametric & 0.14 & 27.14 & 3e$-$4 & 0.11 & 24.96 & 3e$-$4 & 0.08 & 78.64 & 3e$-$4 & 0.37 & 56.23 & 0.23 & 0.10 & 86.63 & 0.04 & 0.29 & 21.52 & 0.19 \\
    \midrule
    Octet   & Dense      & 2e$-$9 & 4e$-$5 & 1e$-$10 & 2e$-$9 & 5e$-$5 & 2e$-$10 & 7e$-$10 & 6e$-$5 & 2e$-$10 & 8e$-$10 & 4e$-$5 & 1e$-$9 & 2e$-$9 & 6e$-$5 & 3e$-$10 & 6e$-$9 & 6e$-$5 & 6e$-$10 \\
            & Parametric & 0.44 & 34.39 & 4e$-$3 & 0.38 & 37.72 & 3e$-$3 & 0.09 & 75.75 & 0.01 & 0.97 & 67.32 & 0.79 & 0.20 & 88.57 & 0.01 & 0.52 & 30.83 & 0.08 \\
    \midrule
    Kelvin  & Dense      & 3e$-$8 & 7e$-$6 & 2e$-$10 & 3e$-$8 & 7e$-$6 & 1e$-$10 & 2e$-$8 & 5e$-$6 & 5e$-$10 & 3e$-$8 & 9e$-$6 & 7e$-$10 & 3e$-$8 & 8e$-$6 & 4e$-$10 & 4e$-$8 & 3e$-$5 & 4e$-$9 \\
            & Parametric & 0.44 & 37.75 & 2e$-$3 & 0.31 & 38.53 & 2e$-$3 & 0.48 & 77.14 & 5e$-$4 & 0.65 & 72.31 & 0.58 & 0.16 & 89.97 & 0.01 & 0.43 & 35.33 & 0.10 \\
    \midrule
    Diamond & Dense      & 2e$-$8 & 4e$-$7 & 1e$-$10 & 2e$-$8 & 1e$-$7 & 9e$-$11 & 1e$-$8 & 9e$-$8 & 1e$-$10 & 6e$-$8 & 4e$-$6 & 1e$-$8 & 2e$-$8 & 1e$-$8 & 2e$-$10 & 5e$-$8 & 3e$-$8 & 5e$-$9 \\
            & Parametric & 0.23 & 34.27 & 9e$-$4 & 0.21 & 37.71 & 1e$-$3 & 0.11 & 75.84 & 8e$-$4 & 0.50 & 68.27 & 0.37 & 0.19 & 88.51 & 4e$-$3 & 0.30 & 30.61 & 0.13 \\
    \bottomrule
  \end{tabular*}
\end{table*}

We then test loads of different shapes on larger lattices. We build lattices of $10^3$ cells of all four types. On the top
face, a uniform pressure acts inside one of six shapes, a disk, a square, a ring,
an L, two squares or an off-center square. We scale the force so that the load on the square lowers the stability factor
$\theta$ to 0.8. Four cameras above the top corners of the cube look down at its center. Each of them tracks the balls
on the top face and on two side faces. Since the test on FEM data has measured the model error, we now take the data
from our simulator without noise. As before, the unknown forces sit on the balls of the top face, one per ball. We
call this the dense estimate and compare it with a parametric estimate that models the load as a single Gaussian
distribution of force on the top face. Its six parameters are the center of the distribution, its width and the total
force vector. We fit them to the same camera data with our simulator, so the two estimates differ only in how they
represent the load. For both estimates, we measure the errors in the total force, the force field and the center of
pressure.

Fig.~\ref{fig:inv-shapes} shows the force maps on the diamond lattice. The dense maps match the ground truth for every
shape. The Gaussian of the parametric estimate fills the hole of the ring, misses the arms of the L and lies between
the two squares. Table~\ref{tab:inv-shapes} lists the errors on all four lattices. For every load and lattice, the
dense estimate matches the applied forces with errors below $10^{-4}\%$. The parametric estimate matches the total force within 1\% and the center of pressure within 0.8\% of the edge length. The force field of the parametric estimate deviates by 21 to 90\%.

\begin{figure}[t]
  \centering
  \figinclude[width=\linewidth]{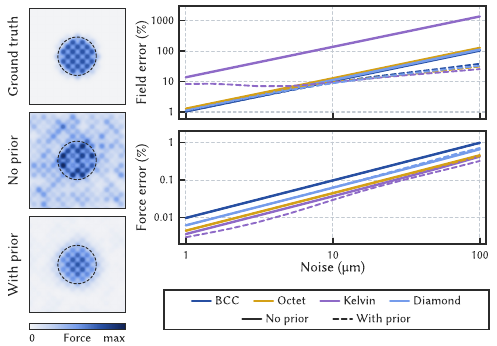}
  \caption{\textbf{Recovered forces under noise.}~~The maps on the left show the forces on the top balls of the octet
  lattice at a noise of 100\,$\mu$m. From top to bottom, they give the ground truth, the dense estimate without a prior and the dense estimate with the smoothness prior. The plots on the right show the errors in the force field and
  the total force against the noise for the disk load on the four lattices. Colors mark the cell types. Solid lines use
  no prior, and dashed lines add the smoothness prior. The prior suppresses the spurious forces caused by the noise,
  and the total force stays within 1\% of the truth even at 100\,$\mu$m.}
  \label{fig:inv-noise}
\end{figure}

Real camera data carry noise. We add Gaussian noise to the data of the disk load on the four lattices of
Table~\ref{tab:inv-shapes} and recover the forces again. The noise on each measured component has a standard
deviation $\sigma$ between 1 and 100\,$\mu$m. For each lattice, we draw the noise once and then vary only $\sigma$. The information matrix $\mat\Omega$ uses the
same $\sigma$, so the data lose weight against the prior as the noise grows. We recover the dense forces without a prior and with the smoothness prior at the weight
$\alpha=1$ on all four lattices. For both, we measure the errors in the force field, the total force and the center
of pressure.

\begin{figure}[t]
  \centering
  \figinclude[width=\linewidth]{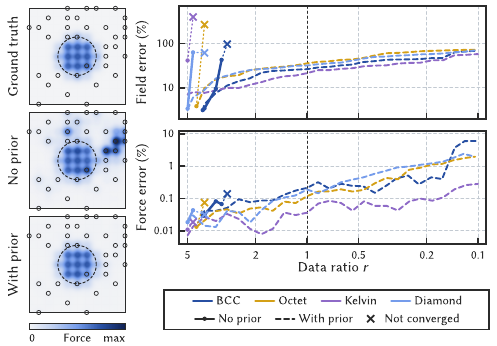}
  \caption{\textbf{Recovered forces with fewer tracked balls.}~~All camera data carry a noise of 3\,$\mu$m. The maps
  on the left show the forces on the top balls of the BCC lattice at $r=2.9$, where the cameras no longer track part
  of the balls. Small circles mark the untracked balls on the top face. From top to bottom, the maps give the ground
  truth, the dense estimate without a prior and the dense estimate with the smoothness prior. The plots on the right
  show the errors in the force field and the total force against the ratio $r$ of measurements to unknowns, for the
  disk load on the four lattices. Colors mark the cell types. Solid lines use no prior and end at a cross where the
  inverse solver stops converging. Dashed lines add the smoothness prior. The vertical line marks $r=1$. Without the
  prior, the inverse solver fails well before $r$ drops to 1, while with the prior it converges down to $r=0.1$.}
  \label{fig:inv-sparse}
\end{figure}

\begin{figure*}[t]
  \centering
  \figinclude[width=\linewidth]{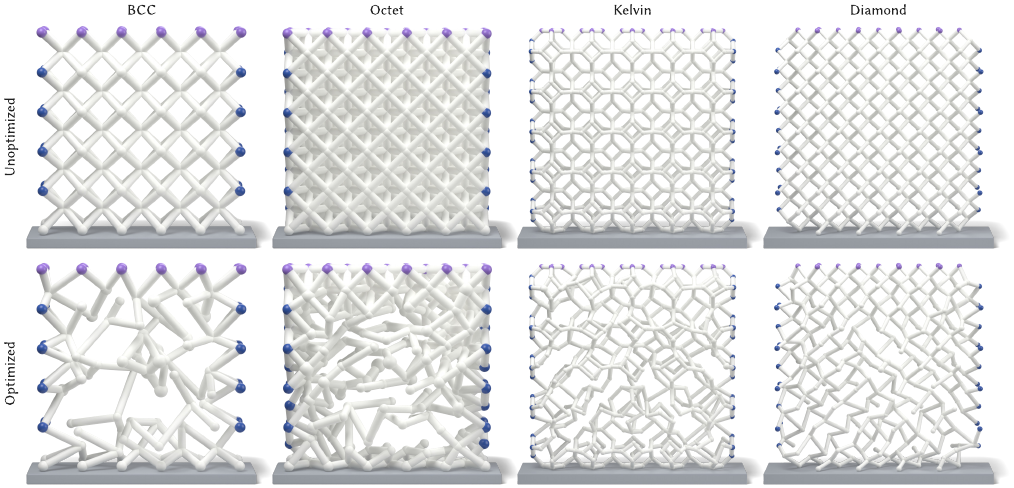}
  \caption{\textbf{Optimized designs.}~~Each panel shows the same layer of cells as Fig.~\ref{fig:opt-result}, before
  the optimization (top) and after it (bottom). Balls with unknown forces are purple, and observed balls are dark blue.
  In all four designs, the top layer of cells changes least.}
  \label{fig:opt-designs}
\end{figure*}

Fig.~\ref{fig:inv-noise} shows the results. Noise strongly affects the recovered force field. Without the prior, the
field error grows in proportion to $\sigma$, by 1 to 14\% per $\mu$m, and exceeds 100\% at 100\,$\mu$m on every lattice.
In the maps, the noise creates spurious forces over the whole top face. The prior suppresses them effectively. The total
force and the center of pressure, in contrast, are hardly affected. Since the noise has zero mean, the
spurious forces largely cancel in them. Even at 100\,$\mu$m, the total force is off
by less than 1\% with or without the prior. The center of pressure moves by less than 0.01\% of the edge length at
1\,$\mu$m and by less than 0.7\% at 100\,$\mu$m.

The inverse solver also reports error bars for the total force and the center of pressure. We test them under the disk load
on all four lattices, at a noise of 10 or 100\,$\mu$m, with or without the prior. Each setting uses 30 independent
noise draws. The scatter of the estimates matches the predicted standard deviations. The ratio of the two lies between
0.80 and 1.25, within the spread that 30 draws allow. About 68\% of the errors lie within one predicted standard
deviation, as expected for Gaussian noise.

\begin{table}[t]
  \caption{\textbf{Optimized designs on held-out loads.}~~For each design, the table first lists the number of struts,
  the material volume and the objective $f_{\mathrm{sense}}$, all relative to the unoptimized lattice. The next
  columns give the median percentage errors in the total force and the center of pressure that the inverse solver
  recovers on finger presses that the optimizer has not seen. Each error is measured before the optimization (Before)
  and after it (After), at a camera noise of 1\,$\mu$m. The error of the center is relative to the edge length of the
  lattice. The last column gives the wall time of the optimization.}
  \label{tab:opt-holdout}
  \small
  \setlength{\tabcolsep}{2.5pt}
  \begin{tabular*}{\linewidth}{@{\extracolsep{\fill}}lrrrrrrrr@{}}
    \toprule
    & & & & \multicolumn{2}{c}{Force} & \multicolumn{2}{c}{Center} & \\
    \cmidrule(lr){5-6}\cmidrule(lr){7-8}
    Cell & Struts & Volume & $f_{\mathrm{sense}}$ & Before & After & Before & After & Time (h)\\
    \midrule
    BCC     & 0.642 & 0.813 & 0.008 & 16.12 & 0.58 & 8.33 & 0.98 & 0.53 \\
    Octet   & 0.587 & 0.746 & 0.014 &  2.76 & 0.16 & 2.54 & 0.23 & 2.35 \\
    Kelvin  & 0.915 & 0.991 & 0.049 &  1.10 & 0.12 & 0.97 & 0.17 & 8.07 \\
    Diamond & 0.901 & 0.995 & 0.023 &  2.45 & 0.19 & 1.32 & 0.21 & 2.39 \\
    \bottomrule
  \end{tabular*}
\end{table}

\begin{figure}[tp]
  \centering
  \figinclude[width=\linewidth]{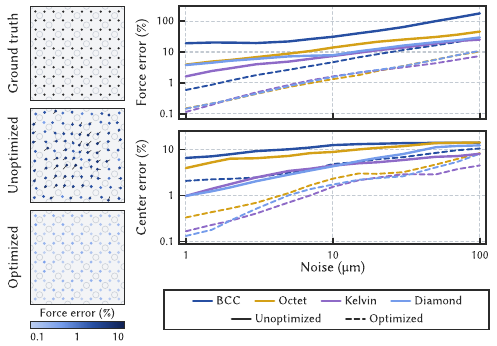}
  \caption{\textbf{Held-out presses and noise.}~~The maps on the left show the top face of the octet lattice, whose
  balls are drawn as gray rings. A finger presses this face along the normal at the positions of a regular grid, and
  each dot marks the center of pressure of one press. The top map gives the true centers. The two maps below give the
  centers that the inverse solver recovers at a camera noise of 1\,$\mu$m, before the optimization (middle) and after
  it (bottom). A thin black line joins each recovered center to its true center, so longer lines mean larger errors in
  the center. The color of a dot shows the error in the total force of that press. The plots on the right show the
  median errors in the total force and the center of pressure against the camera noise for the second set of loads in
  Sec.~\ref{sec:res-opt}. Colors mark the cell types. Solid lines show the unoptimized lattices, and dashed lines show
  the optimized designs. After the optimization, every recovered center moves closer to the truth, and the errors stay
  smaller at every noise level.}
  \label{fig:opt-noise}
\end{figure}

\begin{figure*}[t]
  \centering
  \figinclude[width=\linewidth]{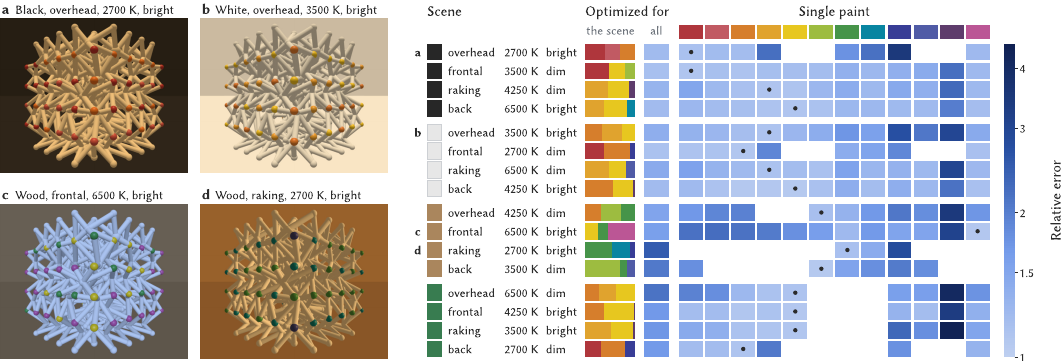}
  \caption{\textbf{Paint colors.}~~The images on the left show the BCC design seen by one camera in four scenes, each
  with the paints that the optimizer chooses for this scene. The matrix on the right has one row for each of the 16
  scenes. In each row, the square shows the background (black, white, wood or green), and the stripes show the paints
  chosen for the scene, with widths proportional to the number of balls with each paint. The other cells show the
  error $f_{\mathrm{color}}$ of the paints chosen for all scenes or of a single paint, relative to the paints chosen
  for the scene. Empty cells mark paints that the detector does not find. Dots mark the best single paint of each
  scene, which changes from scene to scene. Letters link the rows to the images on the left.}
  \label{fig:opt-colors}
\end{figure*}

We then reduce the number of observed balls. On the four lattices under the disk load, we drop the observed balls in a
fixed random order and remove each dropped ball from every camera. Each remaining ball keeps its noise of 3\,$\mu$m. We measure the remaining data by
the ratio $r$ of measurements to unknowns, which is 4 to 5 before any ball is dropped. Below $r=1$, fewer
measurements than unknowns cannot determine the forces. Without the prior, the inverse solver thus cannot go below $r=1$,
and we stop at the first $r$ where it no longer converges. With the prior, we go down to $r=0.1$. We again measure the errors in the force field, the total
force and the center of pressure.

\begin{figure}[t]
  \centering
  \figinclude[width=\linewidth]{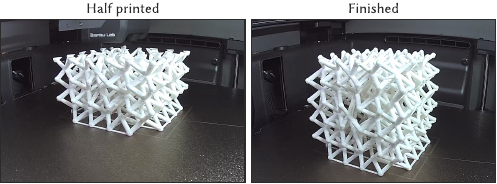}
  \caption{\textbf{Support-free printing.}~~Two frames of a time-lapse show the optimized design of
  Sec.~\ref{sec:res-printed} halfway through the print (left) and finished (right). The printer builds the inclined
  struts without any support material.}
  \label{fig:print}
\end{figure}

Fig.~\ref{fig:inv-sparse} shows the results. Without the prior, the inverse solver fails long before $r$ reaches 1. On every lattice, it either stops converging or misses the field by more than 40\%
while $r$ is still above 3. The condition
$r\ge1$ is thus necessary but far from sufficient. In the maps, the spurious forces of the estimate without the prior
gather at the untracked balls, and the prior removes them. With the prior, the inverse solver converges at every $r$, and the field error grows smoothly as $r$ falls. The total force
and the center of pressure stay reliable even at $r=0.1$.

\subsection{Optimized Designs}\label{sec:res-opt}

We design visuotactile lattices of $5^3$ cells of all four types. Their struts all have the radius 1.5\,mm, the
smallest that our printer reproduces reliably, and the optimizer never makes a strut thinner. Each lattice is clamped at its bottom layer of
junctions, and the loads act on its top face. Two cameras at opposite vertical edges of the cube look horizontally at
its center. Each of them tracks the balls on the two side faces next to its edge, so together they observe all four
side faces. The unknown forces again sit on the balls of the top face. The cameras see none of these balls. By Saint-Venant's principle, the details of a load fade with the distance from where it acts, so the balls that the cameras see respond mainly to the load as a whole. The inverse problem is therefore harder than with a view of the loaded face, and we judge the designs by the total force and the center of pressure, which this view still determines. The load distribution contains three point loads
of magnitude $\ftyp$ on each of these balls, one pressing along the normal and two tilted from it by $30^\circ$ in
perpendicular directions. For each cell type, we scale $\ftyp$ so that the most critical of these point loads lowers
$\theta$ of the unoptimized lattice to 0.8. The information matrix $\mat\Omega$ assumes a camera noise of 1\,$\mu$m, and
the inverse solver uses the smoothness prior at $\alpha=1$. The optimizer minimizes $f_{\mathrm{sense}}$. The following experiments all use
these four designs.

Fig.~\ref{fig:opt-designs} shows one layer of cells of each design. The optimizer deletes between 9 and 41\% of the
struts. Junctions inside the lattices move by up to 10\,mm. In all four designs, the top layer of cells changes least, while the struts grow
thicker toward the top. Each design uses less material than the unoptimized lattice, up to 25\% less. The objective $f_{\mathrm{sense}}$, which is 1 on the unoptimized lattice, falls to between
0.008 and 0.049. Table~\ref{tab:opt-holdout} lists the number of struts, the volume and $f_{\mathrm{sense}}$ of each design.

\begin{figure*}[t]
  \centering
  \figinclude[width=\linewidth]{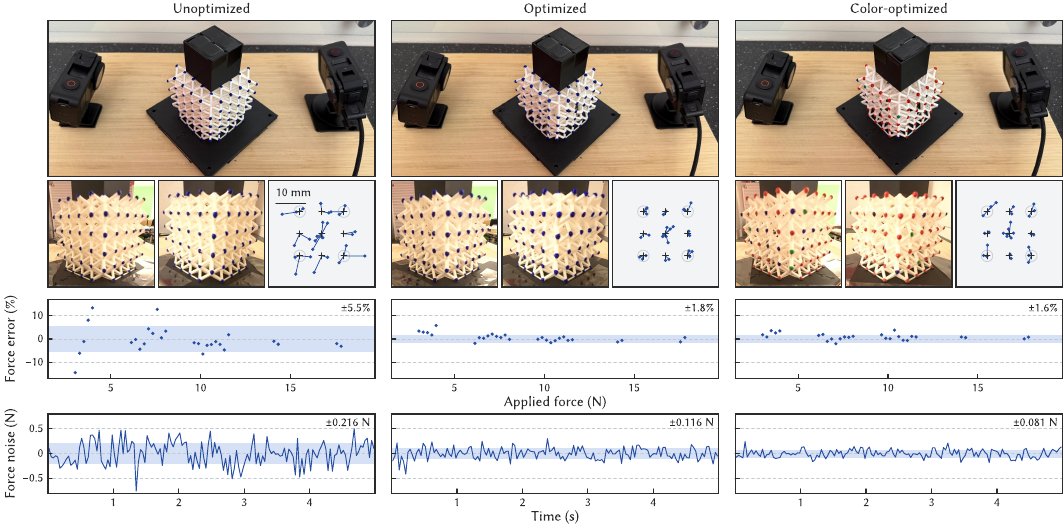}
  \caption{\textbf{Weights on printed lattices.}~~Each column shows one print: the unoptimized lattice, the optimized
  design and the same design with the paint colors that our optimizer chooses for this scene. The top photos show the
  prints on their base plates between two cameras, under one box of 360\,g. Below them are the views of the left and
  the right camera and a map of the centers of pressure. In the maps, black crosses mark the nine positions of the
  stacks, and lines join them to the calibrated centers that the inverse solver recovers for the test loads (blue
  dots). The upper plots show the error in the total force for each test load. The bands mark the root mean square
  over all test loads. The lower plots show the total force recovered from single frames while one load rests,
  relative to its linear trend. The bands mark the standard deviation over 16 loads. The optimized geometry lowers
  both the error and the noise. The paint colors chosen for the scene lower the noise further.}
  \label{fig:printed}
\end{figure*}

We test the designs in two experiments. The first uses loads that the optimizer has not seen. A finger presses the
top face at 100 positions on a regular $10\times10$ grid. Each press has the magnitude $\ftyp$ and spreads over the
nearby balls as a Gaussian with a standard deviation of 5\,mm. At each position, the finger presses twice, once along
the normal and once tilted by $45^\circ$ from it. The tilted press leans toward one of the four edges of the top face.
These four directions take turns from one position to the next, so each of them occurs at 25 positions. The cameras and
their noise of 1\,$\mu$m are those of the design task. The forces of each load are recovered from noisy camera data, with the same noise
for both lattices. The second experiment raises the noise, since real cameras can be noisier than the 1\,$\mu$m that
the optimizer assumes. It uses a second set of loads with normal pushes at three balls, pushes tilted by $15^\circ$
or $45^\circ$ in four directions, two Gaussian patches and a load on the whole top face. At each noise level, the camera
data of both lattices carry the same five standard normal draws, scaled by the standard deviation $\sigma$, which ranges
from 1 to 100\,$\mu$m. The information matrix $\mat\Omega$ uses the same $\sigma$. In both experiments, we measure the
median errors of the total force and the center of pressure.

Table~\ref{tab:opt-holdout} lists the results of the first experiment. The optimization lowers the median errors by a
factor of 9.5 to 28 in the total force and 5.7 to 11 in the center of pressure. At every press position, the normal and
the tilted press both give a more accurate total force on the optimized design. In Fig.~\ref{fig:opt-noise}, the maps
on the left show the true and the recovered centers of pressure for the normal presses on the octet lattice. The
recovered centers of the unoptimized lattice scatter around the true ones, while those of the optimized design sit on
them. The plots on the right show the errors of the second experiment against $\sigma$. At every noise level, the
optimized designs give smaller median errors in both quantities. In the total force, they are 14 to 32 times more
accurate at 1\,$\mu$m, 4.6 to 10.5 times at 10\,$\mu$m and 2.7 to 6.1 times at 100\,$\mu$m. For the force error that
the unoptimized lattices have at 1\,$\mu$m, the optimized designs tolerate 10 to 62 times as much noise.

Finally, we choose the paints of the four designs for individual scenes. The palette holds the twelve chromatic patches
of the ColorChecker chart, and each design uses at most three paints. The scenes combine four backgrounds, four
directions of the main light, four color temperatures from 2700 to 6500\,K and two light intensities. An orthogonal
array reduces these combinations to 16 scenes. The white balance of the cameras stays fixed at 4250\,K. For each scene,
the optimizer minimizes $f_{\mathrm{color}}$ of Eq.~\eqref{eq:opt-color} for this scene alone, that is, with $Q=1$. We
compare the result with the paints that the optimizer chooses for all 16 scenes at once. We also compare it with two
alternatives in which all observed balls share one paint: the paint that is best for this scene and the paint that is
best on average over all scenes. In two scenes, a white background under bright overhead light and a wooden background
under warm raking light, we finally recover the forces of normal finger presses with all four choices of paints. For each
ball, the camera data carry noise with the standard deviation that the bench measures
for its paint in this scene. When the detector misses a ball in one camera, this camera gives no data for the ball.

In Fig.~\ref{fig:opt-colors}, the best single paint changes from scene to scene, and in three scenes at least half of
the paints are invisible to the detector. Choosing the paints for each scene lowers $f_{\mathrm{color}}$ by a median of
29 to 56\% compared with the paints chosen for all scenes or the paint that is best on average. The recovered forces confirm this gain in both scenes on all four designs, where the median force error drops by 7 to 56\%. Compared with the best
single paint of the scene, $f_{\mathrm{color}}$ drops by a median of 8 to 21\%, and the recovered forces are more accurate in five of the eight cases.

\subsection{Printed Lattices}\label{sec:res-printed}

To test the inverse solver on real data, we print three lattices in one piece from TPU on a consumer FDM printer (Bambu
Lab P2S). The first is the unoptimized BCC lattice of Sec.~\ref{sec:res-opt}. The second is a design that the optimizer
produces for the same task with the printer constraints switched on. With these constraints, the design prints without
any support material, as Fig.~\ref{fig:print} shows. Our other TPU prints need no supports either. We paint all outer
balls of the first two prints blue, the paint that is best on average over the scenes of Sec.~\ref{sec:res-opt}. The
third is a new print of the same design, whose observed balls carry the red, green and blue paints that the optimizer
chooses for the scene of this experiment. Each lattice is glued into a rigid base plate at its bottom layer of
junctions, which thus stays clamped as in the simulation. As in the design, two action cameras (DJI Osmo Action 5 Pro)
stand at opposite vertical edges of the lattice. Our detector tracks the painted balls in the videos of both cameras.
The base plate can still move slightly under a load. We therefore fit its rigid motion to the balls of the bottom layer
and subtract this motion from all measurements.

We load the top face with stacks of one to five boxes, which press down with 3.5 to 17.7\,N. Each box is a 44\,mm cube
of 360\,g. Fig.~\ref{fig:printed} shows the setup and the views of both cameras under one box. A stack stands at
one of nine positions on a $3\times3$ grid around the center of the top face, with a spacing of 7.5\,mm. We read each
load 30\,s after we place the stack and average multiple camera frames. The mass of the stack gives the reference for
the total force, and the center of the stack gives the reference for the center of pressure. As in
Sec.~\ref{sec:res-opt}, the unknown forces sit on the balls of the top face, and the inverse solver uses the smoothness
prior at $\alpha=1$.

We calibrate each lattice on 16 loads, which place two or three boxes at the four grid positions above junctions.
Since the Young's modulus of the printed TPU is not known precisely, we keep the Poisson's ratio at 0.45 and fit the
Young's modulus to these loads by least squares. We also correct three systematic errors in the readings. First, the TPU
recovers slowly after a load is removed, so the next measurement starts from a lattice that is not fully relaxed. We
model this recovery as a logarithmic decay with one parameter $\gamma$ per print. At the time $t$, the earlier loads
still leave a residual force of
\begin{equation}\label{eq:res-recovery}
  F_{\mathrm{res}}(t)=\gamma\sum_j F_j\ln\Big(1+\frac{T_j}{t-t_j}\Big),
\end{equation}
where $F_j$ is the force that the inverse solver recovers for load $j$, which presses for the duration $T_j$ until we
remove it at the time $t_j$. We fit
$\gamma$ to images of the unloaded lattice only. From each reading, we subtract the change of $F_{\mathrm{res}}$ between
the unloaded and the loaded images. On four trials per print without any box, which enter no fit, this correction lowers
the root mean square of the recovered force from 0.19 to 0.05\,N. Second, the readings under a fixed load drift slowly
during a session. We therefore repeat one further load seven times over the session, which is neither a calibration nor a
test load, and remove a linear drift in time that we fit to these repeats.
Third, the recovered center of pressure is shifted, likely because the lattice, the base plate and the cameras are not
perfectly aligned. We model this shift as a constant offset and fit it to the calibration loads. We test the calibrated lattices on the other 27 loads, which cover the five other positions, repeats
of the calibration loads, single boxes and stacks of four or five boxes at the center. All three prints go through the
same sequence of loads.

\begin{table}[t]
  \caption{\textbf{Camera resolution.}~~The table lists the errors and the noise of the color-optimized print at three
  video resolutions. The errors are the median and the root mean square (RMS) over the test loads. The noise is the
  standard deviation of the readings from single frames. The videos at 720p and 480p are downsampled from the 1080p
  videos without additional compression. The accuracy and the noise hardly change down to 480p.}
  \label{tab:printed-resolution}
  \small
  \begin{tabular*}{\linewidth}{@{\extracolsep{\fill}}lrrr@{}}
    \toprule
    & 1080p & 720p & 480p\\
    \midrule
    Diameter of a ball (px)   & 24    & 16 & 11 \\
    \midrule
    Force error, median (\%)  & 0.9   & 0.8 & 0.8 \\
    Force error, RMS (\%)     & 1.6   & 1.5 & 1.7 \\
    Center error, median (mm) & 1.5   & 1.7 & 1.4 \\
    \midrule
    Force noise (N)           & 0.081 & 0.075 & 0.072 \\
    Center noise (mm)         & 0.60  & 0.58 & 0.55 \\
    \bottomrule
  \end{tabular*}
\end{table}

\begin{table}[t]
  \caption{\textbf{Comparison with tactile sensors.}~~The table lists the median errors in the total force and the
  center of pressure on the eight test loads of Fig.~\ref{fig:printed-baselines}, with the number of loads and fitted
  parameters that the calibration of each method needs. We calibrate eFlesh in two ways on the same 16 loads, with its
  neural networks and with a linear regression. The errors of the networks are means over ten random seeds. Over all 27
  test loads, the median errors of our color-optimized print are 0.9\% and 1.5\,mm.}
  \label{tab:printed-baselines}
  \small
  \setlength{\tabcolsep}{4pt}
  \begin{tabular*}{\linewidth}{@{\extracolsep{\fill}}lrrrr@{}}
    \toprule
    & \multicolumn{2}{c}{Calibration} & \multicolumn{2}{c}{Error}\\
    \cmidrule(lr){2-3}\cmidrule(l){4-5}
    Method & Loads & Parameters & Force (\%) & Center (mm)\\
    \midrule
    eFlesh, networks      & 16 & 37,509 & 5.4 & 3.1 \\
    eFlesh, regression    & 16 & 49 & 5.5 & 2.4 \\
    FlexiTac              & 16 & 14 & 9.7 & 1.9 \\
    \midrule
    Ours, unoptimized     & 16 & 5 & 3.2 & 4.1 \\
    Ours, color-optimized & 16 & 5 & 1.5 & 1.1 \\
    \bottomrule
  \end{tabular*}
\end{table}

\begin{figure}[t]
  \centering
  \figinclude[width=\linewidth]{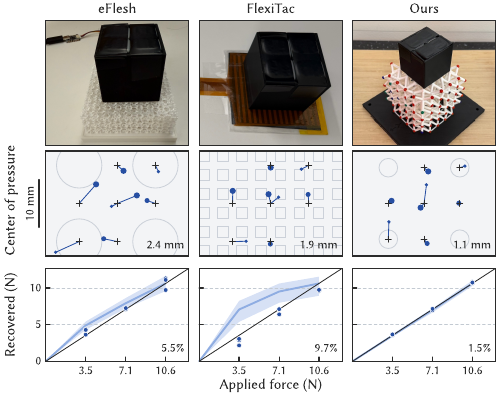}
  \caption{\textbf{Comparison under the same external load.}~~The photos show eFlesh, FlexiTac and our color-optimized
  print under one box of 360\,g. The plots show eight of our 27 test loads and the corresponding loads on eFlesh and
  FlexiTac. The maps are close-ups of the middle of each sensor, seen from above. Lines join the position of each load
  (black cross) to the recovered center of pressure (blue dot), and larger dots mark heavier loads. Gray outlines show
  the magnets of eFlesh, the electrode crossings of FlexiTac and the top balls of our print to scale. The lower plots
  show the recovered total force (blue dots) against the applied force (black line). The light-blue lines show the
  readings before the calibration, scaled to meet the black line at 10.6\,N. From left to right, these are the change
  of the magnetic field, the total conductance and the force from our inverse solver. The bands show how much they vary
  under the same weight. The numbers are the median errors over the eight loads. For eFlesh, the recovered values are
  those of the linear regression in Table~\ref{tab:printed-baselines}.}
  \label{fig:printed-baselines}
\end{figure}

The upper plots in Fig.~\ref{fig:printed} show the errors of the 27 test loads. The median error of the recovered
total force is 2.4\% on the unoptimized lattice and 0.9\% on both prints of the optimized design. The median error of
the center of pressure drops from 3.3\,mm to 1.5\,mm or less. The calibration also holds for positions and weights that
the calibration loads do not cover. At the five new positions, the root mean square error of the force is at most 1.2\%
on both prints of the optimized design. It is at most 1.0\% under four or five boxes, and at most 3.6\% under a single
box, the lightest load.

\begin{figure}[t]
  \centering
  \figinclude[width=\linewidth]{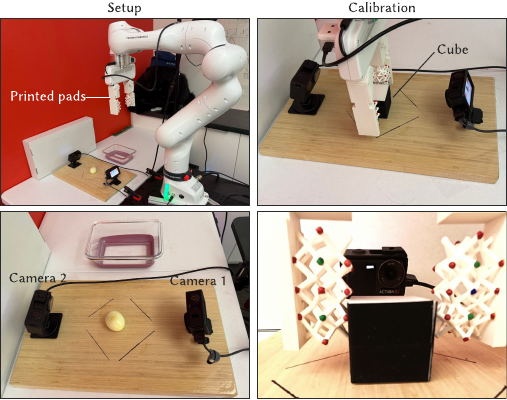}
  \caption{\textbf{Robot gripper with printed pads.}~~On the left, the arm carries a pad on each finger, and two
  cameras on the table face each other across the object. On the right, we calibrate a pad. The photos show how the
  arm presses it onto a cube, in an oblique view (top) and in the view of Camera~1 (bottom).}
  \label{fig:grasp-setup}
\end{figure}

The calibrated Young's modulus is 38.3\,MPa for the unoptimized lattice, 39.8\,MPa for the optimized design and
38.8\,MPa for the color-optimized print. The values differ because the modulus also absorbs modeling errors. For
example, 3D printing causes deviations and defects in the struts, which differ from print to print. Even two prints of
the same design therefore get different values. Still, the values are close enough to transfer the modulus from one
design to another. If we use the value of the unoptimized lattice for the optimized design, the recovered force is only
3.1\% too low on average.

\begin{figure*}[t]
  \centering
  \figinclude[width=\linewidth]{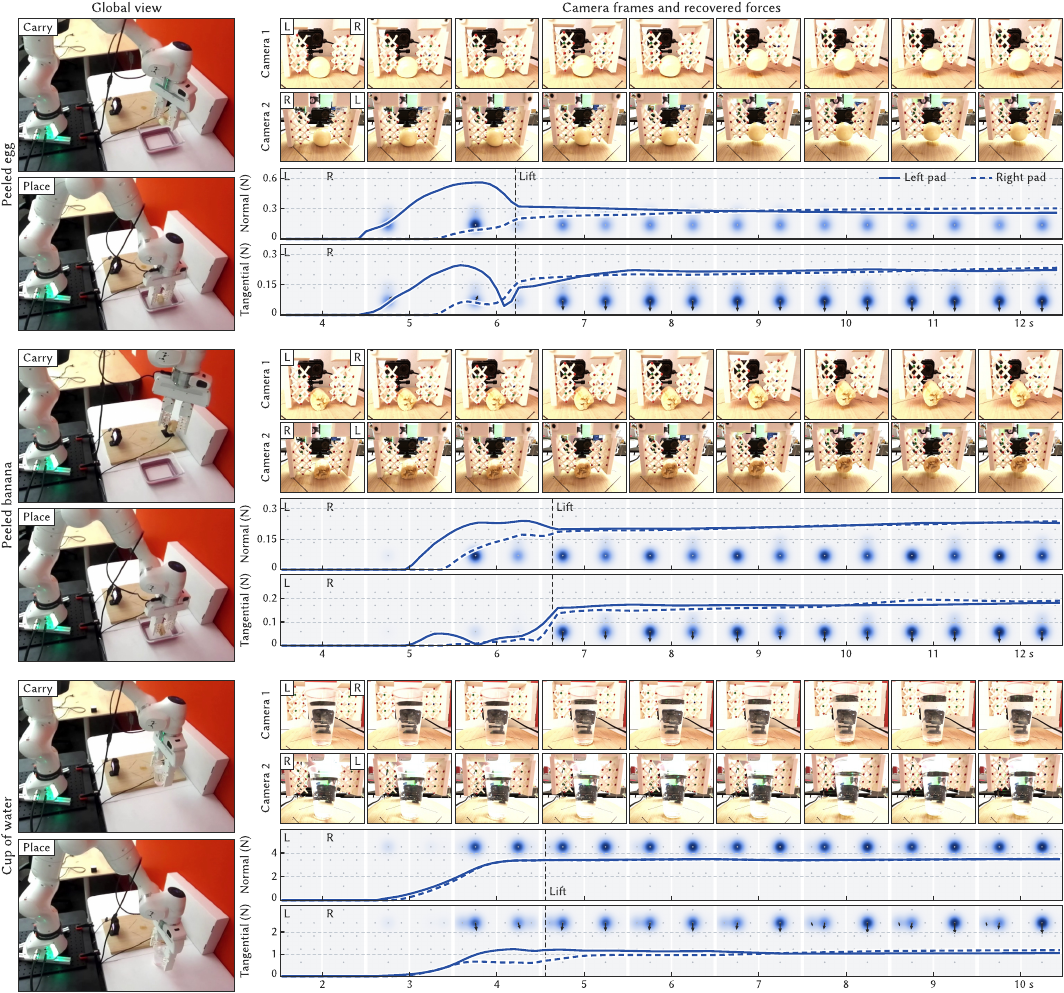}
  \caption{\textbf{Grasps of delicate objects.}~~A gripper with two printed pads picks up a peeled egg, a peeled
  banana and a cup of water. On the left, a third camera films how the arm carries and places each object. On the
  right, the two cameras on the table see the pads (L and R) from opposite sides. The plots show the recovered normal
  and tangential forces of both pads. Vertical dashed lines mark when the object is lifted off the table. Behind the
  curves, maps show the forces on the pads in the frames above, and arrows give the direction of the tangential
  force.}
  \label{fig:grasps}
\end{figure*}

The paints affect how much the readings fluctuate from frame to frame. Averaging multiple frames removes most of this
noise, so we also recover the total force from every single frame of the 16 calibration loads. For these readings, we
linearize the inverse solver at the averaged estimate. We use one motion of the base plate for all frames of a load,
since the load rests. The lower plots in Fig.~\ref{fig:printed} show this noise for one load. Over all 16 loads, the standard
deviation of the force around its linear trend is 0.216\,N on the unoptimized lattice, 0.116\,N on the optimized design
and 0.081\,N on the color-optimized print. The geometry thus lowers the noise by 46\%, and the paints chosen for the
scene lower it by another 30\%. This gain appears on every one of the 16 loads. The scatter of the center of pressure
falls in the same way, from 2.4 to 0.9 and 0.6\,mm.

\begin{figure}[t]
  \centering
  \figinclude[width=\linewidth]{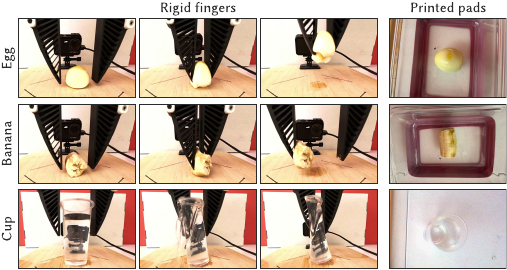}
  \caption{\textbf{Comparison with rigid fingers.}~~Rigid fingers without tactile feedback easily damage delicate
  objects. They split the egg, pierce the banana and squeeze water out of the cup. Our printed pads leave such objects
  intact, as the last column shows.}
  \label{fig:grasp-rigid}
\end{figure}

We also test lower camera resolutions on the color-optimized print. After downsampling its 1080p videos to 720p and
480p, we repeat the detection, the calibration and the test. Table~\ref{tab:printed-resolution} shows that the accuracy
hardly depends on the resolution. Even at 480p, where a typical ball is only 11 pixels wide, the error in the total
force and the noise of single frames stay at the level of the 1080p videos. The same holds for the center of pressure.
Our lattices thus do not need high-resolution cameras.

Next, we compare the color-optimized print with two low-cost tactile sensors, the magnetic sensor
eFlesh~\cite{pattabiraman2025eflesh} and FlexiTac~\cite{huang2026flexitac}, an array of force-sensitive resistors. We
build both sensors ourselves, based on their published designs. The eFlesh pad measures $72\times72\times24$\,mm and
holds four magnets. The FlexiTac array has $16\times16$ sensing points with a spacing of 4\,mm, which we read out with
10 bits. We load both sensors in the same way as our prints, but with a grid spacing of 8\,mm and at most three boxes,
since higher stacks are unstable on the soft eFlesh pad. Each sensor is calibrated on 16 loads and tested on eight
others, which correspond to eight of our 27 test loads. We calibrate eFlesh in two ways, with its neural networks and
with a linear regression. FlexiTac provides no force calibration, so we fit a position-dependent power law for the force
and an affine map for the center of pressure, with 12 parameters in total. As for our prints, we also correct the
readings of both sensors for their changes over time. The calibration loads of both sensors cover
all nine positions and all three weights, while ours cover only four positions and two weights.

Table~\ref{tab:printed-baselines} and Fig.~\ref{fig:printed-baselines} show the results. Our color-optimized print has
the smallest median errors, 1.5\% in the total force and 1.1\,mm in the center of pressure. Compared with eFlesh and
FlexiTac, it is 3 to 6 times more accurate in the total force and 1.7 to 2.8 times in the center of pressure. Our
calibration fits only five parameters, because the inverse solver builds on a physical model of the lattice. As the
light-blue lines in Fig.~\ref{fig:printed-baselines} show, its force grows in proportion to the applied force even
before the calibration, while the readings of eFlesh and FlexiTac flatten under heavier loads.

\begin{figure*}[t]
  \centering
  \figinclude[width=\linewidth]{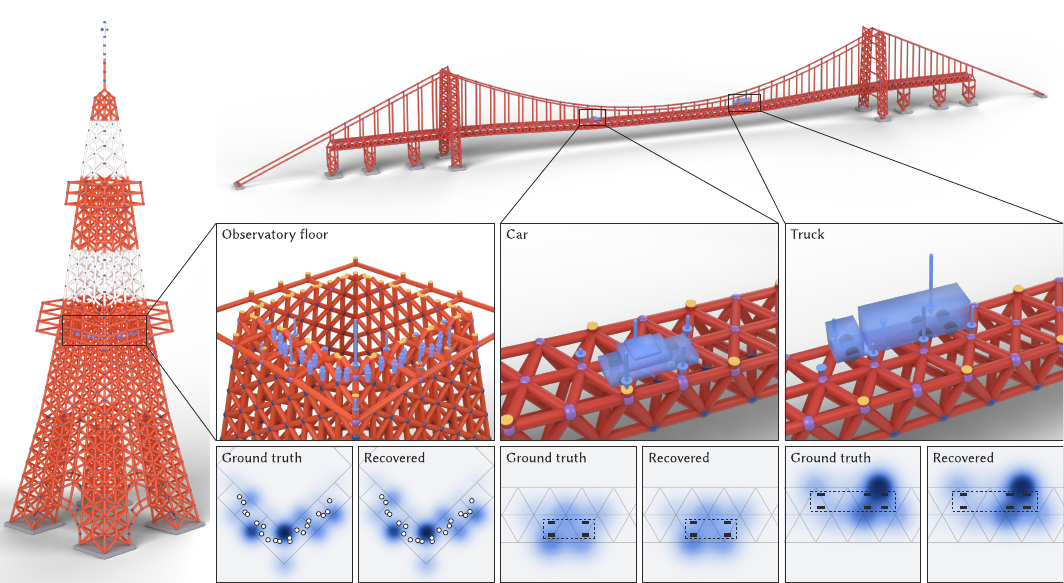}
  \caption{\textbf{Landmarks.}~~We show one frame of the Tokyo Tower (left) and of the Golden Gate Bridge (top). The
  close-ups show the observatory floor, the car and the truck, with the lattice cut open above the floor or the deck
  (gold discs). Balls with unknown forces are purple, and the other observed balls are dark blue. The visitors and the
  vehicles are light blue. The light-blue arrows show the recovered forces. Below each close-up, two maps compare
  these forces with the ground truth, seen from above. White dots mark the visitors, and dashed outlines mark the
  vehicles with their wheels (black rectangles). The recovered forces gather under the visitors and the wheels, as in
  the ground truth.}
  \label{fig:landmarks}
\end{figure*}

\begin{figure*}[t]
  \centering
  \figinclude[width=\linewidth]{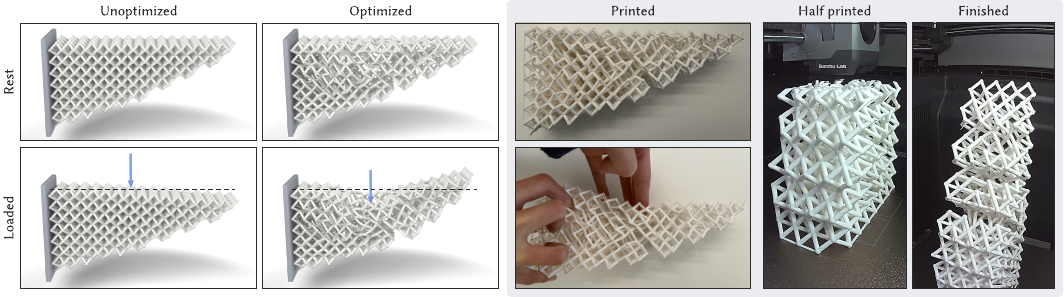}
  \caption{\textbf{Robot finger with the Fin Ray effect.}~~The first two columns show the unoptimized lattice and the
  optimized design at rest (top) and under the same load of 4\,N (bottom, light-blue arrow), with the displacements
  drawn four times larger. The dashed line marks the top edge at rest. The unoptimized lattice bends down like a beam,
  while the optimized design wraps around the load. The third column shows the printed design at rest (top) and
  pressed by hand (bottom). The last two columns show two frames of a time-lapse, halfway through the print and
  finished.}
  \label{fig:finray}
\end{figure*}

Finally, we mount printed lattices on the two-finger gripper of a robot arm (Franka FR3).
Fig.~\ref{fig:grasp-setup} shows the setup and the calibration. For each finger, our optimizer designs a pad of
$4\times2\times2$ BCC cells, $60\times30\times30$\,mm in size, which touches objects with its outer face. We print the
pads from TPU on PLA bases and paint the observed balls red, green and blue. Two action cameras on the table watch the
pads from opposite sides. We calibrate each pad separately. The arm presses the tip of the pad onto a 50\,mm cube
18 times and estimates the force of each press at its end effector. The presses alternate between calibration and test.
As before, we fit the Young's modulus to the nine calibration presses, here with the smoothness prior at $\alpha=10$. On
the nine test presses, the recovered normal force differs from the arm's estimate by 0.5\% on average for one pad and
1.1\% for the other.

The gripper then picks up a peeled boiled egg, a piece of peeled banana and a plastic cup of water. It carries each
object over the table and sets it down. The cameras film the pads until they leave the view, and we recover the normal
and the tangential force on both pads over this time. The average solve time of the inverse solver is about 23\,ms per
frame, for both pads together. Fig.~\ref{fig:grasps} shows the three grasps. In each of them, the
left pad touches the object first, so its normal force rises before that of the right pad.
On a scale, the egg, the banana and the cup weigh 0.45, 0.37 and 2.15\,N. After the lift, the tangential
forces of the two pads carry the object. The time average of their sum is within 8\% of the weight for every object and
within 2\% for the cup.
All three objects stay
intact. In contrast, rigid fingers without tactile feedback easily close too far and damage such objects. In
Fig.~\ref{fig:grasp-rigid}, they split the egg, pierce the banana and squeeze water out of the cup. By combining
compliant contact with force sensing, our printed pads help a gripper handle such delicate objects without damaging
them.

\subsection{More Results}\label{sec:res-more}

All lattices so far are simple blocks. We now test the inverse solver on two large lattices with the more complex shapes
of famous landmarks. The first is a model of the Golden
Gate Bridge, 1.8\,m long with 921 junctions. A car of 0.6\,N and a truck of 0.9\,N cross it in opposite
directions. The unknown forces sit on the 290 balls of the deck. Fourteen cameras watch the bridge from both banks and
from above. The second is a model of the Tokyo Tower, 666\,mm tall with 1006 junctions. A crowd of 20 visitors,
each weighing 0.25\,N, walks once around the tower's main observatory. The unknown forces sit on the 32 balls of the
observatory floor, which 12 cameras watch from the ground and from the surrounding rooftops. Both lattices are clamped
at their lowest junctions. Each sequence lasts 20\,s at 24 frames per second. In every frame, our simulator computes
the deformation under the true loads, and the inverse solver recovers the forces from the clean camera data with the
smoothness prior at $\alpha=10^{-3}$. On the bridge, we read the weight and the position of each vehicle from the
recovered forces. On the tower, we read the total weight of the crowd and its center.

Fig.~\ref{fig:landmarks} shows both landmarks and compares the recovered forces with the true ones. On the tower, the
recovered weight of the crowd stays within 0.01\% of the truth in every frame, and its center within 0.05\,mm. On the
bridge, the recovered weight of each vehicle stays within 0.06\%, and its position within 5.5\,mm.

Beyond sensing, the optimizer can tailor how a lattice deforms. We use it to design a robot finger with the Fin Ray
effect, which makes a soft finger bend toward an object that presses on it. The finger fills the wedge-shaped outline of
a Fin Ray finger with BCC cells, is 240\,mm long and is clamped at its base. An object presses on its top face near the
base with 4\,N. The motion objective of Eq.~\eqref{eq:opt-motion} rewards two responses to this load with equal weights.
The tip of the finger should rise, while the top face under the object should sink, so that the finger wraps around the
object. We set both targets out of reach, so that the optimizer raises the responses as far as the constraints allow.
The printer constraints are switched on, and we print the design from TPU as in Sec.~\ref{sec:res-printed}.
Fig.~\ref{fig:finray} shows the design and how it deforms. The optimizer deletes 24\% of the struts, most of them in
the middle of the finger, and thickens the struts near the base. Under the load, the unoptimized lattice bends down like a
beam, so its tip drops by 3.7\,mm. In the design, the top face instead sinks under the object while the tip rises by
4.1\,mm, so the finger wraps around the object. The printed design shows the same effect when we press it by hand.

\section{Conclusion and Limitations}\label{sec:conclusion}

We have presented a system for the computational design of visuotactile lattices. It combines a simulator, an inverse
solver and an optimizer. The simulator models the struts as nonlinear beams and each junction as a superelement that
keeps the motion of its ball. It matches a mesh-converged solid model of the whole lattice, which takes $10^3$ to
$10^4$ times longer, and scales to lattices with over 54 million degrees of freedom. From the observed ball
motions, the inverse solver recovers the total force and the center of pressure with error bars, and also the
distribution of contact forces when the measurements carry enough information.
On designs that the optimizer tailors for force accuracy, the median error of the total force on held-out
loads drops by a factor of 9.5 to 28. For the same force error, these designs tolerate 10 to 62 times as much camera
noise. For a given scene, the optimizer also chooses the paint colors of the observed balls. On printed lattices, the
inverse solver recovers the force after a calibration of the material. The optimized geometry lowers the median error
of this force from 2.4\% to 0.9\% and its frame-to-frame noise by 46\%. The paint colors chosen for the scene lower
this noise by another 30\%. Under the same weights and with as many calibration loads, the color-optimized print is 3
to 6 times more accurate in the total force than the tactile sensors eFlesh and FlexiTac. Beyond sensing, the same
optimizer can make a lattice deform in a prescribed mode, such as a robot finger with the Fin Ray effect. Together, the
three parts let a consumer printer produce an accurate visuotactile lattice for a given task.

Our system also has limitations. Our simulator assumes quasi-static loads and treats the printed TPU as elastic, with
one calibrated Young's modulus. However, neither TPU nor the printing process is ideal for our lattices. Fast presses
or long holds bring out the viscoelasticity of TPU, and large loads can deform the lattice permanently. Our consumer
FDM printer builds the lattice layer by layer, so the shape and stiffness of the printed struts can deviate from the
design. Our simulator models none of these effects, and our calibration corrects only the slow recovery after a load
and the drift during a session. On printed lattices, only the total force and the center of pressure have references,
so we validate the force field in simulation alone. We have not yet compared our lattices with a gel-based sensor such
as GelSight~\cite{yuan2017gelsight}, whose fingertip-sized sensing area cannot hold the boxes of our weight
experiment. A single optimized lattice cannot serve a wide range of tasks, so a task with very different loads or
camera views needs a new optimization. The optimizer also takes the camera placement as given, and the cameras need a
free view of the lattice from outside.

In future work, we
plan to print the lattices with a more suitable material and printing process. Alternatively, we could model the
viscoelasticity and plasticity of TPU. We also plan to check the force field on printed lattices against a
pressure-sensitive film and to compare them with GelSight under a small indenter. Finally, we plan to optimize one
lattice for several tasks at once and to choose the camera placement in the same optimization.

\FloatBarrier
\bibliographystyle{ACM-Reference-Format}
\bibliography{refs}

\begin{thebibliography}{90}

\ifx \showCODEN    \undefined \def \showCODEN     #1{\unskip}     \fi
\ifx \showISBNx    \undefined \def \showISBNx     #1{\unskip}     \fi
\ifx \showISBNxiii \undefined \def \showISBNxiii  #1{\unskip}     \fi
\ifx \showISSN     \undefined \def \showISSN      #1{\unskip}     \fi
\ifx \showLCCN     \undefined \def \showLCCN      #1{\unskip}     \fi
\ifx \shownote     \undefined \def \shownote      #1{#1}          \fi
\ifx \showarticletitle \undefined \def \showarticletitle #1{#1}   \fi
\ifx \showURL      \undefined \def \showURL       {\relax}        \fi
\providecommand\bibfield[2]{#2}
\providecommand\bibinfo[2]{#2}
\providecommand\natexlab[1]{#1}
\providecommand\showeprint[2][]{arXiv:#2}

\bibitem[Achtziger(2007)]{achtziger2007geometry}
\bibfield{author}{\bibinfo{person}{Wolfgang Achtziger}.}
  \bibinfo{year}{2007}\natexlab{}.
\newblock \showarticletitle{On simultaneous optimization of truss geometry and
  topology}.
\newblock \bibinfo{journal}{\emph{Structural and Multidisciplinary
  Optimization}} \bibinfo{volume}{33}, \bibinfo{number}{4--5}
  (\bibinfo{year}{2007}), \bibinfo{pages}{285--304}.
\newblock
\href{https://doi.org/10.1007/s00158-006-0092-0}{doi:\nolinkurl{10.1007/s00158-006-0092-0}}

\bibitem[Agarwal et~al\mbox{.}(2025)]{agarwal2025pbr}
\bibfield{author}{\bibinfo{person}{Arpit Agarwal}, \bibinfo{person}{Achu
  Wilson}, \bibinfo{person}{Timothy Man}, \bibinfo{person}{Edward Adelson},
  \bibinfo{person}{Ioannis Gkioulekas}, {and} \bibinfo{person}{Wenzhen Yuan}.}
  \bibinfo{year}{2025}\natexlab{}.
\newblock \showarticletitle{Vision-based tactile sensor design using physically
  based rendering}.
\newblock \bibinfo{journal}{\emph{Communications Engineering}}
  \bibinfo{volume}{4}, \bibinfo{number}{1} (\bibinfo{year}{2025}),
  \bibinfo{pages}{21}.
\newblock
\href{https://doi.org/10.1038/s44172-025-00350-4}{doi:\nolinkurl{10.1038/s44172-025-00350-4}}

\bibitem[Alaimo et~al\mbox{.}(2023)]{alaimo2023beam}
\bibfield{author}{\bibinfo{person}{Andrea Alaimo}, \bibinfo{person}{Antonio
  Del~Prete}, \bibinfo{person}{Giuseppe Mantegna}, \bibinfo{person}{Calogero
  Orlando}, \bibinfo{person}{Francesco~Willem Panella}, \bibinfo{person}{Teresa
  Primo}, \bibinfo{person}{Davide Tumino}, {and}
  \bibinfo{person}{Carmelo~Rosario Vindigni}.} \bibinfo{year}{2023}\natexlab{}.
\newblock \showarticletitle{Modified beam modeling of powder bed fusion
  manufactured lattice structures}.
\newblock \bibinfo{journal}{\emph{International Journal of Mechanical
  Sciences}}  \bibinfo{volume}{259} (\bibinfo{year}{2023}),
  \bibinfo{pages}{108599}.
\newblock
\href{https://doi.org/10.1016/j.ijmecsci.2023.108599}{doi:\nolinkurl{10.1016/j.ijmecsci.2023.108599}}

\bibitem[Alexanderian et~al\mbox{.}(2016)]{alexanderian2016aoptimal}
\bibfield{author}{\bibinfo{person}{Alen Alexanderian}, \bibinfo{person}{Noemi
  Petra}, \bibinfo{person}{Georg Stadler}, {and} \bibinfo{person}{Omar
  Ghattas}.} \bibinfo{year}{2016}\natexlab{}.
\newblock \showarticletitle{A fast and scalable method for {A}-optimal design
  of experiments for infinite-dimensional {B}ayesian nonlinear inverse
  problems}.
\newblock \bibinfo{journal}{\emph{SIAM Journal on Scientific Computing}}
  \bibinfo{volume}{38}, \bibinfo{number}{1} (\bibinfo{year}{2016}),
  \bibinfo{pages}{A243--A272}.
\newblock
\href{https://doi.org/10.1137/140992564}{doi:\nolinkurl{10.1137/140992564}}

\bibitem[Attia et~al\mbox{.}(2018)]{attia2018goal}
\bibfield{author}{\bibinfo{person}{Ahmed Attia}, \bibinfo{person}{Alen
  Alexanderian}, {and} \bibinfo{person}{Arvind~K. Saibaba}.}
  \bibinfo{year}{2018}\natexlab{}.
\newblock \showarticletitle{Goal-oriented optimal design of experiments for
  large-scale {B}ayesian linear inverse problems}.
\newblock \bibinfo{journal}{\emph{Inverse Problems}} \bibinfo{volume}{34},
  \bibinfo{number}{9} (\bibinfo{year}{2018}), \bibinfo{pages}{095009}.
\newblock
\href{https://doi.org/10.1088/1361-6420/aad210}{doi:\nolinkurl{10.1088/1361-6420/aad210}}

\bibitem[B{\"a}cher et~al\mbox{.}(2016)]{bacher2016defsense}
\bibfield{author}{\bibinfo{person}{Moritz B{\"a}cher},
  \bibinfo{person}{Benjamin Hepp}, \bibinfo{person}{Fabrizio Pece},
  \bibinfo{person}{Paul~G. Kry}, \bibinfo{person}{Bernd Bickel},
  \bibinfo{person}{Bernhard Thomaszewski}, {and} \bibinfo{person}{Otmar
  Hilliges}.} \bibinfo{year}{2016}\natexlab{}.
\newblock \showarticletitle{{DefSense}: Computational Design of Customized
  Deformable Input Devices}. In \bibinfo{booktitle}{\emph{Proceedings of the
  2016 CHI Conference on Human Factors in Computing Systems}}.
  \bibinfo{publisher}{ACM}, \bibinfo{pages}{3806--3816}.
\newblock
\href{https://doi.org/10.1145/2858036.2858354}{doi:\nolinkurl{10.1145/2858036.2858354}}

\bibitem[Barbi{\v{c}} and Zhao(2011)]{barbic2011substructuring}
\bibfield{author}{\bibinfo{person}{Jernej Barbi{\v{c}}} {and}
  \bibinfo{person}{Yili Zhao}.} \bibinfo{year}{2011}\natexlab{}.
\newblock \showarticletitle{Real-time large-deformation substructuring}.
\newblock \bibinfo{journal}{\emph{ACM Transactions on Graphics}}
  \bibinfo{volume}{30}, \bibinfo{number}{4}, Article \bibinfo{articleno}{91}
  (\bibinfo{year}{2011}), \bibinfo{numpages}{8}~pages.
\newblock
\href{https://doi.org/10.1145/2010324.1964986}{doi:\nolinkurl{10.1145/2010324.1964986}}

\bibitem[Battini and Pacoste(2002)]{battini2002corot}
\bibfield{author}{\bibinfo{person}{Jean-Marc Battini} {and}
  \bibinfo{person}{Costin Pacoste}.} \bibinfo{year}{2002}\natexlab{}.
\newblock \showarticletitle{Co-rotational beam elements with warping effects in
  instability problems}.
\newblock \bibinfo{journal}{\emph{Computer Methods in Applied Mechanics and
  Engineering}} \bibinfo{volume}{191}, \bibinfo{number}{17--18}
  (\bibinfo{year}{2002}), \bibinfo{pages}{1755--1789}.
\newblock
\href{https://doi.org/10.1016/S0045-7825(01)00352-8}{doi:\nolinkurl{10.1016/S0045-7825(01)00352-8}}

\bibitem[Bends{\o}e and Kikuchi(1988)]{bendsoe1988homogenization}
\bibfield{author}{\bibinfo{person}{Martin~Philip Bends{\o}e} {and}
  \bibinfo{person}{Noboru Kikuchi}.} \bibinfo{year}{1988}\natexlab{}.
\newblock \showarticletitle{Generating optimal topologies in structural design
  using a homogenization method}.
\newblock \bibinfo{journal}{\emph{Computer Methods in Applied Mechanics and
  Engineering}} \bibinfo{volume}{71}, \bibinfo{number}{2}
  (\bibinfo{year}{1988}), \bibinfo{pages}{197--224}.
\newblock
\href{https://doi.org/10.1016/0045-7825(88)90086-2}{doi:\nolinkurl{10.1016/0045-7825(88)90086-2}}

\bibitem[Bergou et~al\mbox{.}(2008)]{bergou2008der}
\bibfield{author}{\bibinfo{person}{Mikl{\'o}s Bergou}, \bibinfo{person}{Max
  Wardetzky}, \bibinfo{person}{Stephen Robinson}, \bibinfo{person}{Basile
  Audoly}, {and} \bibinfo{person}{Eitan Grinspun}.}
  \bibinfo{year}{2008}\natexlab{}.
\newblock \showarticletitle{Discrete elastic rods}.
\newblock \bibinfo{journal}{\emph{ACM Transactions on Graphics}}
  \bibinfo{volume}{27}, \bibinfo{number}{3}, Article \bibinfo{articleno}{63}
  (\bibinfo{year}{2008}), \bibinfo{numpages}{12}~pages.
\newblock
\href{https://doi.org/10.1145/1360612.1360662}{doi:\nolinkurl{10.1145/1360612.1360662}}

\bibitem[Bertin et~al\mbox{.}(2016)]{bertin2016cruciform}
\bibfield{author}{\bibinfo{person}{Morgan Bertin},
  \bibinfo{person}{Fran{\c{c}}ois Hild}, {and} \bibinfo{person}{St{\'e}phane
  Roux}.} \bibinfo{year}{2016}\natexlab{}.
\newblock \showarticletitle{Optimization of a Cruciform Specimen Geometry for
  the Identification of Constitutive Parameters Based Upon Full-Field
  Measurements}.
\newblock \bibinfo{journal}{\emph{Strain}} \bibinfo{volume}{52},
  \bibinfo{number}{4} (\bibinfo{year}{2016}), \bibinfo{pages}{307--323}.
\newblock
\href{https://doi.org/10.1111/str.12178}{doi:\nolinkurl{10.1111/str.12178}}

\bibitem[Bhirangi et~al\mbox{.}(2022)]{bhirangi2022reskin}
\bibfield{author}{\bibinfo{person}{Raunaq Bhirangi}, \bibinfo{person}{Tess
  Hellebrekers}, \bibinfo{person}{Carmel Majidi}, {and}
  \bibinfo{person}{Abhinav Gupta}.} \bibinfo{year}{2022}\natexlab{}.
\newblock \showarticletitle{{ReSkin}: versatile, replaceable, lasting tactile
  skins}. In \bibinfo{booktitle}{\emph{Proceedings of the 5th Conference on
  Robot Learning}} \emph{(\bibinfo{series}{Proceedings of Machine Learning
  Research}, Vol.~\bibinfo{volume}{164})}. \bibinfo{publisher}{PMLR},
  \bibinfo{pages}{587--597}.
\newblock

\bibitem[Bhirangi et~al\mbox{.}(2025)]{bhirangi2025anyskin}
\bibfield{author}{\bibinfo{person}{Raunaq Bhirangi}, \bibinfo{person}{Venkatesh
  Pattabiraman}, \bibinfo{person}{Enes Erciyes}, \bibinfo{person}{Yifeng Cao},
  \bibinfo{person}{Tess Hellebrekers}, {and} \bibinfo{person}{Lerrel Pinto}.}
  \bibinfo{year}{2025}\natexlab{}.
\newblock \showarticletitle{{AnySkin}: Plug-and-Play Skin Sensing for Robotic
  Touch}. In \bibinfo{booktitle}{\emph{2025 IEEE International Conference on
  Robotics and Automation (ICRA)}}. \bibinfo{pages}{16563--16570}.
\newblock
\href{https://doi.org/10.1109/ICRA55743.2025.11128638}{doi:\nolinkurl{10.1109/ICRA55743.2025.11128638}}

\bibitem[Bickel et~al\mbox{.}(2010)]{bickel2010materials}
\bibfield{author}{\bibinfo{person}{Bernd Bickel}, \bibinfo{person}{Moritz
  B{\"a}cher}, \bibinfo{person}{Miguel~A. Otaduy},
  \bibinfo{person}{Hyunho~Richard Lee}, \bibinfo{person}{Hanspeter Pfister},
  \bibinfo{person}{Markus Gross}, {and} \bibinfo{person}{Wojciech Matusik}.}
  \bibinfo{year}{2010}\natexlab{}.
\newblock \showarticletitle{Design and fabrication of materials with desired
  deformation behavior}.
\newblock \bibinfo{journal}{\emph{ACM Transactions on Graphics}}
  \bibinfo{volume}{29}, \bibinfo{number}{4}, Article \bibinfo{articleno}{63}
  (\bibinfo{year}{2010}), \bibinfo{numpages}{10}~pages.
\newblock
\href{https://doi.org/10.1145/1778765.1778800}{doi:\nolinkurl{10.1145/1778765.1778800}}

\bibitem[Bonet and Wood(2008)]{bonet2008nonlinear}
\bibfield{author}{\bibinfo{person}{Javier Bonet} {and}
  \bibinfo{person}{Richard~D. Wood}.} \bibinfo{year}{2008}\natexlab{}.
\newblock \bibinfo{booktitle}{\emph{Nonlinear Continuum Mechanics for Finite
  Element Analysis} (\bibinfo{edition}{2nd} ed.)}.
\newblock \bibinfo{publisher}{Cambridge University Press}.
\newblock
\href{https://doi.org/10.1017/CBO9780511755446}{doi:\nolinkurl{10.1017/CBO9780511755446}}

\bibitem[Bradski(2000)]{bradski2000opencv}
\bibfield{author}{\bibinfo{person}{Gary Bradski}.}
  \bibinfo{year}{2000}\natexlab{}.
\newblock \showarticletitle{The {OpenCV} Library}.
\newblock \bibinfo{journal}{\emph{Dr. Dobb's Journal of Software Tools}}
  (\bibinfo{year}{2000}).
\newblock

\bibitem[Bui-Thanh et~al\mbox{.}(2013)]{buithanh2013framework}
\bibfield{author}{\bibinfo{person}{Tan Bui-Thanh}, \bibinfo{person}{Omar
  Ghattas}, \bibinfo{person}{James Martin}, {and} \bibinfo{person}{Georg
  Stadler}.} \bibinfo{year}{2013}\natexlab{}.
\newblock \showarticletitle{A computational framework for infinite-dimensional
  {B}ayesian inverse problems {P}art {I}: The linearized case, with application
  to global seismic inversion}.
\newblock \bibinfo{journal}{\emph{SIAM Journal on Scientific Computing}}
  \bibinfo{volume}{35}, \bibinfo{number}{6} (\bibinfo{year}{2013}),
  \bibinfo{pages}{A2494--A2523}.
\newblock
\href{https://doi.org/10.1137/12089586X}{doi:\nolinkurl{10.1137/12089586X}}

\bibitem[Chaloner and Verdinelli(1995)]{chaloner1995bayesian}
\bibfield{author}{\bibinfo{person}{Kathryn Chaloner} {and}
  \bibinfo{person}{Isabella Verdinelli}.} \bibinfo{year}{1995}\natexlab{}.
\newblock \showarticletitle{{B}ayesian experimental design: A review}.
\newblock \bibinfo{journal}{\emph{Statist. Sci.}} \bibinfo{volume}{10},
  \bibinfo{number}{3} (\bibinfo{year}{1995}), \bibinfo{pages}{273--304}.
\newblock
\href{https://doi.org/10.1214/ss/1177009939}{doi:\nolinkurl{10.1214/ss/1177009939}}

\bibitem[Chamoin et~al\mbox{.}(2020)]{chamoin2020specimen}
\bibfield{author}{\bibinfo{person}{Ludovic Chamoin},
  \bibinfo{person}{Cl{\'e}ment Jailin}, \bibinfo{person}{Matthieu Diaz}, {and}
  \bibinfo{person}{Lucas Quesada}.} \bibinfo{year}{2020}\natexlab{}.
\newblock \showarticletitle{Coupling between topology optimization and digital
  image correlation for the design of specimen dedicated to selected material
  parameters identification}.
\newblock \bibinfo{journal}{\emph{International Journal of Solids and
  Structures}}  \bibinfo{volume}{193--194} (\bibinfo{year}{2020}),
  \bibinfo{pages}{270--286}.
\newblock
\href{https://doi.org/10.1016/j.ijsolstr.2020.02.032}{doi:\nolinkurl{10.1016/j.ijsolstr.2020.02.032}}

\bibitem[Cowper(1966)]{cowper1966shear}
\bibfield{author}{\bibinfo{person}{G.~R. Cowper}.}
  \bibinfo{year}{1966}\natexlab{}.
\newblock \showarticletitle{The shear coefficient in {T}imoshenko's beam
  theory}.
\newblock \bibinfo{journal}{\emph{Journal of Applied Mechanics}}
  \bibinfo{volume}{33}, \bibinfo{number}{2} (\bibinfo{year}{1966}),
  \bibinfo{pages}{335--340}.
\newblock
\href{https://doi.org/10.1115/1.3625046}{doi:\nolinkurl{10.1115/1.3625046}}

\bibitem[Craig and Bampton(1968)]{craig1968coupling}
\bibfield{author}{\bibinfo{person}{Roy~R. Craig, Jr.} {and}
  \bibinfo{person}{Mervyn C.~C. Bampton}.} \bibinfo{year}{1968}\natexlab{}.
\newblock \showarticletitle{Coupling of substructures for dynamic analyses}.
\newblock \bibinfo{journal}{\emph{AIAA Journal}} \bibinfo{volume}{6},
  \bibinfo{number}{7} (\bibinfo{year}{1968}), \bibinfo{pages}{1313--1319}.
\newblock
\href{https://doi.org/10.2514/3.4741}{doi:\nolinkurl{10.2514/3.4741}}

\bibitem[Crisfield(1997)]{crisfield1997nonlinear}
\bibfield{author}{\bibinfo{person}{M.~A. Crisfield}.}
  \bibinfo{year}{1997}\natexlab{}.
\newblock \bibinfo{booktitle}{\emph{Non-linear Finite Element Analysis of
  Solids and Structures, Volume 2: Advanced Topics}}.
\newblock \bibinfo{publisher}{Wiley}.
\newblock

\bibitem[Damanpack(2025)]{damanpack2025joint}
\bibfield{author}{\bibinfo{person}{A.~R. Damanpack}.}
  \bibinfo{year}{2025}\natexlab{}.
\newblock \showarticletitle{A new finite joint element to model joint
  connections in offshore structures}.
\newblock \bibinfo{journal}{\emph{Marine Structures}}  \bibinfo{volume}{103}
  (\bibinfo{year}{2025}), \bibinfo{pages}{103797}.
\newblock
\href{https://doi.org/10.1016/j.marstruc.2025.103797}{doi:\nolinkurl{10.1016/j.marstruc.2025.103797}}

\bibitem[De~Weer et~al\mbox{.}(2022)]{deweer2022superelement}
\bibfield{author}{\bibinfo{person}{Tom De~Weer}, \bibinfo{person}{Nick
  Vannieuwenhoven}, \bibinfo{person}{Nicolas Lammens}, {and}
  \bibinfo{person}{Karl Meerbergen}.} \bibinfo{year}{2022}\natexlab{}.
\newblock \showarticletitle{The parametrized superelement approach for lattice
  joint modelling and simulation}.
\newblock \bibinfo{journal}{\emph{Computational Mechanics}}
  \bibinfo{volume}{70}, \bibinfo{number}{2} (\bibinfo{year}{2022}),
  \bibinfo{pages}{451--475}.
\newblock
\href{https://doi.org/10.1007/s00466-022-02176-9}{doi:\nolinkurl{10.1007/s00466-022-02176-9}}

\bibitem[Donlon et~al\mbox{.}(2018)]{donlon2018gelslim}
\bibfield{author}{\bibinfo{person}{Elliott Donlon}, \bibinfo{person}{Siyuan
  Dong}, \bibinfo{person}{Melody Liu}, \bibinfo{person}{Jianhua Li},
  \bibinfo{person}{Edward Adelson}, {and} \bibinfo{person}{Alberto Rodriguez}.}
  \bibinfo{year}{2018}\natexlab{}.
\newblock \showarticletitle{{GelSlim}: A High-Resolution, Compact, Robust, and
  Calibrated Tactile-sensing Finger}. In \bibinfo{booktitle}{\emph{2018
  IEEE/RSJ International Conference on Intelligent Robots and Systems (IROS)}}.
  \bibinfo{publisher}{IEEE}, \bibinfo{pages}{1927--1934}.
\newblock
\href{https://doi.org/10.1109/IROS.2018.8593661}{doi:\nolinkurl{10.1109/IROS.2018.8593661}}

\bibitem[Dorn et~al\mbox{.}(1964)]{dorn1964automatic}
\bibfield{author}{\bibinfo{person}{William~S. Dorn}, \bibinfo{person}{Ralph~E.
  Gomory}, {and} \bibinfo{person}{Herbert~J. Greenberg}.}
  \bibinfo{year}{1964}\natexlab{}.
\newblock \showarticletitle{Automatic design of optimal structures}.
\newblock \bibinfo{journal}{\emph{Journal de M{\'e}canique}}
  \bibinfo{volume}{3} (\bibinfo{year}{1964}), \bibinfo{pages}{25--52}.
\newblock

\bibitem[Duong and Ho(2021)]{duong2021taclink}
\bibfield{author}{\bibinfo{person}{Lac~Van Duong} {and}
  \bibinfo{person}{Van~Anh Ho}.} \bibinfo{year}{2021}\natexlab{}.
\newblock \showarticletitle{Large-Scale Vision-Based Tactile Sensing for Robot
  Links: Design, Modeling, and Evaluation}.
\newblock \bibinfo{journal}{\emph{IEEE Transactions on Robotics}}
  \bibinfo{volume}{37}, \bibinfo{number}{2} (\bibinfo{year}{2021}),
  \bibinfo{pages}{390--403}.
\newblock
\href{https://doi.org/10.1109/TRO.2020.3031251}{doi:\nolinkurl{10.1109/TRO.2020.3031251}}

\bibitem[Dzedzickis et~al\mbox{.}(2020)]{dzedzickis2020velostat}
\bibfield{author}{\bibinfo{person}{Andrius Dzedzickis},
  \bibinfo{person}{Ernestas Sutinys}, \bibinfo{person}{Vytautas Bucinskas},
  \bibinfo{person}{Urte Samukaite-Bubniene}, \bibinfo{person}{Baltramiejus
  Jakstys}, \bibinfo{person}{Arunas Ramanavicius}, {and} \bibinfo{person}{Inga
  Morkvenaite-Vilkonciene}.} \bibinfo{year}{2020}\natexlab{}.
\newblock \showarticletitle{Polyethylene-Carbon Composite ({Velostat}) Based
  Tactile Sensor}.
\newblock \bibinfo{journal}{\emph{Polymers}} \bibinfo{volume}{12},
  \bibinfo{number}{12} (\bibinfo{year}{2020}), \bibinfo{pages}{2905}.
\newblock
\href{https://doi.org/10.3390/polym12122905}{doi:\nolinkurl{10.3390/polym12122905}}

\bibitem[Etling and Herzog(2018)]{etling2018shape}
\bibfield{author}{\bibinfo{person}{Tommy Etling} {and} \bibinfo{person}{Roland
  Herzog}.} \bibinfo{year}{2018}\natexlab{}.
\newblock \showarticletitle{Optimum experimental design by shape optimization
  of specimens in linear elasticity}.
\newblock \bibinfo{journal}{\emph{SIAM J. Appl. Math.}} \bibinfo{volume}{78},
  \bibinfo{number}{3} (\bibinfo{year}{2018}), \bibinfo{pages}{1553--1576}.
\newblock
\href{https://doi.org/10.1137/17M1147743}{doi:\nolinkurl{10.1137/17M1147743}}

\bibitem[Geilinger et~al\mbox{.}(2020)]{geilinger2020add}
\bibfield{author}{\bibinfo{person}{Moritz Geilinger}, \bibinfo{person}{David
  Hahn}, \bibinfo{person}{Jonas Zehnder}, \bibinfo{person}{Moritz B{\"a}cher},
  \bibinfo{person}{Bernhard Thomaszewski}, {and} \bibinfo{person}{Stelian
  Coros}.} \bibinfo{year}{2020}\natexlab{}.
\newblock \showarticletitle{{ADD}: Analytically Differentiable Dynamics for
  Multi-Body Systems with Frictional Contact}.
\newblock \bibinfo{journal}{\emph{ACM Transactions on Graphics}}
  \bibinfo{volume}{39}, \bibinfo{number}{6}, Article \bibinfo{articleno}{190}
  (\bibinfo{year}{2020}), \bibinfo{numpages}{15}~pages.
\newblock
\href{https://doi.org/10.1145/3414685.3417766}{doi:\nolinkurl{10.1145/3414685.3417766}}

\bibitem[Geuzaine and Remacle(2009)]{geuzaine2009gmsh}
\bibfield{author}{\bibinfo{person}{Christophe Geuzaine} {and}
  \bibinfo{person}{Jean-Fran{\c{c}}ois Remacle}.}
  \bibinfo{year}{2009}\natexlab{}.
\newblock \showarticletitle{Gmsh: A 3-{D} finite element mesh generator with
  built-in pre- and post-processing facilities}.
\newblock \bibinfo{journal}{\emph{Internat. J. Numer. Methods Engrg.}}
  \bibinfo{volume}{79}, \bibinfo{number}{11} (\bibinfo{year}{2009}),
  \bibinfo{pages}{1309--1331}.
\newblock
\href{https://doi.org/10.1002/nme.2579}{doi:\nolinkurl{10.1002/nme.2579}}

\bibitem[Ghouli et~al\mbox{.}(2025)]{ghouli2025specimen}
\bibfield{author}{\bibinfo{person}{Saeid Ghouli}, \bibinfo{person}{Moritz
  Flaschel}, \bibinfo{person}{Siddhant Kumar}, {and} \bibinfo{person}{Laura
  De~Lorenzis}.} \bibinfo{year}{2025}\natexlab{}.
\newblock \showarticletitle{A topology optimisation framework to design test
  specimens for one-shot identification or discovery of material models}.
\newblock \bibinfo{journal}{\emph{Journal of the Mechanics and Physics of
  Solids}}  \bibinfo{volume}{203} (\bibinfo{year}{2025}),
  \bibinfo{pages}{106210}.
\newblock
\href{https://doi.org/10.1016/j.jmps.2025.106210}{doi:\nolinkurl{10.1016/j.jmps.2025.106210}}

\bibitem[Gjoka et~al\mbox{.}(2025)]{gjoka2025capacitive}
\bibfield{author}{\bibinfo{person}{Arvi Gjoka}, \bibinfo{person}{Yongkang Sun},
  \bibinfo{person}{Roi Poranne}, {and} \bibinfo{person}{Daniele Panozzo}.}
  \bibinfo{year}{2025}\natexlab{}.
\newblock \showarticletitle{Computational Modeling and Design of Capacitive
  Stretch Sensors}.
\newblock \bibinfo{journal}{\emph{ACM Transactions on Graphics}}
  \bibinfo{volume}{44}, \bibinfo{number}{6}, Article \bibinfo{articleno}{239}
  (\bibinfo{year}{2025}), \bibinfo{numpages}{15}~pages.
\newblock
\href{https://doi.org/10.1145/3763274}{doi:\nolinkurl{10.1145/3763274}}

\bibitem[Glauser et~al\mbox{.}(2019)]{glauser2019deformation}
\bibfield{author}{\bibinfo{person}{Oliver Glauser}, \bibinfo{person}{Daniele
  Panozzo}, \bibinfo{person}{Otmar Hilliges}, {and} \bibinfo{person}{Olga
  Sorkine-Hornung}.} \bibinfo{year}{2019}\natexlab{}.
\newblock \showarticletitle{Deformation Capture via Soft and Stretchable Sensor
  Arrays}.
\newblock \bibinfo{journal}{\emph{ACM Transactions on Graphics}}
  \bibinfo{volume}{38}, \bibinfo{number}{2}, Article \bibinfo{articleno}{16}
  (\bibinfo{year}{2019}), \bibinfo{numpages}{16}~pages.
\newblock
\href{https://doi.org/10.1145/3311972}{doi:\nolinkurl{10.1145/3311972}}

\bibitem[Gong et~al\mbox{.}(2021)]{gong2021metasense}
\bibfield{author}{\bibinfo{person}{Jun Gong}, \bibinfo{person}{Olivia Seow},
  \bibinfo{person}{Cedric Honnet}, \bibinfo{person}{Jack Forman}, {and}
  \bibinfo{person}{Stefanie Mueller}.} \bibinfo{year}{2021}\natexlab{}.
\newblock \showarticletitle{{MetaSense}: Integrating Sensing Capabilities into
  Mechanical Metamaterial}. In \bibinfo{booktitle}{\emph{The 34th Annual ACM
  Symposium on User Interface Software and Technology (UIST '21)}}.
  \bibinfo{publisher}{ACM}, \bibinfo{pages}{1063--1073}.
\newblock
\href{https://doi.org/10.1145/3472749.3474806}{doi:\nolinkurl{10.1145/3472749.3474806}}

\bibitem[Grega et~al\mbox{.}(2024)]{grega2024equivariant}
\bibfield{author}{\bibinfo{person}{Ivan Grega}, \bibinfo{person}{Ilyes
  Batatia}, \bibinfo{person}{G{\'a}bor Cs{\'a}nyi}, \bibinfo{person}{Sri
  Karlapati}, {and} \bibinfo{person}{Vikram~S. Deshpande}.}
  \bibinfo{year}{2024}\natexlab{}.
\newblock \showarticletitle{Energy-conserving equivariant {GNN} for elasticity
  of lattice architected metamaterials}. In
  \bibinfo{booktitle}{\emph{International Conference on Learning
  Representations}}.
\newblock
\href{https://doi.org/10.48550/arXiv.2401.16914}{doi:\nolinkurl{10.48550/arXiv.2401.16914}}

\bibitem[Guyan(1965)]{guyan1965reduction}
\bibfield{author}{\bibinfo{person}{Robert~J. Guyan}.}
  \bibinfo{year}{1965}\natexlab{}.
\newblock \showarticletitle{Reduction of stiffness and mass matrices}.
\newblock \bibinfo{journal}{\emph{AIAA Journal}} \bibinfo{volume}{3},
  \bibinfo{number}{2} (\bibinfo{year}{1965}), \bibinfo{pages}{380}.
\newblock
\href{https://doi.org/10.2514/3.2874}{doi:\nolinkurl{10.2514/3.2874}}

\bibitem[Haber et~al\mbox{.}(2008)]{haber2008oed}
\bibfield{author}{\bibinfo{person}{Eldad Haber}, \bibinfo{person}{Lior Horesh},
  {and} \bibinfo{person}{Luis Tenorio}.} \bibinfo{year}{2008}\natexlab{}.
\newblock \showarticletitle{Numerical methods for experimental design of
  large-scale linear ill-posed inverse problems}.
\newblock \bibinfo{journal}{\emph{Inverse Problems}} \bibinfo{volume}{24},
  \bibinfo{number}{5} (\bibinfo{year}{2008}), \bibinfo{pages}{055012}.
\newblock
\href{https://doi.org/10.1088/0266-5611/24/5/055012}{doi:\nolinkurl{10.1088/0266-5611/24/5/055012}}

\bibitem[Haber et~al\mbox{.}(2010)]{haber2010nonlinear}
\bibfield{author}{\bibinfo{person}{Eldad Haber}, \bibinfo{person}{Lior Horesh},
  {and} \bibinfo{person}{Luis Tenorio}.} \bibinfo{year}{2010}\natexlab{}.
\newblock \showarticletitle{Numerical methods for the design of large-scale
  nonlinear discrete ill-posed inverse problems}.
\newblock \bibinfo{journal}{\emph{Inverse Problems}} \bibinfo{volume}{26},
  \bibinfo{number}{2} (\bibinfo{year}{2010}), \bibinfo{pages}{025002}.
\newblock
\href{https://doi.org/10.1088/0266-5611/26/2/025002}{doi:\nolinkurl{10.1088/0266-5611/26/2/025002}}

\bibitem[Hahn et~al\mbox{.}(2019)]{hahn2019real2sim}
\bibfield{author}{\bibinfo{person}{David Hahn}, \bibinfo{person}{Pol Banzet},
  \bibinfo{person}{James~M. Bern}, {and} \bibinfo{person}{Stelian Coros}.}
  \bibinfo{year}{2019}\natexlab{}.
\newblock \showarticletitle{{Real2Sim}: Visco-elastic parameter estimation from
  dynamic motion}.
\newblock \bibinfo{journal}{\emph{ACM Transactions on Graphics}}
  \bibinfo{volume}{38}, \bibinfo{number}{6}, Article \bibinfo{articleno}{236}
  (\bibinfo{year}{2019}), \bibinfo{numpages}{13}~pages.
\newblock
\href{https://doi.org/10.1145/3355089.3356548}{doi:\nolinkurl{10.1145/3355089.3356548}}

\bibitem[Hedayat et~al\mbox{.}(1999)]{hedayat1999orthogonal}
\bibfield{author}{\bibinfo{person}{A.~S. Hedayat}, \bibinfo{person}{N.~J.~A.
  Sloane}, {and} \bibinfo{person}{John Stufken}.}
  \bibinfo{year}{1999}\natexlab{}.
\newblock \bibinfo{booktitle}{\emph{Orthogonal Arrays: Theory and
  Applications}}.
\newblock \bibinfo{publisher}{Springer}, \bibinfo{address}{New York}.
\newblock
\href{https://doi.org/10.1007/978-1-4612-1478-6}{doi:\nolinkurl{10.1007/978-1-4612-1478-6}}

\bibitem[Huang and Li(2026)]{huang2026flexitac}
\bibfield{author}{\bibinfo{person}{Binghao Huang} {and} \bibinfo{person}{Yunzhu
  Li}.} \bibinfo{year}{2026}\natexlab{}.
\newblock \showarticletitle{{FlexiTac}: A Low-Cost, Open-Source, Scalable
  Tactile Sensing Solution for Robotic Systems}.
\newblock \bibinfo{journal}{\emph{arXiv preprint arXiv:2604.28156}}
  (\bibinfo{year}{2026}).
\newblock
\href{https://doi.org/10.48550/arXiv.2604.28156}{doi:\nolinkurl{10.48550/arXiv.2604.28156}}

\bibitem[Jiang et~al\mbox{.}(2026)]{jiang2026convex}
\bibfield{author}{\bibinfo{person}{Hongyue Jiang}, \bibinfo{person}{Jianjiang
  Zhan}, \bibinfo{person}{Chenzhuo Zhang}, {and} \bibinfo{person}{Fan Wang}.}
  \bibinfo{year}{2026}\natexlab{}.
\newblock \showarticletitle{Convex neural energy elements: Monolithic
  finite-element assembly of geometry-parameterized neural operators with
  stability and error guarantees}.
\newblock \bibinfo{journal}{\emph{arXiv preprint arXiv:2608.02036}}
  (\bibinfo{year}{2026}).
\newblock
\href{https://doi.org/10.48550/arXiv.2608.02036}{doi:\nolinkurl{10.48550/arXiv.2608.02036}}

\bibitem[Johnson and Adelson(2009)]{johnson2009retrographic}
\bibfield{author}{\bibinfo{person}{Micah~K. Johnson} {and}
  \bibinfo{person}{Edward~H. Adelson}.} \bibinfo{year}{2009}\natexlab{}.
\newblock \showarticletitle{Retrographic sensing for the measurement of surface
  texture and shape}. In \bibinfo{booktitle}{\emph{2009 IEEE Conference on
  Computer Vision and Pattern Recognition}}. \bibinfo{publisher}{IEEE},
  \bibinfo{pages}{1070--1077}.
\newblock
\href{https://doi.org/10.1109/CVPR.2009.5206534}{doi:\nolinkurl{10.1109/CVPR.2009.5206534}}

\bibitem[Kaipio and Somersalo(2005)]{kaipio2005statistical}
\bibfield{author}{\bibinfo{person}{Jari Kaipio} {and} \bibinfo{person}{Erkki
  Somersalo}.} \bibinfo{year}{2005}\natexlab{}.
\newblock \bibinfo{booktitle}{\emph{Statistical and Computational Inverse
  Problems}}.
\newblock \bibinfo{publisher}{Springer}.
\newblock
\href{https://doi.org/10.1007/b138659}{doi:\nolinkurl{10.1007/b138659}}

\bibitem[Kamiyama et~al\mbox{.}(2005)]{kamiyama2005vision}
\bibfield{author}{\bibinfo{person}{Kazuto Kamiyama}, \bibinfo{person}{Kevin
  Vlack}, \bibinfo{person}{Terukazu Mizota}, \bibinfo{person}{Hiroyuki
  Kajimoto}, \bibinfo{person}{Naoki Kawakami}, {and} \bibinfo{person}{Susumu
  Tachi}.} \bibinfo{year}{2005}\natexlab{}.
\newblock \showarticletitle{Vision-based sensor for real-time measuring of
  surface traction fields}.
\newblock \bibinfo{journal}{\emph{IEEE Computer Graphics and Applications}}
  \bibinfo{volume}{25}, \bibinfo{number}{1} (\bibinfo{year}{2005}),
  \bibinfo{pages}{68--75}.
\newblock
\href{https://doi.org/10.1109/MCG.2005.27}{doi:\nolinkurl{10.1109/MCG.2005.27}}

\bibitem[Keller et~al\mbox{.}(2000)]{keller2000constraint}
\bibfield{author}{\bibinfo{person}{Carsten Keller}, \bibinfo{person}{Nicholas
  I.~M. Gould}, {and} \bibinfo{person}{Andrew~J. Wathen}.}
  \bibinfo{year}{2000}\natexlab{}.
\newblock \showarticletitle{Constraint preconditioning for indefinite linear
  systems}.
\newblock \bibinfo{journal}{\emph{SIAM J. Matrix Anal. Appl.}}
  \bibinfo{volume}{21}, \bibinfo{number}{4} (\bibinfo{year}{2000}),
  \bibinfo{pages}{1300--1317}.
\newblock
\href{https://doi.org/10.1137/S0895479899351805}{doi:\nolinkurl{10.1137/S0895479899351805}}

\bibitem[Lambeta et~al\mbox{.}(2020)]{lambeta2020digit}
\bibfield{author}{\bibinfo{person}{Mike Lambeta}, \bibinfo{person}{Po-Wei
  Chou}, \bibinfo{person}{Stephen Tian}, \bibinfo{person}{Brian Yang},
  \bibinfo{person}{Benjamin Maloon}, \bibinfo{person}{Victoria~Rose Most},
  \bibinfo{person}{Dave Stroud}, \bibinfo{person}{Raymond Santos},
  \bibinfo{person}{Ahmad Byagowi}, \bibinfo{person}{Gregg Kammerer},
  \bibinfo{person}{Dinesh Jayaraman}, {and} \bibinfo{person}{Roberto
  Calandra}.} \bibinfo{year}{2020}\natexlab{}.
\newblock \showarticletitle{{DIGIT}: A Novel Design for a Low-Cost Compact
  High-Resolution Tactile Sensor with Application to In-Hand Manipulation}.
\newblock \bibinfo{journal}{\emph{IEEE Robotics and Automation Letters}}
  \bibinfo{volume}{5}, \bibinfo{number}{3} (\bibinfo{year}{2020}),
  \bibinfo{pages}{3838--3845}.
\newblock
\href{https://doi.org/10.1109/LRA.2020.2977257}{doi:\nolinkurl{10.1109/LRA.2020.2977257}}

\bibitem[Liu et~al\mbox{.}(2024)]{liu2024polyhedral}
\bibfield{author}{\bibinfo{person}{Xiaobo Liu}, \bibinfo{person}{Xudong Han},
  \bibinfo{person}{Wei Hong}, \bibinfo{person}{Fang Wan}, {and}
  \bibinfo{person}{Chaoyang Song}.} \bibinfo{year}{2024}\natexlab{}.
\newblock \showarticletitle{Proprioceptive learning with soft polyhedral
  networks}.
\newblock \bibinfo{journal}{\emph{The International Journal of Robotics
  Research}} \bibinfo{volume}{43}, \bibinfo{number}{12} (\bibinfo{year}{2024}),
  \bibinfo{pages}{1916--1935}.
\newblock
\href{https://doi.org/10.1177/02783649241238765}{doi:\nolinkurl{10.1177/02783649241238765}}

\bibitem[Ma et~al\mbox{.}(2019)]{ma2019ifem}
\bibfield{author}{\bibinfo{person}{Daolin Ma}, \bibinfo{person}{Elliott
  Donlon}, \bibinfo{person}{Siyuan Dong}, {and} \bibinfo{person}{Alberto
  Rodriguez}.} \bibinfo{year}{2019}\natexlab{}.
\newblock \showarticletitle{Dense Tactile Force Estimation using {GelSlim} and
  inverse {FEM}}. In \bibinfo{booktitle}{\emph{2019 International Conference on
  Robotics and Automation (ICRA)}}. \bibinfo{publisher}{IEEE},
  \bibinfo{pages}{5418--5424}.
\newblock
\href{https://doi.org/10.1109/ICRA.2019.8794113}{doi:\nolinkurl{10.1109/ICRA.2019.8794113}}

\bibitem[Man et~al\mbox{.}(2022)]{man2022recent}
\bibfield{author}{\bibinfo{person}{Jiandong Man}, \bibinfo{person}{Guangyuan
  Chen}, {and} \bibinfo{person}{Jiamin Chen}.} \bibinfo{year}{2022}\natexlab{}.
\newblock \showarticletitle{Recent Progress of Biomimetic Tactile Sensing
  Technology Based on Magnetic Sensors}.
\newblock \bibinfo{journal}{\emph{Biosensors}} \bibinfo{volume}{12},
  \bibinfo{number}{11} (\bibinfo{year}{2022}), \bibinfo{pages}{1054}.
\newblock
\href{https://doi.org/10.3390/bios12111054}{doi:\nolinkurl{10.3390/bios12111054}}

\bibitem[McCamy et~al\mbox{.}(1976)]{mccamy1976colorchecker}
\bibfield{author}{\bibinfo{person}{C.~S. McCamy}, \bibinfo{person}{H. Marcus},
  {and} \bibinfo{person}{J.~G. Davidson}.} \bibinfo{year}{1976}\natexlab{}.
\newblock \showarticletitle{A color-rendition chart}.
\newblock \bibinfo{journal}{\emph{Journal of Applied Photographic Engineering}}
  \bibinfo{volume}{2}, \bibinfo{number}{3} (\bibinfo{year}{1976}),
  \bibinfo{pages}{95--99}.
\newblock

\bibitem[McNamara et~al\mbox{.}(2004)]{mcnamara2004adjoint}
\bibfield{author}{\bibinfo{person}{Antoine McNamara}, \bibinfo{person}{Adrien
  Treuille}, \bibinfo{person}{Zoran Popovi{\'c}}, {and} \bibinfo{person}{Jos
  Stam}.} \bibinfo{year}{2004}\natexlab{}.
\newblock \showarticletitle{Fluid control using the adjoint method}.
\newblock \bibinfo{journal}{\emph{ACM Transactions on Graphics}}
  \bibinfo{volume}{23}, \bibinfo{number}{3} (\bibinfo{year}{2004}),
  \bibinfo{pages}{449--456}.
\newblock
\href{https://doi.org/10.1145/1015706.1015744}{doi:\nolinkurl{10.1145/1015706.1015744}}

\bibitem[Megaro et~al\mbox{.}(2017)]{megaro2017compliant}
\bibfield{author}{\bibinfo{person}{Vittorio Megaro}, \bibinfo{person}{Jonas
  Zehnder}, \bibinfo{person}{Moritz B{\"a}cher}, \bibinfo{person}{Stelian
  Coros}, \bibinfo{person}{Markus Gross}, {and} \bibinfo{person}{Bernhard
  Thomaszewski}.} \bibinfo{year}{2017}\natexlab{}.
\newblock \showarticletitle{A computational design tool for compliant
  mechanisms}.
\newblock \bibinfo{journal}{\emph{ACM Transactions on Graphics}}
  \bibinfo{volume}{36}, \bibinfo{number}{4}, Article \bibinfo{articleno}{82}
  (\bibinfo{year}{2017}), \bibinfo{numpages}{12}~pages.
\newblock
\href{https://doi.org/10.1145/3072959.3073636}{doi:\nolinkurl{10.1145/3072959.3073636}}

\bibitem[Neuenhofer and Filippou(1997)]{neuenhofer1997evaluation}
\bibfield{author}{\bibinfo{person}{Ansgar Neuenhofer} {and}
  \bibinfo{person}{Filip~C. Filippou}.} \bibinfo{year}{1997}\natexlab{}.
\newblock \showarticletitle{Evaluation of nonlinear frame finite-element
  models}.
\newblock \bibinfo{journal}{\emph{Journal of Structural Engineering}}
  \bibinfo{volume}{123}, \bibinfo{number}{7} (\bibinfo{year}{1997}),
  \bibinfo{pages}{958--966}.
\newblock
\href{https://doi.org/10.1061/(ASCE)0733-9445(1997)123:7(958)}{doi:\nolinkurl{10.1061/(ASCE)0733-9445(1997)123:7(958)}}

\bibitem[Nocedal and Wright(2006)]{nocedal2006numerical}
\bibfield{author}{\bibinfo{person}{Jorge Nocedal} {and}
  \bibinfo{person}{Stephen~J. Wright}.} \bibinfo{year}{2006}\natexlab{}.
\newblock \bibinfo{booktitle}{\emph{Numerical Optimization}
  (\bibinfo{edition}{2nd} ed.)}.
\newblock \bibinfo{publisher}{Springer}.
\newblock
\href{https://doi.org/10.1007/978-0-387-40065-5}{doi:\nolinkurl{10.1007/978-0-387-40065-5}}

\bibitem[Ouyang et~al\mbox{.}(2026)]{ouyang2026noem}
\bibfield{author}{\bibinfo{person}{Weihang Ouyang}, \bibinfo{person}{Yeonjong
  Shin}, \bibinfo{person}{Si-Wei Liu}, {and} \bibinfo{person}{Lu Lu}.}
  \bibinfo{year}{2026}\natexlab{}.
\newblock \showarticletitle{{NOEM}: Efficient and scalable finite element
  method enabled by reusable neural operators}.
\newblock \bibinfo{journal}{\emph{Nature Computational Science}}
  \bibinfo{volume}{6}, \bibinfo{number}{4} (\bibinfo{year}{2026}),
  \bibinfo{pages}{417--429}.
\newblock
\href{https://doi.org/10.1038/s43588-026-00974-2}{doi:\nolinkurl{10.1038/s43588-026-00974-2}}

\bibitem[Panetta et~al\mbox{.}(2017)]{panetta2017worstcase}
\bibfield{author}{\bibinfo{person}{Julian Panetta}, \bibinfo{person}{Abtin
  Rahimian}, {and} \bibinfo{person}{Denis Zorin}.}
  \bibinfo{year}{2017}\natexlab{}.
\newblock \showarticletitle{Worst-case stress relief for microstructures}.
\newblock \bibinfo{journal}{\emph{ACM Transactions on Graphics}}
  \bibinfo{volume}{36}, \bibinfo{number}{4}, Article \bibinfo{articleno}{122}
  (\bibinfo{year}{2017}), \bibinfo{numpages}{16}~pages.
\newblock
\href{https://doi.org/10.1145/3072959.3073649}{doi:\nolinkurl{10.1145/3072959.3073649}}

\bibitem[Panetta et~al\mbox{.}(2015)]{panetta2015textures}
\bibfield{author}{\bibinfo{person}{Julian Panetta}, \bibinfo{person}{Qingnan
  Zhou}, \bibinfo{person}{Luigi Malomo}, \bibinfo{person}{Nico Pietroni},
  \bibinfo{person}{Paolo Cignoni}, {and} \bibinfo{person}{Denis Zorin}.}
  \bibinfo{year}{2015}\natexlab{}.
\newblock \showarticletitle{Elastic textures for additive fabrication}.
\newblock \bibinfo{journal}{\emph{ACM Transactions on Graphics}}
  \bibinfo{volume}{34}, \bibinfo{number}{4}, Article \bibinfo{articleno}{135}
  (\bibinfo{year}{2015}), \bibinfo{numpages}{12}~pages.
\newblock
\href{https://doi.org/10.1145/2766937}{doi:\nolinkurl{10.1145/2766937}}

\bibitem[Paszke et~al\mbox{.}(2019)]{paszke2019pytorch}
\bibfield{author}{\bibinfo{person}{Adam Paszke}, \bibinfo{person}{Sam Gross},
  \bibinfo{person}{Francisco Massa}, \bibinfo{person}{Adam Lerer},
  \bibinfo{person}{James Bradbury}, \bibinfo{person}{Gregory Chanan},
  \bibinfo{person}{Trevor Killeen}, \bibinfo{person}{Zeming Lin},
  \bibinfo{person}{Natalia Gimelshein}, \bibinfo{person}{Luca Antiga},
  \bibinfo{person}{Alban Desmaison}, \bibinfo{person}{Andreas K{\"o}pf},
  \bibinfo{person}{Edward Yang}, \bibinfo{person}{Zach DeVito},
  \bibinfo{person}{Martin Raison}, \bibinfo{person}{Alykhan Tejani},
  \bibinfo{person}{Sasank Chilamkurthy}, \bibinfo{person}{Benoit Steiner},
  \bibinfo{person}{Lu Fang}, \bibinfo{person}{Junjie Bai}, {and}
  \bibinfo{person}{Soumith Chintala}.} \bibinfo{year}{2019}\natexlab{}.
\newblock \showarticletitle{{PyTorch}: An Imperative Style, High-Performance
  Deep Learning Library}. In \bibinfo{booktitle}{\emph{Advances in Neural
  Information Processing Systems}}, Vol.~\bibinfo{volume}{32}.
\newblock
\href{https://doi.org/10.48550/arXiv.1912.01703}{doi:\nolinkurl{10.48550/arXiv.1912.01703}}
\newblock
\shownote{arXiv:1912.01703}.

\bibitem[Pattabiraman et~al\mbox{.}(2025)]{pattabiraman2025eflesh}
\bibfield{author}{\bibinfo{person}{Venkatesh Pattabiraman},
  \bibinfo{person}{Zizhou Huang}, \bibinfo{person}{Daniele Panozzo},
  \bibinfo{person}{Denis Zorin}, \bibinfo{person}{Lerrel Pinto}, {and}
  \bibinfo{person}{Raunaq Bhirangi}.} \bibinfo{year}{2025}\natexlab{}.
\newblock \showarticletitle{{eFlesh}: Highly Customizable Magnetic Touch
  Sensing using Cut-Cell Microstructures}.
\newblock \bibinfo{journal}{\emph{arXiv preprint arXiv:2506.09994}}
  (\bibinfo{year}{2025}).
\newblock
\href{https://doi.org/10.48550/arXiv.2506.09994}{doi:\nolinkurl{10.48550/arXiv.2506.09994}}

\bibitem[Rubin(1975)]{rubin1975residual}
\bibfield{author}{\bibinfo{person}{S. Rubin}.} \bibinfo{year}{1975}\natexlab{}.
\newblock \showarticletitle{Improved component-mode representation for
  structural dynamic analysis}.
\newblock \bibinfo{journal}{\emph{AIAA Journal}} \bibinfo{volume}{13},
  \bibinfo{number}{8} (\bibinfo{year}{1975}), \bibinfo{pages}{995--1006}.
\newblock
\href{https://doi.org/10.2514/3.60497}{doi:\nolinkurl{10.2514/3.60497}}

\bibitem[Saad and Schultz(1986)]{saad1986gmres}
\bibfield{author}{\bibinfo{person}{Youcef Saad} {and}
  \bibinfo{person}{Martin~H. Schultz}.} \bibinfo{year}{1986}\natexlab{}.
\newblock \showarticletitle{{GMRES}: A generalized minimal residual algorithm
  for solving nonsymmetric linear systems}.
\newblock \bibinfo{journal}{\emph{SIAM J. Sci. Statist. Comput.}}
  \bibinfo{volume}{7}, \bibinfo{number}{3} (\bibinfo{year}{1986}),
  \bibinfo{pages}{856--869}.
\newblock
\href{https://doi.org/10.1137/0907058}{doi:\nolinkurl{10.1137/0907058}}

\bibitem[Schumacher et~al\mbox{.}(2015)]{schumacher2015microstructures}
\bibfield{author}{\bibinfo{person}{Christian Schumacher},
  \bibinfo{person}{Bernd Bickel}, \bibinfo{person}{Jan Rys},
  \bibinfo{person}{Steve Marschner}, \bibinfo{person}{Chiara Daraio}, {and}
  \bibinfo{person}{Markus Gross}.} \bibinfo{year}{2015}\natexlab{}.
\newblock \showarticletitle{Microstructures to control elasticity in {3D}
  printing}.
\newblock \bibinfo{journal}{\emph{ACM Transactions on Graphics}}
  \bibinfo{volume}{34}, \bibinfo{number}{4}, Article \bibinfo{articleno}{136}
  (\bibinfo{year}{2015}), \bibinfo{numpages}{13}~pages.
\newblock
\href{https://doi.org/10.1145/2766926}{doi:\nolinkurl{10.1145/2766926}}

\bibitem[Sferrazza and D'Andrea(2019)]{sferrazza2019fullres}
\bibfield{author}{\bibinfo{person}{Carmelo Sferrazza} {and}
  \bibinfo{person}{Raffaello D'Andrea}.} \bibinfo{year}{2019}\natexlab{}.
\newblock \showarticletitle{Design, Motivation and Evaluation of a
  Full-Resolution Optical Tactile Sensor}.
\newblock \bibinfo{journal}{\emph{Sensors}} \bibinfo{volume}{19},
  \bibinfo{number}{4} (\bibinfo{year}{2019}), \bibinfo{pages}{928}.
\newblock
\href{https://doi.org/10.3390/s19040928}{doi:\nolinkurl{10.3390/s19040928}}

\bibitem[Spacone et~al\mbox{.}(1996)]{spacone1996mixed}
\bibfield{author}{\bibinfo{person}{Enrico Spacone}, \bibinfo{person}{Vincenzo
  Ciampi}, {and} \bibinfo{person}{Filip~C. Filippou}.}
  \bibinfo{year}{1996}\natexlab{}.
\newblock \showarticletitle{Mixed formulation of nonlinear beam finite
  element}.
\newblock \bibinfo{journal}{\emph{Computers \& Structures}}
  \bibinfo{volume}{58}, \bibinfo{number}{1} (\bibinfo{year}{1996}),
  \bibinfo{pages}{71--83}.
\newblock
\href{https://doi.org/10.1016/0045-7949(95)00103-N}{doi:\nolinkurl{10.1016/0045-7949(95)00103-N}}

\bibitem[Spielberg et~al\mbox{.}(2021)]{spielberg2021colearning}
\bibfield{author}{\bibinfo{person}{Andrew Spielberg},
  \bibinfo{person}{Alexander Amini}, \bibinfo{person}{Lillian Chin},
  \bibinfo{person}{Wojciech Matusik}, {and} \bibinfo{person}{Daniela Rus}.}
  \bibinfo{year}{2021}\natexlab{}.
\newblock \showarticletitle{Co-Learning of Task and Sensor Placement for Soft
  Robotics}.
\newblock \bibinfo{journal}{\emph{IEEE Robotics and Automation Letters}}
  \bibinfo{volume}{6}, \bibinfo{number}{2} (\bibinfo{year}{2021}),
  \bibinfo{pages}{1208--1215}.
\newblock
\href{https://doi.org/10.1109/LRA.2021.3056369}{doi:\nolinkurl{10.1109/LRA.2021.3056369}}

\bibitem[Sun et~al\mbox{.}(2022)]{sun2022insight}
\bibfield{author}{\bibinfo{person}{Huanbo Sun}, \bibinfo{person}{Katherine~J.
  Kuchenbecker}, {and} \bibinfo{person}{Georg Martius}.}
  \bibinfo{year}{2022}\natexlab{}.
\newblock \showarticletitle{A soft thumb-sized vision-based sensor with
  accurate all-round force perception}.
\newblock \bibinfo{journal}{\emph{Nature Machine Intelligence}}
  \bibinfo{volume}{4}, \bibinfo{number}{2} (\bibinfo{year}{2022}),
  \bibinfo{pages}{135--145}.
\newblock
\href{https://doi.org/10.1038/s42256-021-00439-3}{doi:\nolinkurl{10.1038/s42256-021-00439-3}}

\bibitem[Sundaram et~al\mbox{.}(2019)]{sundaram2019stag}
\bibfield{author}{\bibinfo{person}{Subramanian Sundaram}, \bibinfo{person}{Petr
  Kellnhofer}, \bibinfo{person}{Yunzhu Li}, \bibinfo{person}{Jun-Yan Zhu},
  \bibinfo{person}{Antonio Torralba}, {and} \bibinfo{person}{Wojciech
  Matusik}.} \bibinfo{year}{2019}\natexlab{}.
\newblock \showarticletitle{Learning the signatures of the human grasp using a
  scalable tactile glove}.
\newblock \bibinfo{journal}{\emph{Nature}} \bibinfo{volume}{569},
  \bibinfo{number}{7758} (\bibinfo{year}{2019}), \bibinfo{pages}{698--702}.
\newblock
\href{https://doi.org/10.1038/s41586-019-1234-z}{doi:\nolinkurl{10.1038/s41586-019-1234-z}}

\bibitem[Svanberg(1987)]{svanberg1987mma}
\bibfield{author}{\bibinfo{person}{Krister Svanberg}.}
  \bibinfo{year}{1987}\natexlab{}.
\newblock \showarticletitle{The method of moving asymptotes---a new method for
  structural optimization}.
\newblock \bibinfo{journal}{\emph{Internat. J. Numer. Methods Engrg.}}
  \bibinfo{volume}{24}, \bibinfo{number}{2} (\bibinfo{year}{1987}),
  \bibinfo{pages}{359--373}.
\newblock
\href{https://doi.org/10.1002/nme.1620240207}{doi:\nolinkurl{10.1002/nme.1620240207}}

\bibitem[Takezawa et~al\mbox{.}(2010)]{takezawa2010loadcell}
\bibfield{author}{\bibinfo{person}{Akihiro Takezawa}, \bibinfo{person}{Shinji
  Nishiwaki}, \bibinfo{person}{Mitsuru Kitamura}, {and} \bibinfo{person}{Emilio
  C.~N. Silva}.} \bibinfo{year}{2010}\natexlab{}.
\newblock \showarticletitle{Topology optimization for designing strain-gauge
  load cells}.
\newblock \bibinfo{journal}{\emph{Structural and Multidisciplinary
  Optimization}} \bibinfo{volume}{42}, \bibinfo{number}{3}
  (\bibinfo{year}{2010}), \bibinfo{pages}{387--402}.
\newblock
\href{https://doi.org/10.1007/s00158-010-0491-0}{doi:\nolinkurl{10.1007/s00158-010-0491-0}}

\bibitem[Tapia et~al\mbox{.}(2020)]{tapia2020makesense}
\bibfield{author}{\bibinfo{person}{Javier Tapia}, \bibinfo{person}{Espen
  Knoop}, \bibinfo{person}{Mojm{\'\i}r Mutn{\'y}}, \bibinfo{person}{Miguel~A.
  Otaduy}, {and} \bibinfo{person}{Moritz B{\"a}cher}.}
  \bibinfo{year}{2020}\natexlab{}.
\newblock \showarticletitle{{MakeSense}: Automated Sensor Design for
  Proprioceptive Soft Robots}.
\newblock \bibinfo{journal}{\emph{Soft Robotics}} \bibinfo{volume}{7},
  \bibinfo{number}{3} (\bibinfo{year}{2020}), \bibinfo{pages}{332--345}.
\newblock
\href{https://doi.org/10.1089/soro.2018.0162}{doi:\nolinkurl{10.1089/soro.2018.0162}}

\bibitem[Teng et~al\mbox{.}(2015)]{teng2015condensation}
\bibfield{author}{\bibinfo{person}{Yun Teng}, \bibinfo{person}{Mark Meyer},
  \bibinfo{person}{Tony DeRose}, {and} \bibinfo{person}{Theodore Kim}.}
  \bibinfo{year}{2015}\natexlab{}.
\newblock \showarticletitle{Subspace condensation: Full space adaptivity for
  subspace deformations}.
\newblock \bibinfo{journal}{\emph{ACM Transactions on Graphics}}
  \bibinfo{volume}{34}, \bibinfo{number}{4}, Article \bibinfo{articleno}{76}
  (\bibinfo{year}{2015}), \bibinfo{numpages}{9}~pages.
\newblock
\href{https://doi.org/10.1145/2766904}{doi:\nolinkurl{10.1145/2766904}}

\bibitem[Tomo et~al\mbox{.}(2016)]{tomo2016design}
\bibfield{author}{\bibinfo{person}{Tito~Pradhono Tomo}, \bibinfo{person}{Sophon
  Somlor}, \bibinfo{person}{Alexander Schmitz}, \bibinfo{person}{Lorenzo
  Jamone}, \bibinfo{person}{Weijie Huang}, \bibinfo{person}{Harris Kristanto},
  {and} \bibinfo{person}{Shigeki Sugano}.} \bibinfo{year}{2016}\natexlab{}.
\newblock \showarticletitle{Design and Characterization of a Three-Axis {Hall}
  Effect-Based Soft Skin Sensor}.
\newblock \bibinfo{journal}{\emph{Sensors}} \bibinfo{volume}{16},
  \bibinfo{number}{4} (\bibinfo{year}{2016}), \bibinfo{pages}{491}.
\newblock
\href{https://doi.org/10.3390/s16040491}{doi:\nolinkurl{10.3390/s16040491}}

\bibitem[Van{\v{e}}k et~al\mbox{.}(1996)]{vanek1996sa}
\bibfield{author}{\bibinfo{person}{Petr Van{\v{e}}k}, \bibinfo{person}{Jan
  Mandel}, {and} \bibinfo{person}{Marian Brezina}.}
  \bibinfo{year}{1996}\natexlab{}.
\newblock \showarticletitle{Algebraic multigrid by smoothed aggregation for
  second and fourth order elliptic problems}.
\newblock \bibinfo{journal}{\emph{Computing}} \bibinfo{volume}{56},
  \bibinfo{number}{3} (\bibinfo{year}{1996}), \bibinfo{pages}{179--196}.
\newblock
\href{https://doi.org/10.1007/BF02238511}{doi:\nolinkurl{10.1007/BF02238511}}

\bibitem[Ward-Cherrier et~al\mbox{.}(2018)]{wardcherrier2018tactip}
\bibfield{author}{\bibinfo{person}{Benjamin Ward-Cherrier},
  \bibinfo{person}{Nicholas Pestell}, \bibinfo{person}{Luke Cramphorn},
  \bibinfo{person}{Benjamin Winstone}, \bibinfo{person}{Maria~Elena
  Giannaccini}, \bibinfo{person}{Jonathan Rossiter}, {and}
  \bibinfo{person}{Nathan~F. Lepora}.} \bibinfo{year}{2018}\natexlab{}.
\newblock \showarticletitle{The {TacTip} Family: Soft Optical Tactile Sensors
  with {3D}-Printed Biomimetic Morphologies}.
\newblock \bibinfo{journal}{\emph{Soft Robotics}} \bibinfo{volume}{5},
  \bibinfo{number}{2} (\bibinfo{year}{2018}), \bibinfo{pages}{216--227}.
\newblock
\href{https://doi.org/10.1089/soro.2017.0052}{doi:\nolinkurl{10.1089/soro.2017.0052}}

\bibitem[Weeger et~al\mbox{.}(2019)]{weeger2019soft}
\bibfield{author}{\bibinfo{person}{O. Weeger}, \bibinfo{person}{N. Boddeti},
  \bibinfo{person}{S.-K. Yeung}, \bibinfo{person}{S. Kaijima}, {and}
  \bibinfo{person}{M.~L. Dunn}.} \bibinfo{year}{2019}\natexlab{}.
\newblock \showarticletitle{Digital design and nonlinear simulation for
  additive manufacturing of soft lattice structures}.
\newblock \bibinfo{journal}{\emph{Additive Manufacturing}}
  \bibinfo{volume}{25} (\bibinfo{year}{2019}), \bibinfo{pages}{39--49}.
\newblock
\href{https://doi.org/10.1016/j.addma.2018.11.003}{doi:\nolinkurl{10.1016/j.addma.2018.11.003}}

\bibitem[Weldeyesus et~al\mbox{.}(2020)]{weldeyesus2020truss}
\bibfield{author}{\bibinfo{person}{Alemseged~G. Weldeyesus},
  \bibinfo{person}{Jacek Gondzio}, \bibinfo{person}{Linwei He},
  \bibinfo{person}{Matthew Gilbert}, \bibinfo{person}{Paul Shepherd}, {and}
  \bibinfo{person}{Andrew Tyas}.} \bibinfo{year}{2020}\natexlab{}.
\newblock \showarticletitle{Truss geometry and topology optimization with
  global stability constraints}.
\newblock \bibinfo{journal}{\emph{Structural and Multidisciplinary
  Optimization}} \bibinfo{volume}{62}, \bibinfo{number}{4}
  (\bibinfo{year}{2020}), \bibinfo{pages}{1721--1737}.
\newblock
\href{https://doi.org/10.1007/s00158-020-02634-z}{doi:\nolinkurl{10.1007/s00158-020-02634-z}}

\bibitem[Wihardja and Bhattacharya(2026)]{wihardja2026specimen}
\bibfield{author}{\bibinfo{person}{Adeline Wihardja} {and}
  \bibinfo{person}{Kaushik Bhattacharya}.} \bibinfo{year}{2026}\natexlab{}.
\newblock \showarticletitle{Specimen design for material parameter
  identification using topology optimization}.
\newblock \bibinfo{journal}{\emph{arXiv preprint arXiv:2607.16865}}
  (\bibinfo{year}{2026}).
\newblock
\showeprint[arxiv]{2607.16865}~[cond-mat.mtrl-sci]
\href{https://doi.org/10.48550/arXiv.2607.16865}{doi:\nolinkurl{10.48550/arXiv.2607.16865}}

\bibitem[Williams(1952)]{williams1952stress}
\bibfield{author}{\bibinfo{person}{M.~L. Williams}.}
  \bibinfo{year}{1952}\natexlab{}.
\newblock \showarticletitle{Stress Singularities Resulting From Various
  Boundary Conditions in Angular Corners of Plates in Extension}.
\newblock \bibinfo{journal}{\emph{Journal of Applied Mechanics}}
  \bibinfo{volume}{19}, \bibinfo{number}{4} (\bibinfo{year}{1952}),
  \bibinfo{pages}{526--528}.
\newblock
\href{https://doi.org/10.1115/1.4010553}{doi:\nolinkurl{10.1115/1.4010553}}

\bibitem[Wu et~al\mbox{.}(2016)]{wu2016highres}
\bibfield{author}{\bibinfo{person}{Jun Wu}, \bibinfo{person}{Christian Dick},
  {and} \bibinfo{person}{R{\"u}diger Westermann}.}
  \bibinfo{year}{2016}\natexlab{}.
\newblock \showarticletitle{A system for high-resolution topology
  optimization}.
\newblock \bibinfo{journal}{\emph{IEEE Transactions on Visualization and
  Computer Graphics}} \bibinfo{volume}{22}, \bibinfo{number}{3}
  (\bibinfo{year}{2016}), \bibinfo{pages}{1195--1208}.
\newblock
\href{https://doi.org/10.1109/TVCG.2015.2502588}{doi:\nolinkurl{10.1109/TVCG.2015.2502588}}

\bibitem[Xu et~al\mbox{.}(2019)]{xu2019lace}
\bibfield{author}{\bibinfo{person}{Artemis Xu}, \bibinfo{person}{A.~K. Mishra},
  \bibinfo{person}{H. Bai}, \bibinfo{person}{C.~A. Aubin}, \bibinfo{person}{L.
  Zullo}, {and} \bibinfo{person}{R.~F. Shepherd}.}
  \bibinfo{year}{2019}\natexlab{}.
\newblock \showarticletitle{Optical lace for synthetic afferent neural
  networks}.
\newblock \bibinfo{journal}{\emph{Science Robotics}} \bibinfo{volume}{4},
  \bibinfo{number}{34} (\bibinfo{year}{2019}), \bibinfo{pages}{eaaw6304}.
\newblock
\href{https://doi.org/10.1126/scirobotics.aaw6304}{doi:\nolinkurl{10.1126/scirobotics.aaw6304}}

\bibitem[Yang et~al\mbox{.}(2013)]{yang2013boundary}
\bibfield{author}{\bibinfo{person}{Yin Yang}, \bibinfo{person}{Weiwei Xu},
  \bibinfo{person}{Xiaohu Guo}, \bibinfo{person}{Kun Zhou}, {and}
  \bibinfo{person}{Baining Guo}.} \bibinfo{year}{2013}\natexlab{}.
\newblock \showarticletitle{Boundary-aware multidomain subspace deformation}.
\newblock \bibinfo{journal}{\emph{IEEE Transactions on Visualization and
  Computer Graphics}} \bibinfo{volume}{19}, \bibinfo{number}{10}
  (\bibinfo{year}{2013}), \bibinfo{pages}{1633--1645}.
\newblock
\href{https://doi.org/10.1109/TVCG.2013.12}{doi:\nolinkurl{10.1109/TVCG.2013.12}}

\bibitem[Yuan et~al\mbox{.}(2017)]{yuan2017gelsight}
\bibfield{author}{\bibinfo{person}{Wenzhen Yuan}, \bibinfo{person}{Siyuan
  Dong}, {and} \bibinfo{person}{Edward~H. Adelson}.}
  \bibinfo{year}{2017}\natexlab{}.
\newblock \showarticletitle{{GelSight}: High-Resolution Robot Tactile Sensors
  for Estimating Geometry and Force}.
\newblock \bibinfo{journal}{\emph{Sensors}} \bibinfo{volume}{17},
  \bibinfo{number}{12} (\bibinfo{year}{2017}), \bibinfo{pages}{2762}.
\newblock
\href{https://doi.org/10.3390/s17122762}{doi:\nolinkurl{10.3390/s17122762}}

\bibitem[Zehnder et~al\mbox{.}(2022)]{zehnder2022sgn}
\bibfield{author}{\bibinfo{person}{Jonas Zehnder}, \bibinfo{person}{Stelian
  Coros}, {and} \bibinfo{person}{Bernhard Thomaszewski}.}
  \bibinfo{year}{2022}\natexlab{}.
\newblock \showarticletitle{{SGN}: Sparse {G}auss--{N}ewton for Accelerated
  Sensitivity Analysis}.
\newblock \bibinfo{journal}{\emph{ACM Transactions on Graphics}}
  \bibinfo{volume}{41}, \bibinfo{number}{1}, Article \bibinfo{articleno}{4}
  (\bibinfo{year}{2022}), \bibinfo{numpages}{10}~pages.
\newblock
\href{https://doi.org/10.1145/3470005}{doi:\nolinkurl{10.1145/3470005}}

\bibitem[Zhang et~al\mbox{.}(2025)]{zhang2025lattice}
\bibfield{author}{\bibinfo{person}{Annan Zhang}, \bibinfo{person}{Miguel
  Flores-Acton}, \bibinfo{person}{Andy Yu}, \bibinfo{person}{Anshul Gupta},
  \bibinfo{person}{Maggie Yao}, {and} \bibinfo{person}{Daniela Rus}.}
  \bibinfo{year}{2025}\natexlab{}.
\newblock \showarticletitle{Fluidically Innervated Lattices Make Versatile and
  Durable Tactile Sensors}.
\newblock \bibinfo{journal}{\emph{arXiv preprint arXiv:2507.21225}}
  (\bibinfo{year}{2025}).
\newblock
\href{https://doi.org/10.48550/arXiv.2507.21225}{doi:\nolinkurl{10.48550/arXiv.2507.21225}}
\newblock
\shownote{Accepted to the International Symposium on Experimental Robotics
  (ISER) 2025}.

\bibitem[Zhang et~al\mbox{.}(2023)]{zhang2023elasticbody}
\bibfield{author}{\bibinfo{person}{Lunwei Zhang}, \bibinfo{person}{Tiemin Li},
  {and} \bibinfo{person}{Yao Jiang}.} \bibinfo{year}{2023}\natexlab{}.
\newblock \showarticletitle{Improving the Force Reconstruction Performance of
  Vision-Based Tactile Sensors by Optimizing the Elastic Body}.
\newblock \bibinfo{journal}{\emph{IEEE Robotics and Automation Letters}}
  \bibinfo{volume}{8}, \bibinfo{number}{2} (\bibinfo{year}{2023}),
  \bibinfo{pages}{1109--1116}.
\newblock
\href{https://doi.org/10.1109/LRA.2023.3235679}{doi:\nolinkurl{10.1109/LRA.2023.3235679}}

\bibitem[Zhang et~al\mbox{.}(2018)]{zhang2018softforce}
\bibfield{author}{\bibinfo{person}{Zhongkai Zhang},
  \bibinfo{person}{J{\'e}r{\'e}mie Dequidt}, {and} \bibinfo{person}{Christian
  Duriez}.} \bibinfo{year}{2018}\natexlab{}.
\newblock \showarticletitle{Vision-Based Sensing of External Forces Acting on
  Soft Robots Using Finite Element Method}.
\newblock \bibinfo{journal}{\emph{IEEE Robotics and Automation Letters}}
  \bibinfo{volume}{3}, \bibinfo{number}{3} (\bibinfo{year}{2018}),
  \bibinfo{pages}{1529--1536}.
\newblock
\href{https://doi.org/10.1109/LRA.2018.2800781}{doi:\nolinkurl{10.1109/LRA.2018.2800781}}

\bibitem[Zhao et~al\mbox{.}(2025)]{zhao2025ifem}
\bibfield{author}{\bibinfo{person}{Can Zhao}, \bibinfo{person}{Jin Liu}, {and}
  \bibinfo{person}{Daolin Ma}.} \bibinfo{year}{2025}\natexlab{}.
\newblock \showarticletitle{{iFEM2.0}: Dense {3-D} Contact Force Field
  Reconstruction and Assessment for Vision-Based Tactile Sensors}.
\newblock \bibinfo{journal}{\emph{IEEE Transactions on Robotics}}
  \bibinfo{volume}{41} (\bibinfo{year}{2025}), \bibinfo{pages}{289--305}.
\newblock
\href{https://doi.org/10.1109/TRO.2024.3502197}{doi:\nolinkurl{10.1109/TRO.2024.3502197}}

\bibitem[Zhu et~al\mbox{.}(2017)]{zhu2017twoscale}
\bibfield{author}{\bibinfo{person}{Bo Zhu}, \bibinfo{person}{M{\'e}lina
  Skouras}, \bibinfo{person}{Desai Chen}, {and} \bibinfo{person}{Wojciech
  Matusik}.} \bibinfo{year}{2017}\natexlab{}.
\newblock \showarticletitle{Two-scale topology optimization with
  microstructures}.
\newblock \bibinfo{journal}{\emph{ACM Transactions on Graphics}}
  \bibinfo{volume}{36}, \bibinfo{number}{5}, Article \bibinfo{articleno}{164}
  (\bibinfo{year}{2017}), \bibinfo{numpages}{16}~pages.
\newblock
\href{https://doi.org/10.1145/3095815}{doi:\nolinkurl{10.1145/3095815}}

\end{thebibliography}

\end{document}